\documentclass[letterpaper,11pt]{article}
\usepackage[DIV12]{typearea}
\usepackage{longtable}
\usepackage{booktabs,colortbl}
\usepackage{multirow}
\usepackage{amsmath}
\usepackage{amssymb}
\usepackage{bbm}
\usepackage[utf8]{inputenc}
\usepackage{pdflscape}
\usepackage{xspace}
\usepackage[caption=false]{subfig}
\usepackage{nicefrac}
\usepackage{graphicx}
\usepackage{cite}
\usepackage[small]{caption2}
\usepackage{mathtools}
\usepackage{nccfoots}
\usepackage{tikz}
\usepackage{dsfont}
\usepackage{siunitx}
\usepackage[nolist]{acronym}
\usepackage{mathrsfs}
\usepackage[textsize=tiny, backgroundcolor=white]{todonotes}

\usetikzlibrary{calc,positioning}

\usepackage{pgfplots}%
\pgfplotsset{compat = newest}

\usepackage[all,cmtip]{xy}
\newlength{\xywd}
\newcommand{\xyrightarrow}[2][]{%
  \sbox{0}{$\scriptstyle#1$}%
  \xywd=\wd0
  \sbox{0}{$\scriptstyle#2$}%
  \ifdim\wd0>\xywd \xywd=\wd0 \fi
  \xymatrix@C\dimexpr\xywd+1em\relax{{}\ar[r]^{#2}_{#1}&{}}%
}

\DeclareMathOperator{\diag}{diag}

\newcommand{\rep}[1]{\ensuremath\boldsymbol{#1}}
\newcommand{\crep}[1]{\ensuremath\overline{\boldsymbol{#1}}}
\newcommand{\Z}[1]{\ensuremath{\mathds{Z}_{#1}}}

\newcommand{\SU}[1]{\ensuremath{\mathrm{SU}(#1)}}
\newcommand{\SL}[1]{\ensuremath{\mathrm{SL}(#1)}}
\newcommand{\GL}[1]{\ensuremath{\mathrm{GL}(#1)}}

\newcommand{\U}[1]{\ensuremath{\mathrm{U}(#1)}}
\newcommand{\E}[1]{\ensuremath{\mathrm{E}_{#1}}}
\newcommand{\e}{\mathrm{e}}

\newcommand{\I}{\mathrm{i}}
\newcommand{\Id}{\mathbbm{1}}

\newcommand{\CP}{\ensuremath{\mathcal{CP}}\xspace}
\newcommand{\Tprime}{\ensuremath{T^\prime}\xspace}
\newcommand{\x}{\ensuremath{\times}}

\usepackage{xcolor}
\definecolor{darkgreen}{HTML}{109930}
\definecolor{pink}{rgb}{0.858, 0.188, 0.478}

\DeclareMathOperator{\Out}{Out}
\DeclareMathOperator{\Aut}{Aut}
\DeclareMathOperator{\Inn}{Inn}
\advance \headheight by 3.0truept
\usepackage[pdftex,hidelinks,colorlinks=true,citecolor=darkgreen]{hyperref}
\hypersetup{
    pdftitle = {Matter and Flavor from Asymmetric Narain Orbifolds},
    pdfauthor = {Liu, Nilles, Ramos-Sanchez, Ruiz-Luna}
}

\numberwithin{equation}{section}

\usepackage{cleveref}
\crefname{appendix}{Appendix}{Appendices}\Crefname{appendix}{Appendix}{Appendices}
\usepackage{physics}

\everydisplay\expandafter{\the\everydisplay\thickmuskip=11mu plus 5mu}
\makeatletter
\g@addto@macro\bfseries{\boldmath}
\makeatother

\begin{document}
\begin{acronym}
  \acro{EFT}{effective field theory}
  \acro{ALP}{axion-like particle}
  \acro{BBN}{Big-Bang Nucleosynthesis}
  \acro{DM}{dark matter}
  \acro{DDM}{dynamical dark matter}
  \acro{SD}{spectral distortion}
  \acro{CMB}{cosmic microwave background}
  \acro{WIMP}{weakly interacting massive particle}
  \acro{SM}{Standard Model}
  \acro{KK}{Kaluza--Klein}

  \acro{BSM}{beyond the standard model}
  \acro{BU}{bottom-up}
  \acro{LEET}{low-energy effective theory}
  \acro{QFT}{quantum field theory}
  \acro{RG}{renormalization group}
  \acro{RGE}{renormalization group equation}
  \acro{SUSY}{supersymmetry}
  \acro{TD}{top-down}
  \acro{UV}{ultraviolet}
  \acro{VEV}{vacuum expectation value}
\end{acronym}

\begin{titlepage}
\vspace*{1.0cm}

\begin{center}
{\Large\textbf{\boldmath
  Matter and Flavor from Asymmetric Narain Orbifolds
}
\unboldmath}

\vspace{1cm}
\textbf{Xiang-Gan Liu$^\dagger$\footnote{\texttt{xgliu@fisica.unam.mx}}},
\textbf{Hans Peter Nilles$^*$\footnote{\texttt{nilles@uni-bonn.de}}},
\textbf{Sa\'ul Ramos--S\'anchez$^\dagger$\footnote{\texttt{ramos@fisica.unam.mx}}}\\
and
\textbf{Waldemar Ruiz--Luna$^\dagger$\footnote{\texttt{waldemar\_92@ciencias.unam.mx}}}
\\[5mm]
\textit{\small $^\dagger$ Instituto de F\'isica, Universidad Nacional Aut\'onoma de M\'exico, Cd.~de M\'exico,\\ C.P.~04510, M\'exico}\\[1mm]
\textit{\small $^*$ Bethe Center for Theoretical Physics and Physikalisches Institut der Universit\"at Bonn,\\ Nussallee 12, 53115 Bonn, Germany}
\end{center}

\vspace{1cm}

\vspace*{1.0cm}

\begin{abstract}
We discuss the potential modular and traditional flavor symmetries
of Narain orbifolds in heterotic string theory.
Apart from the well studied symmetric orbifolds, they also
include asymmetric orbifolds where the twist acts differently
on left- and right-movers. In contrast to the symmetric case,
the flavor properties do no longer have a simple geometric
interpretation. We provide a general analysis of the multiplicity
of twisted states and the flavor symmetry that acts on them.
The centralizer and normalizer of the Narain point group determine
the residual Narain T-dualities giving rise to modular flavor symmetries,
while fractional translational automorphisms and their vertex-operator
phases give rise to traditional flavor transformations.
The results are illustrated in some simple examples based on the
\Z3 orbifold. Interestingly, the one-sided asymmetric \E6 model realizes exactly
the same eclectic flavor group $\Omega(1)\cong\Delta(27)\rtimes T'$ on its twisted triplet as
the symmetric $\mathds T^2/\Z3$ orbifold.
\end{abstract}
\end{titlepage}
\newpage

\section{Introduction}
\label{sec:introduction}

Flavor symmetries in four-dimensional string vacua are not arbitrary low-energy
assumptions: they descend from the geometry, worldsheet consistency conditions,
and duality structure of the compactification. In heterotic orbifolds,
permutations and phases of twisted states generate the familiar traditional
non-Abelian flavor symmetries~\cite{Dixon:1985jw,Dixon:1986jc,Kobayashi:2006wq}, while target-space modular transformations
act on moduli, couplings, and twisted-sector states~\cite{Ferrara:1989qb,Lauer:1989ax,Lerche:1989cs,Chun:1989se,Lauer:1990tm}.
The modern eclectic description unifies these ingredients with \CP-like and discrete $R$
transformations as automorphisms of the Narain space group~\cite{Baur:2019kwi,Baur:2019iai,Nilles:2020nnc,Nilles:2020tdp,Baur:2020jwc,Baur:2021mtl,Baur:2024qzo}.
This makes the Narain formulation the natural language for asking which dualities survive
an orbifold and how they act on physical matter. To identify the eclectic symmetry acting on matter,
we must distinguish these T-dualities from traditional flavor transformations,
which arise from fractional translational automorphisms of the same space group.

So far, the discussion of modular flavor symmetries has concentrated on
symmetric orbifolds. There, many of the relevant flavor properties of
models (e.g.\ the multiplicity of twisted matter states) can be understood
in a simple geometric way. The Narain formulation is more general as it
includes asymmetric orbifolds as well. In asymmetric orbifolds, left-
and right-moving string degrees of freedom are twisted differently~\cite{Narain:1986qm,Narain:1990mw}.
Many of the properties of importance for flavor physics lose their
simple target-space geometric interpretation and have to be deduced from the (twisted)
self-dual Narain lattice~\cite{Narain:1986am,GrootNibbelink:2017usl} that encodes the metric,
antisymmetric tensor fields, and Wilson lines~\cite{Narain:1986am,GrootNibbelink:2017usl,Harvey:1987da}
(for recent studies of asymmetric orbifold vacua and moduli-stabilized string islands,
see e.g.\ Refs.~\cite{Aldazabal:2025zht,Aldazabal:2026hix,Detraux:2026gjk}; other asymmetric models are
found in Refs~\cite{Faraggi:2023mkn,Baykara:2024vss,Angelantonj:2024jtu}).

The present paper makes a first attempt to address the potential use of
asymmetric orbifolds for modular flavor physics model building. Consistency
of asymmetric orbifolds leads to severe restrictions on the symmetries
and requires constraints on moduli fields. Compared to symmetric
orbifolds, many of the moduli fields have to be quantized at special
values, restricting the appearance of nontrivial modular symmetries.
These consistency conditions and their relevance for flavor physics are
encoded in the Narain lattice.

There are two specific points that have to be addressed for a discussion
of flavor physics. The first is the degeneracy of states that allows for
flavor multiplicity. The second point is related to the symmetry acting
nontrivially on these states. As they have no simple geometric
interpretation, the answers to these questions have to be deduced from the properties of the
twisted Narain lattice.

The degeneracy of states is shown to be related to the fixed points
of the Narain lattice. For symmetric orbifolds, we know that the
degeneracy $D$ of twisted states is given by the number of fixed
points in compactified space. In the asymmetric case (and in general
for the Narain lattice) we need a more elaborate discussion. In this
paper we analyze two methods to clarify the situation: the ``Null-space method'' based on the original
work by Narain, Sarmadi, and Vafa~\cite{Narain:1986qm,Narain:1990mw}, and the
``Projector method'' following Groot Nibbelink~\cite{GrootNibbelink:2020dib}. These methods
relate the degeneracy of states $D$ to the square root of the number
of fixed points of the Narain lattice, provided one has satisfied
a subtle restriction that makes sure that only {\it inequivalent} fixed
points are counted (this condition also ensures that the square
root of the number of fixed points is an integer). This subtle point does not
appear in the discussion of symmetric orbifolds where left- and
right-moving contributions are equal and lead to $D^2$ fixed points
of the Narain lattice.

In the case of nontrivial $D>1$, we can then look for potential
non-Abelian flavor symmetries. If we consider the point group
$P\subset O_{\widehat\eta}(d,d;\Z{})$ of the orbifold, the relevant quantities are the
normalizer (and centralizer) of this group. We discuss this in
detail and illustrate the properties for various explicit examples
based on symmetric and asymmetric $\Z3$ orbifolds: $\mathds T^2/\Z3$ in
two dimensions $d=2$, as well as $\mathds T^6/\Z3$ in $d=6$ on the
$\SU3^3$ and $\E6$ root lattices, respectively. The consistency
conditions that require quantized moduli lead to enhanced gauge
groups $\SU3^3$ and $\E6$, and these symmetries have to be
disentangled from the flavor symmetries discussed here. The
$\E6$ model leads to a degeneracy $D=3$ and a finite modular image $T'$
together with the traditional $\Delta(27)$ generated by twisted-state shift operators.
Together they yield the eclectic group $\Omega(1)\cong\Delta(27)\rtimes T'$.
The fractional translations responsible for $\Delta(27)$ are labeled by the same
finite quotient as the Narain fixed points, and their action on twisted states follows
from the worldsheet vertex operators. In the symmetric orbifold, the corresponding
traditional group can be viewed as a remnant of a left-moving $\SU3$ gauge symmetry
broken by the twist~\cite{Beye:2014nxa}. In contrast, in the one-sided $\E6$ model,
$\Delta(27)$ commutes with the unbroken enhanced \E6 gauge symmetry and descends
from right-moving translations broken by the twist.

The paper is organized as follows. \Cref{sec:Narainform} reviews the Narain
formalism, the fixed-point equations, and the twisted degeneracy.
In \Cref{sec:benchmarks} we discuss the benchmark backgrounds with
quantized moduli. \Cref{sec:general-symmetry} develops the normalizer (centralizer)
method we use to determine the T-duality symmetries,
\Cref{sec:traditional-flavor} determines the traditional flavor transformations
from fractional translations, and \Cref{sec:flavor-results} studies their combination with the residual modular representations on matter.
\Cref{sec:conclusions} gives our conclusions and outlook. Technical details,
such as fixed-point representatives, the twisted-state operator calculations,
and explicit normalizer generators are collected in the appendices.
In particular, some useful lattice concepts and terminology used in this work are presented in \Cref{app:lattice-toolkit}.

\section{Narain compactifications and twisted-matter degeneracy}
\label{sec:Narainform}

\subsection{Narain toroidal orbifolds}
\label{sec:Narain-review}

To set the scope of our work, let us first consider the compactification of a heterotic string theory on a $d$-dimensional torus $\mathds T^d$. (Throughout the paper, $D$ is reserved to denote the degeneracy of the physical twisted states, see \Cref{sec:degeneracy}.)
Following the standard heterotic Narain construction~\cite{Narain:1985jj,Narain:1986qm,GrootNibbelink:2017usl}, we group the bosonic string coordinates as
\begin{equation}
 Y(\sigma,\bar\sigma)=
 \begin{pmatrix}y_R(\bar\sigma)\\ y_L(\sigma)\\ Y_L^{\rm g}(\sigma)\end{pmatrix},
 \label{eq:Y-Narain}
\end{equation}
where $y_R$ and $y_L$ are, respectively, the $d$ right- and $d$ left-moving compact coordinates, and $Y_L^{\rm g}$ denotes the sixteen left-moving gauge coordinates. The toroidal compactification imposes the boundary condition
\begin{equation}
\label{eq:torus-cond}
   Y \sim Y + \lambda\,,\qquad \lambda\in\Gamma_{d,d+16}\,,
\end{equation}
with $\Gamma_{d,d+16}$ the even self-dual Narain lattice of signature $(d,d+16)$ given by
\begin{equation}
 \Gamma_{d,d+16} = \left\{ E\widehat N ~\Big|~
  \widehat N=\begin{pmatrix}n\\m\\q \end{pmatrix}\in\Z{}^{2d+16}\right\},
 \label{eq:Narain-lattice-general}
\end{equation}
where $n$ and $m$ are winding and \ac{KK} numbers, respectively, and $q$ labels elements of the gauge lattice.
The Narain vielbein $E$ is constrained to yield the Narain metric (in the lattice basis)
\begin{equation}
 \widehat\eta=E^\top\eta E=
 \begin{pmatrix}
 0&\Id_d&0\\
 \Id_d&0&0\\
 0&0&Q_{\rm g}
 \end{pmatrix},
\qquad\text{where}\qquad
\eta =
 \begin{pmatrix}
 -\Id_d&0&0\\
 0&\Id_d&0\\
 0&0&\Id_{16}
 \end{pmatrix}
\end{equation}
is the coordinate metric of signature $(d,d+16)$, and $Q_{\rm g}:=\alpha_g^\top\alpha_g$ is here the Cartan matrix of $\E8\x\E8$ with the columns of $\alpha_g$ being the simple roots of this Lie algebra.

Taking the compact-space metric $G=e^\top e$ in terms of the geometric vielbein $e$, the antisymmetric Kalb--Ramond field $B$, Wilson lines $\mathcal A\in M_{16\x d}(\mathbb R)$, and
\begin{equation}
 \mathcal C := B+\frac12\mathcal A^\top\mathcal A\,,
\end{equation}
(with $\mathcal A$ expressed in orthonormal gauge coordinates, while $q$ uses the simple-root basis $\alpha_g$), the generalized vielbein can be chosen as~\cite{GrootNibbelink:2017usl} (with the Regge slope $\alpha'=1$)
\begin{equation}
 E = \frac1{\sqrt2}
 \begin{pmatrix}
 e+e^{-\top}\mathcal C^\top & -e^{-\top} &  e^{-\top}\mathcal A^\top\alpha_g\\
 e-e^{-\top}\mathcal C^\top &  e^{-\top} & -e^{-\top}\mathcal A^\top\alpha_g\\
 \sqrt2\,\mathcal A   &  0      & \sqrt2\,\alpha_g
 \end{pmatrix}.
 \label{eq:generalized-vielbein}
\end{equation}
A lattice vector $\lambda = E\widehat N \in \Gamma_{d,d+16}$ then carries the right-moving compact momentum $p_R$, left-moving compact momentum $p_L$, and gauge momentum $P$ given by
\begin{equation}
 \begin{pmatrix} p_R \\ p_L \\ P \end{pmatrix} = E\widehat N\,,
 \qquad\text{with}\qquad
 p_L^2 + P^2 - p_R^2 = \widehat N^\top \widehat\eta\,\widehat N\,.
 \label{eq:momentum-convention}
\end{equation}
In these terms, the moduli-dependent generalized metric is defined by
\begin{equation}
 \mathcal H = E^\top E\,.
 \label{eq:H-general-full}
\end{equation}
It is possible to show that the continuous Narain moduli space is the double coset~\cite{GrootNibbelink:2017usl}
\begin{equation}
 \mathcal M_d =
  O(d)\x O(d+16)\backslash O_{\widehat\eta}(d,d+16;\mathds R)/O_{\widehat\eta}(d,d+16;\Z{})\,,
 \label{eq:Narain-moduli-space}
\end{equation}
where the discrete group $O_{\widehat\eta}(d,d+16;\Z{})$ is the heterotic T-duality group of the compactification.

As a next step, let us now construct a Narain orbifold with the order-$N$ Abelian point group $P$ in the chiral coordinate basis generated by the twist~\cite{Narain:1986qm,Narain:1990mw,GrootNibbelink:2017usl}
\begin{equation}
 \Theta  = \operatorname{diag}(\theta_R,\theta_L,\theta_{\rm g}) \in P\,,
 \qquad \Theta^N=\Id \,,
\label{eq:twist}
\end{equation}
where $\theta_R,\theta_L\in O(d)$ act on the geometric chiral coordinates and $\theta_{\rm g}$ acts on the sixteen left-moving gauge coordinates.
In the Narain (integer) basis, we define the Narain twist as
\begin{equation}
 \widehat\Theta := E^{-1}\Theta E \,.
 \label{eq:Theta-conjugation}
\end{equation}
Two conditions should be imposed. First, the twist must be an integral lattice isometry,
\begin{equation}
 \widehat\Theta^N=\Id\,,
 \qquad
 \widehat\Theta^\top\widehat\eta\,\widehat\Theta\stackrel!=\widehat\eta
 \qquad\text{with}\qquad
 \widehat\Theta\in O_{\widehat\eta}(d,d+16;\Z{})\,.
 \label{eq:theta-lattice-conditions}
\end{equation}
Second, the Narain twist must leave the chosen compactification background invariant, which implies that the generalized metric must be invariant, i.e.
\begin{equation}
 \widehat\Theta^\top\mathcal H\,\widehat\Theta\stackrel!=\mathcal H\,.
 \label{eq:H-fixed-general}
\end{equation}
As $\mathcal H$ is moduli-dependent, this condition leads to geometrically fixing (at least some of) the torus moduli.

The Narain point group can be extended to the Narain space group
$S_{\rm Narain}$ by including translations along the Narain lattice
$\Gamma_{d,d+16}$, as well as possible fractional translations
$E\widehat V$ with $E\widehat V\notin\Gamma_{d,d+16}$.
The components of $\widehat V$ are assumed to be rational, such that
$N E\widehat V\in\Gamma_{d,d+16}$, ensuring that the shift has finite
order modulo the Narain lattice. In general, the space group is
generated by the point-group generator $\Theta$ together with the
translation $E\widehat V$. We denote the combined generator by
$g_0=(\Theta,E\widehat V)$. Its $k$-th power is given by
$g_0^k=(\Theta^k,E\widehat V_k)$, where
\begin{equation}
  \widehat V_k := \sum_{j=0}^{k-1}\widehat\Theta^j\widehat V
  \qquad\text{and}\qquad
  \widehat V_0:=0\,,
\end{equation}
and $\widehat\Theta$ is defined in \Cref{eq:Theta-conjugation}.
A general element of the Narain space group can therefore be written as
\begin{equation}
  g=(\Theta^k,E(\widehat N+\widehat V_k))
  \in S_{\rm Narain}\,,
  \qquad
  E\widehat N\in\Gamma_{d,d+16}\,,
  \qquad k=0,\ldots,N-1\,.
\end{equation}
The corresponding orbifold is obtained by promoting the toroidal
boundary condition~\eqref{eq:torus-cond} to an invariance under the
action of the full space group,
\begin{equation}
\label{eq:orbifold-cond}
  Y\sim gY
  :=\Theta^kY+E(\widehat N+\widehat V_k)\,.
\end{equation}
It is often convenient to express the space group in the Narain-lattice
basis. We denote the corresponding group by $\widehat S_{\rm Narain}$,
whose elements are
$\widehat g=(\widehat\Theta^k,\widehat N+\widehat V_k)$, with
$\widehat\Theta$ defined in \Cref{eq:Theta-conjugation}.

In this work, we restrict ourselves to orbifolds with
$\theta_{\rm g}=\Id_{16}$. While conventional symmetric orbifolds
satisfy $\theta_R=\theta_L$, we focus instead on asymmetric orbifolds
with $\theta_R\neq\theta_L$, and, more specifically, on the \textit{one-sided orbifolds}, which we define by setting
$\theta_R=\theta\in O(d)$ and $\theta_L=\Id_d$.
Furthermore, we restrict the shift vector to the form
\begin{equation}
\label{eq:shift-no-rototranslations}
  \widehat V=(0^d,0^d,V_{\rm g})^\top\,,
\end{equation}
where $0^d$ denotes a $d$-dimensional zero vector and
$V_{\rm g}\in\mathbb{Q}^{16}$ is a rational shift vector, called {\it shift embedding of the orbifold}, in the gauge degrees
of freedom. This choice ensures that the fractional translation acts
only on the gauge degrees of freedom and does not induce any
translations in the compact dimensions. Consequently, our orbifold
construction involves no roto-translations.\footnote{Roto-translations combine nontrivial rotations with nontrivial
translations outside the toroidal lattice, both acting on the same
subspace. However, we only consider orbifolds in which nontrivial rotations $\theta_R$ act on $y_R$
without accompanying translations, while nontrivial shifts $V_{\rm g}$
act on the gauge degrees of freedom $Y_L^{\rm g}$ without any
accompanying rotation, $\theta_{\rm g}=\Id_{16}$.}
Further, it follows that $\widehat\Theta\widehat V=\widehat V$, so that
$\widehat V_k=k\widehat V$ in our models.

We also impose the restriction of vanishing Wilson lines, $\mathcal A=0$. Under this condition, it may sometimes be convenient to treat the $d+d$ dimensions of the geometric compactification separately from the gauge sector. The properties of the compact subsector can be expressed with
\begin{equation}
 \widehat N = \binom{n}{m}\,,
 \qquad
 \widehat\eta = \begin{pmatrix}0&\Id_d \\ \Id_d&0\end{pmatrix}\,.
 \label{eq:nm-convention}
\end{equation}
The $2d\x2d$-dimensional vielbein~\eqref{eq:generalized-vielbein} becomes
\begin{equation}
 E = \frac1{\sqrt2}
 \begin{pmatrix}
 e+e^{-\top}\mathcal C^\top & -e^{-\top} \\
 e-e^{-\top}\mathcal C^\top &  e^{-\top}
 \end{pmatrix} =
 \frac1{\sqrt2}
 \begin{pmatrix}
 e^{-\top}(G-B) & -e^{-\top} \\
 e^{-\top}(G+B) &  e^{-\top}
 \end{pmatrix},
 \label{eq:generalized-vielbein2}
\end{equation}
which yields the generalized metric in the lattice basis
\begin{equation}
 \mathcal H(G,B) = E^\top E =
 \begin{pmatrix}
  G-BG^{-1}B & -BG^{-1} \\
  G^{-1}B    & G^{-1}
 \end{pmatrix}\,,
 \qquad\text{such that}\quad
 \mathcal H\,\widehat\eta\,\mathcal H = \widehat\eta\,.
 \label{eq:generalized-metric}
\end{equation}
It will be important to know the T-duality group in this subspace, which is just $O_{\widehat\eta}(d,d;\Z{})$.

\subsection{Narain fixed points and physical equivalence}
\label{sec:fixed-methods}

Let us now address the question of identifying the fixed points associated with physically inequivalent states in the Narain formalism.
Consider a particular Narain space-group element $\widehat g =(\widehat\Theta,\widehat V+\widehat N)$. Then, a Narain fixed point $\widehat Y_{\rm fix} := E^{-1}Y_{\rm fix}$ in the Narain-lattice basis associated with $\widehat g$ obeys
\begin{equation}
 \widehat Y_{\rm fix} \stackrel!= \widehat g\, \widehat Y_{\rm fix} = \widehat\Theta\widehat Y_{\rm fix} + \widehat V+\widehat N
 \quad\iff\quad
 (\Id-\widehat\Theta)\widehat Y_{\rm fix} =\widehat V+\widehat N\,.
 \label{eq:fpcondition-new}
\end{equation}
When $\Id-\widehat\Theta$ is singular (as is always the case in one-sided asymmetric orbifolds where $\theta_L=\Id_d$ leaves all left-moving directions untwisted), its kernel gives the continuous fixed subspace (the invariant torus) and only the complementary transverse directions contain discrete fixed-point data.

There are two methods for solving \Cref{eq:fpcondition-new} and determining the Narain fixed points of the orbifold. As we shall see, when $\Id-\widehat\Theta$ has a non-trivial kernel, both methods have the drawback that they yield sets of geometrically inequivalent fixed points that correspond to physically equivalent states. After describing these methods, we introduce a procedure in \Cref{sec:phys-equiv-fp} to avoid this overcounting of fixed points by restricting to those corresponding only to physically inequivalent states.

\subsubsection{Projector method}

Following Ref.~\cite[discussion around Eq.~(4.15)]{GrootNibbelink:2020dib}, the fixed points of the orbifold in the Narain formalism can be obtained through the
invariant and transverse projectors
\begin{equation}
 \widehat{\mathcal P}_{\Theta}^{\parallel} :=\frac1N\sum_{k=0}^{N-1}\widehat\Theta^k
 \qquad\text{and}\qquad
 \widehat{\mathcal P}_{\Theta}^{\perp}:=\Id-\widehat{\mathcal P}_{\Theta}^{\parallel}\,.
 \label{eq:projectors-new}
\end{equation}
$\widehat{\mathcal P}_{\Theta}^{\parallel}$ projects vectors onto the invariant subspace where the twist acts trivially. Since the translations on the right-hand side of \Cref{eq:fpcondition-new} can have no component along the invariant directions, consistency requires
\begin{equation}
 \widehat{\mathcal P}_{\Theta}^{\parallel}(\widehat V+\widehat N)=0\,,
 \label{eq:projector-restriction}
\end{equation}
and the fixed-point equation becomes
\begin{equation}
  (\Id-\widehat\Theta)\widehat Y_{\rm fix} = \widehat{\mathcal P}_{\Theta}^{\perp}(\widehat V+\widehat N)\,.
\end{equation}
Using this information, it is possible to obtain the formal solution~\cite{GrootNibbelink:2020dib} lying entirely in the transverse subspace ($\widehat{\mathcal P}_\Theta^\parallel \widehat Y_{\rm fix} = 0$)
\begin{equation}
 \widehat Y_{\rm fix} =\sum_{k=0}^{N-1}\frac{k}{N}
 \left(\widehat{\mathcal P}_{\Theta}^{\parallel}-\widehat\Theta^k\right) (\widehat V+\widehat N)\,.
 \label{eq:GNformula-new}
\end{equation}
By varying the integer vectors $\widehat N$ while respecting \Cref{eq:projector-restriction}, one obtains a set of candidate fixed points. One then filters these candidates by retaining only one representative from each class of geometrically equivalent fixed points differing by an element of $\Z{}^{2d+16}$.

\subsubsection{Null-space method}

An alternative second method is based on the explicit identification of the null space $\mathcal N=\ker(\Id-\widehat\Theta)$. Once $\mathcal N$ is identified, one obtains a basis $\{\alpha_i\}$ of the orthogonal complement $\mathcal N^\perp$ (with respect to the Narain inner product in $\mathds R^{2d+16}$). Then, the ansatz
\begin{equation}
  \widehat Y_{\rm fix} = \sum_i c_i \alpha_i
\end{equation}
is substituted into the fixed-point \Cref{eq:fpcondition-new}, solving for the real coefficients $c_i$.
This yields a set of transverse fixed-point solutions, which, as in the projector method, can first be grouped modulo integer vectors in $\mathcal N^\perp \cap \Z{}^{2d+16}$.

This direct method can be more computationally demanding, especially for $d>2$.

\subsubsection{Fixed points associated with physical states}
\label{sec:phys-equiv-fp}

Unfortunately, if $\Id-\widehat\Theta$ has a non-trivial kernel, both the previous methods overcount the number of physically inequivalent fixed points because they restrict $\widehat Y_{\rm fix}$ to the transverse subspace ($\widehat{\mathcal P}_\Theta^\parallel \widehat Y_{\rm fix} = 0$). If we shift a full Narain coordinate by an arbitrary integral lattice vector $\widehat L \in \Z{}^{2d+16}$, its transverse projection $\widehat Y_{\rm fix}$ shifts by $\widehat{\mathcal P}_\Theta^\perp \widehat L$, which generally has \emph{fractional} rather than integer entries. Consequently, filtering transverse solutions $\widehat Y_{\rm fix}$ only modulo $\Z{}^{2d+16}$ misses equivalences generated by lattice translations $\widehat L$ that straddle both the invariant and transverse subspaces.

To impose the exact equivalence directly in terms of the lattice translation vectors $\widehat N$, note that shifting $\widehat Y_{\rm fix} \mapsto \widehat Y_{\rm fix} + \widehat L$ by any integral Narain lattice vector $\widehat L \in \Z{}^{2d+16}$ changes $\widehat N$ in \Cref{eq:fpcondition-new} according to
\begin{equation}
 \widehat N\longmapsto
 \widehat N+(\Id-\widehat\Theta)\widehat L\,,
 \qquad \widehat L\in\Z{}^{2d+16}\,,
 \label{eq:fixed-equivalence}
\end{equation}
without changing the physical boundary condition (since the space-group elements $(\widehat\Theta, \widehat V + \widehat N)$ and $(\widehat\Theta, \widehat V + \widehat N + (\Id-\widehat\Theta)\widehat L)$ are conjugate in $\widehat S_{\rm Narain}$)~\cite{Dixon:1985jw,Dixon:1986jc}. Thus, the raw output of the projector or null-space method must be quotiented by this residual lattice equivalence.
For our shift in \Cref{eq:shift-no-rototranslations}, it is useful to define the translation sublattice
\begin{equation}
\label{eq:translationSublattice}
 \Lambda_\Theta :=
 \left\{\widehat N\in\Z{}^{2d+16}\;\middle|\;
 \widehat{\mathcal P}_{\Theta}^{\parallel}\widehat N=0\right\},
\end{equation}
and the finite Abelian group of inequivalent Narain fixed-point classes
\begin{equation}
 \mathcal A_\Theta :=
 \Lambda_\Theta/(\Id-\widehat\Theta)\Z{}^{2d+16}\,.
 \label{eq:ATheta-general}
\end{equation}
This last quotient is the crucial step that reconciles the projector and null-space methods: the two algorithms may generate very different-looking transverse representatives, but after imposing \Cref{eq:fixed-equivalence} they yield the exact same finite set $\mathcal F$ of inequivalent Narain fixed-point classes. The explicit verifications for all benchmark orbifolds considered in this work are collected in \Cref{app:fixed-points}.


\subsection{Twisted degeneracy}
\label{sec:degeneracy}

For an asymmetric orbifold, modular invariance of the one-loop partition function determines the bosonic twisted-ground-state degeneracy~\cite{Narain:1986qm,Narain:1990mw}:
\begin{equation}
 D = \sqrt{\frac{\det'(\Id-\theta_L)\,\det'(\Id-\theta_R)}{|I^*/I|}},
 \label{eq:degeneracy-general}
\end{equation}
where $I = \ker(\Id-\Theta)\cap\Gamma_{d,d+16}$ (or, in the integer lattice basis, $\ker(\Id-\widehat\Theta)\cap\Z{}^{2d+16}$)
is the twist-invariant sublattice of the Narain lattice, $I^*$ is its dual lattice, $|I^*/I|$ is the order of its discriminant group (counting fractional weight cosets modulo $I$; see \Cref{app:lattice-toolkit}), and the prime in the determinants indicates that unit eigenvalues are omitted.\footnote{When the invariant sublattice factorizes into orthogonal left- and right-moving parts, the discriminant order factorizes correspondingly as $|I^*/I|=|I_L^*/I_L|\,|I_R^*/I_R|$.}

For the pure Narain twists (i.e.\ without roto-translations), as we consider in this work, the relation between
\Cref{eq:ATheta-general,eq:degeneracy-general} is in
fact general. Let $K$ be the {\it coinvariant sublattice}, i.e.\ the orthogonal sublattice on which $\Theta$ acts without leaving fixed directions. Since the Narain lattice $\Gamma_{d,d+16}$ is self-dual, its orthogonal sublattices $I$ and $K$ have isomorphic finite quotients, $I^*/I\simeq K^*/K$, and projecting $\Gamma_{d,d+16}$ onto the $K$ directions yields the dual lattice $K^*$ (as explained in \Cref{sec:generic-IK} and \Cref{app:lattice-toolkit}).
Consequently,
\begin{equation}
\label{eq:ATheta-Dsquare}
 |\mathcal A_\Theta|  =  \frac{\det'(\Id-\widehat\Theta)}{|I^*/I|}
                      =  \frac{  \det'(\Id-\theta_L)\det'(\Id-\theta_R)}{|I^*/I|} = D^2 \,.
\end{equation}
Here, the second equality uses $\widehat\Theta=E^{-1}\Theta E$ and focuses on the compact dimensions.\footnote{Equivalently,
$\Lambda_\Theta\simeq K$ and
$(\Id-\Theta)\Gamma_{d,d+16}
=(\Id-\Theta)K^*$, so that
$|\mathcal A_\Theta|
=[K:(\Id-\Theta)K^*]$.
The isomorphism of the discriminant groups of primitive orthogonal complements in a self-dual lattice is a standard lattice-theoretic
result; see \Cref{app:lattice-toolkit} for a pedagogical guide into some of these concepts, or e.g.\ Refs.~\cite{Nikulin:1980,ConwaySloane:1999} for a more mathematically formal discussion.}

The physical interpretation of this square root goes back to the original asymmetric-orbifold construction of Narain, Sarmadi, and Vafa~\cite{Narain:1986qm,Narain:1990mw}. In an asymmetric orbifold, there are no geometric fixed points in target space; instead, the $D^2$ classes in $\mathcal A_\Theta$ label discrete momentum--winding shifts of the twisted string. Because left- and right-moving coordinates are twisted differently, the vertex operators that emit untwisted states and shift a twisted state along different directions of $\mathcal A_\Theta$ pick up worldsheet phases (such as $\e^{2\pi\I/N}$ for an order-$N$ twist) and do not commute~\cite{Narain:1986qm,Narain:1990mw,Erler:1991an}. Consequently, these $D^2$ shift operators cannot be diagonalized simultaneously: they furnish a $D^2$-dimensional reducible representation that decomposes into $D$ identical irreducible representations of dimension $D$.
This $D$-dimensional representation describes the twisted ground-state multiplicity, sometimes called the zero-mode degeneracy. Once gauge and oscillator quantum numbers are fixed to give massless twisted states, we denote their multiplicity space by $\mathcal H_\Theta$, with
\begin{equation}
\label{eq:phase-Hilbert-general}
   \dim\mathcal H_\Theta = \sqrt{|\mathcal A_\Theta|} = D\,.
\end{equation}
Thus, the $D^2$ Narain classes in $\mathcal A_\Theta$ give non-commuting shift operators acting on $D$ states, rather than labeling $D^2$ independent matter families.
The allowed gauge and oscillator quantum numbers select the massless twisted multiplets, each with this $D$-fold multiplicity.

\subsection{Geometric moduli fixing and rigid orbifolds}
\label{sec:rigidity}

To show under what circumstances, moduli can be geometrically fixed leading to {\it rigid} orbifolds, let us ignore here the gauge degrees of freedom.
Let $\chi_R$ and $\chi_L$ denote the characters of the right- and left-moving representations of the point group $P$. The tangent-space analysis of Ref.~\cite{GrootNibbelink:2017usl} gives the number of real orbifold-invariant Narain moduli as
\begin{equation}
\dim\mathcal M_P =\langle\chi_R,\chi_L\rangle
                 =\frac1{N}\sum_{g\in P}\chi_R(g)\chi_L(g)^*\,.
 \label{eq:moduli-character}
\end{equation}
The number of geometrically fixed moduli is therefore
$d^2-\dim\mathcal M_P$ when only the geometric $O_{\widehat\eta}(d,d)$ sector is considered. \Cref{eq:moduli-character} allows us to state that
all Narain moduli in the compact space are frozen if and only if the left- and right-moving representations of $P$ share no common irreducible component.

In particular, in the case of one-sided asymmetric orbifolds that we study here, we have
\begin{equation}
 \theta_L = \Id_d\,,
 \qquad
 \ker(\Id_d-\theta_R) = 0
 \qquad\Longrightarrow\qquad
 \dim\mathcal M_P = 0\,.
 \label{eq:one-sided-rigid}
\end{equation}
To understand this physically, $\ker(\Id_d-\theta_R) = 0$ implies that there are no $P$-invariant right-moving coordinates, whereas all left-moving coordinates are $P$-invariant singlets; hence left- and right-movers share no common representation. Thus, all one-sided benchmark models that we study in this work are rigid Narain backgrounds with all moduli geometrically fixed in the compact space, as in other asymmetric constructions~\cite{Faraggi:2023mkn,Angelantonj:2024jtu,Aldazabal:2025zht,Aldazabal:2026hix}.

\section{$\Z3$ benchmark orbifolds and Narain fixed points}
\label{sec:benchmarks}

This section combines the explicit orbifold constructions with the Narain fixed-point analysis.
The symmetric $\mathds T^2/\Z3$ model is included as a reference case. The main cases are the one-sided asymmetric orbifolds $\mathds T^2/\Z3$ with $\SU3$ compact lattice, $\mathds T^6/\Z3$ with factorizable $(\SU3)^3$ lattice, and $\mathds T^6/\Z3$ with non-factorizable $\E6$ lattice.

\subsection{General structure of one-sided rigid $\Z3$ orbifolds}
\label{sec:one-sided-general}

The construction below realizes standard concepts from integral lattice theory within the heterotic Narain formalism; for mathematical background, we refer to our pedagogical summary in \Cref{app:lattice-toolkit}, as well as to Nikulin~\cite{Nikulin:1980} and Conway--Sloane~\cite{ConwaySloane:1999} for a more formal discussion. From the string perspective, the positive- and negative-definite sublattices of $\Gamma_{d,d}$ correspond to purely left- and right-moving momentum lattices (at a point of enhanced gauge symmetry), and the requirement that the chiral twist act crystallographically as an integer matrix on the full self-dual Narain lattice fixes the torus metric $G_*$ and discretizes the Kalb--Ramond field $B_*$.

Let $R$ be a positive-definite even root lattice of rank $d$ with simple-root basis $\boldsymbol\alpha=(\alpha_1\ \cdots\ \alpha_d)$ and Cartan matrix $Q=\boldsymbol\alpha^\top\boldsymbol\alpha$. In our one-sided models, the non-trivial coordinate-space rotation is denoted by $\theta$, so that $\theta_R=\theta$ and $\theta_L=\Id_d$. A crystallographic action means that $\theta$ preserves the lattice $R$ and is therefore represented by an integer matrix $\vartheta \in \GL{d,\Z{}}$ in the simple-root basis,
\begin{equation}
 \theta\,\boldsymbol\alpha=\boldsymbol\alpha\,\vartheta\,,
 \qquad
 \vartheta\in\Aut(R)\,,
 \label{eq:theta-vartheta-basis}
\end{equation}
where $\Aut(R)$ is the group of lattice automorphisms preserving $Q$. For an order-three twist,
\begin{equation}
 \vartheta^3=\Id_d\,,
 \qquad \vartheta^\top Q\vartheta=Q\,,
 \qquad \vartheta^2+\vartheta+\Id_d=0\,.
 \label{eq:vartheta-general-Z3}
\end{equation}
This is the standard crystallographic condition in toroidal and Narain orbifolds~\cite{Narain:1986qm,Narain:1990mw,GrootNibbelink:2017usl}.

For a root-lattice compactification, the purely left- and right-moving momenta lie on $R$ when we normalize the geometric torus metric as (we assume the Regge slope $\alpha'=1$)
\begin{equation}
 G_*=\frac12Q\,.
 \label{eq:root-metric-general}
\end{equation}
Because $Q$ has off-diagonal entries $-1$, $G_*$ is half-integral. To obtain an integer Narain twist matrix, we turn on a quantized $B$-field $B_*$ and define the background matrix
\begin{equation}
 \mathcal E  :=  G_*+B_*\,,
 \qquad\text{such that}\qquad
 \mathcal E+\mathcal E^\top = Q\,.
 \label{eq:polarization-general}
\end{equation}
Whenever $B_*$ is chosen such that $\mathcal E \in M_d(\Z{})$ has integer entries (so that the half-integer parts of $G_*$ and $B_*$ cancel), we refer to $\mathcal E$ as an {\it integral background matrix}. Two such choices with the same symmetric part $G_*$ differ by an integral antisymmetric matrix and hence by a discrete T-duality shift of the $B$-field.

To express the one-sided twist $\Theta = \diag(\theta,\Id_d)$ in the Narain $(n,m)$ lattice basis via $\widehat\Theta = E^{-1}\Theta E$, we introduce the dual-lattice twist $\vartheta_*$ and the transition matrix $\mathsf C_\vartheta$:
\begin{equation}
 \vartheta_* = Q\vartheta Q^{-1} = \vartheta^{-\top}\,,
 \qquad
 \mathsf C_\vartheta = Q^{-1}(\Id-\vartheta_*) = (\Id-\vartheta)Q^{-1}\,.
 \label{eq:C-general}
\end{equation}
When $\mathsf C_\vartheta$ and $\mathcal E$ are integer matrices, direct evaluation of $E^{-1}\Theta E$ using the vielbein~\eqref{eq:generalized-vielbein2} yields the manifestly integral Narain twist matrix $\widehat\Theta \in O_{\widehat\eta}(d,d;\Z{})$ given by
\begin{equation}
 \widehat\Theta =
 \begin{pmatrix}
 \Id-\mathsf C_\vartheta\mathcal E^\top       & \mathsf C_\vartheta\\
 \mathcal E\mathsf C_\vartheta\mathcal E^\top & \Id-\mathcal E\mathsf C_\vartheta
 \end{pmatrix},
 \label{eq:theta-manifest-general}
\end{equation}
which automatically satisfies $\widehat\Theta^3=\Id_{2d}$ and $\widehat\Theta^\top\widehat\eta\widehat\Theta=\widehat\eta$. This is the explicit Narain-basis realization of the one-sided asymmetric construction~\cite{Narain:1986qm,Narain:1990mw}. To separate the untwisted left-moving sector from the twisted right-moving sector, we define the $2d\x d$ sublattice embedding matrices
\begin{equation}
 B_I := \binom{\Id_d}{\mathcal E^\top}
 \qquad\text{and}\qquad
 B_K := \binom{\Id_d}{-\mathcal E},
 \label{eq:BI-BK-general}
\end{equation}
which obey
\begin{equation}
 B_I^\top\widehat\eta B_I = Q\,,
 \qquad
 B_K^\top\widehat\eta B_K = -Q\,,
 \qquad
 B_I^\top\widehat\eta B_K = 0\,.
 \label{eq:BI-BK-Gram-general}
\end{equation}
Physically, the columns of $B_I$ have $p_R=0$ and span the purely left-moving invariant sublattice $I$ ($\widehat\Theta B_I = B_I$), while the columns of $B_K$ have $p_L=0$ and span the purely right-moving coinvariant sublattice $K$ ($\widehat\Theta B_K = B_K \vartheta$). Thus, in the $K\oplus I$-adapted basis $\mathcal B:=(B_K, B_I)$, the Narain twist is block-diagonal,\footnote{The notation $R(-1)$ means the same underlying Abelian group as $R$ with its bilinear form multiplied by $-1$ (reflecting the minus sign in $p_L^2 - p_R^2$). Note that the matrix $\mathcal B$ has $|\det\mathcal B| = \det Q > 1$ and is therefore not unimodular over $\Z{}$: its columns form an integral basis of the finite-index sublattice $K\oplus I \subset \Gamma_{d,d}$, while providing a rational basis of the full Narain lattice $\Gamma_{d,d}$. The fractional weight vectors needed to complete $K\oplus I$ into the self-dual lattice $\Gamma_{d,d}$ are precisely the ``glue vectors'' discussed in \Cref{sec:generic-IK}~\cite{Nikulin:1980,ConwaySloane:1999}. Note that, in terms of the generalized vielbein $E$ and the geometric vielbein $e$, one also has $\mathcal B=\sqrt2\,E^{-1}(e\oplus e)$.} i.e.
\begin{equation}
 \mathcal B^{-1}\widehat\Theta\mathcal B
 =\diag(\vartheta,\Id_d)\,,
 \qquad I  \simeq  R\,,
 \qquad K  \simeq  R(-1)\,.
 \label{eq:blockTheta-general-construction}
\end{equation}

Two consequences of this discussion will be used repeatedly in the following. First, \Cref{eq:one-sided-rigid} gives $\dim\mathcal M_P=0$, so all continuous Narain moduli are frozen. Second, finding all consistent discrete $B$-field backgrounds at fixed $G_* = Q/2$ reduces to requiring that all four $d\x d$ blocks of $\widehat\Theta$ in \Cref{eq:theta-manifest-general} be integer matrices. If $\mathsf C_\vartheta\in \GL{d,\Z{}}$ is unimodular ($|\det\mathsf C_\vartheta|=1$), integrality of the lower-right block $\Id - \mathcal E\mathsf C_\vartheta$ immediately forces $\mathcal E = G_* + B_*$ itself to be an integer matrix. Hence the allowed $B$-field class is unique modulo integral shifts. If $|\det\mathsf C_\vartheta|>1$, additional fractional candidates for $B$ may survive the linear integrality conditions $\mathsf C_\vartheta\mathcal E^\top, \mathcal E\mathsf C_\vartheta \in M_d(\Z{})$ and must then be tested against the quadratic lower-left block $\mathcal E\mathsf C_\vartheta\mathcal E^\top$. The $\E6$ model below is precisely of this second type.

Once an integral \Z3 twist $\widehat\Theta$ is fixed, positivity of the generalized metric and the definite signatures of $I$ (where $\widehat\Theta = \Id$) and $K$ (where $\widehat\Theta^2 + \widehat\Theta + \Id = 0$) uniquely fix the $\Z2$ grading $\mathcal Z=\widehat\eta^{-1}\mathcal H_*$ to $+1$ on $I$ and $-1$ on $K$. For an order-three one-sided twist, since $\frac13(2\widehat\Theta + 2\widehat\Theta^2 - \Id)$ also acts as $+1$ on $I$ and $-1$ on $K$, we obtain the closed-form expression (see also \Cref{sec:HmetricAsymmetricZ3})
\begin{equation}
\label{eq:Hstar-general}
  \mathcal H_* = \frac13\widehat\eta \left(2\widehat\Theta+2\widehat\Theta^2-\Id\right)\,.
\end{equation}
This gives a second, basis-independent proof that the compatible generalized metric $\mathcal H_*$ is completely isolated in moduli space.

\subsection{Symmetric \texorpdfstring{$\mathds T^2/\Z3$}{T2/Z3} orbifold with \texorpdfstring{$\SU3$}{SU(3)} lattice}
\label{sec:symmetric-A2}

At the standard $\SU3$ complex-structure point, one may take the symmetric Narain twist
\begin{equation}
 \widehat\Theta_{\rm sym} =
 \begin{pmatrix}
 0&-1&0&0\\
 1&-1&0&0\\
 0&0&-1&-1\\
 0&0&1&0
 \end{pmatrix}.
 \label{eq:theta-symmetric-A2}
\end{equation}
Both chiralities are rotated equally ($\theta_R = \theta_L$). The complex-structure modulus is fixed to the $\SU3$ value
$U=\omega:=\e^{2\pi\I/3}$, whereas the K\"ahler modulus $T$ remains unfixed. Thus, the symmetric
$\mathds T^2/\Z3$ block is not a rigid Narain point: the sector-preserving modular symmetry
contains the infinite group $\SL{2,\Z{}}_T$. This will be contrasted in \Cref{sec:arithmetic-examples,sec:flavor-results}
with the one-sided asymmetric models, for which all continuous moduli are
frozen and the modular symmetry is reduced to a finite stabilizer.

The projector method gives nine inequivalent Narain fixed-point classes in $\mathcal A_{\Theta_{\rm sym}}$, explicitly listed in
\Cref{app:fixed-points}. Because left- and right-movers are twisted identically, these nine Narain classes
are generated by three pure-winding classes, which correspond to the three geometric fixed points of $\mathds T^2/\Z3$,
and three pure-momentum classes (see \Cref{sec:traditional-benchmarks}). In agreement with $|\mathcal A_\Theta|=D^2$,
each $\mathds T^2/\Z3$ factor carries $D=\sqrt9=3$ twisted states, as geometrically described by \Cref{eq:degeneracy-general}.
For the factorized six-dimensional symmetric orbifold $\mathds T^6/\Z3 = (\mathds T^2)^3/\Z3$, this two-dimensional block
repeats three times, resulting in a total degeneracy of
\begin{equation}
  D = 3^3 = 27
\end{equation}
twisted massless families.

For later comparison we also record the standard four-dimensional spectrum of the factorized
symmetric $\mathds T^6/\Z3$ orbifold with standard gauge embedding and no Wilson lines. The unbroken gauge
group is
\begin{equation}
 G_{\rm sym}=\E6^{\rm obs}\x \SU3\x \E8^{\rm hid}.
 \label{eq:gauge-sym-standard}
\end{equation}
Note that although the underlying $\SU3^3$ torus is at a point of $\SU3^3$ gauge enhancement before orbifolding, here the left-moving compact coordinates are rotated by $\theta_L \neq \Id$, which projects out the non-Abelian compact gauge currents in four dimensions.

With the representation ordering $(\E6^{\rm obs},\SU3,\E8^{\rm hid})$, the untwisted charged
matter spectrum is
\begin{equation}
 3\,(\rep{27},\rep3,\rep1),
 \label{eq:symmetric-untwisted-spectrum}
\end{equation}
and the familiar standard-embedding twisted spectrum reads
\begin{equation}
 27\,(\rep{27},\rep1,\rep1) \oplus 81\,(\rep1,\crep3,\rep1)\,,
 \label{eq:symmetric-twisted-spectrum}
\end{equation}
with the CPT-conjugate states supplied by the inverse twisted sector.
The multiplicity $27$ in \Cref{eq:symmetric-twisted-spectrum} is the geometric fixed-point degeneracy $D=27$ of the factorized six-torus; for a single $\mathds T^2/\Z3$ plane the corresponding twisted flavor space is three-dimensional, as used in \Cref{sec:symmetric-flavor}. The $81$ $\E6^{\rm obs}$-singlet twisted oscillator multiplets include the twisted moduli associated with blow-up deformations of the orbifold singularities. One can readily verify that the spectrum is free of non-Abelian gauge anomalies.

\subsection{One-sided \texorpdfstring{$\mathds T^6/\Z3$}{T6/Z3} orbifold with factorizable \texorpdfstring{$(\SU3)^3$}{SU(3) cubed} lattice}
\label{sec:A2-benchmark}

We first examine a single two-dimensional one-sided $\mathds T^2/\Z3$ block based on the $\SU3$ root lattice before taking the full six-dimensional factorizable lattice. In the simple-root basis,
\begin{equation}
 Q_{\SU3}=\begin{pmatrix}2&-1\\-1&2\end{pmatrix},
 \qquad
 G_*^{\SU3}=\frac12Q_{\SU3},
 \qquad
 B_*^{\SU3}=\begin{pmatrix}0&\frac12\\-\frac12&0\end{pmatrix},
 \label{eq:A2-GB}
\end{equation}
and hence the integral background matrix is given by
\begin{equation}
 \mathcal E_{\SU3}=G_*^{\SU3}+B_*^{\SU3} = \begin{pmatrix}1&0\\-1&1\end{pmatrix}.
\end{equation}
The right-moving coordinate rotation $\theta$ is represented in the $\SU3$ simple-root basis by the Coxeter matrix $\vartheta_{\SU3}$; the corresponding transition matrix of \Cref{eq:C-general} is~\cite{Narain:1986qm,GrootNibbelink:2017usl}
\begin{equation}
 \vartheta_{\SU3}=\begin{pmatrix}0&-1\\1&-1\end{pmatrix},
 \qquad
 \mathsf C_{\SU3}=\begin{pmatrix}1&1\\0&1\end{pmatrix},
 \qquad \det\mathsf C_{\SU3}=1\,.
 \label{eq:A2-vartheta-C}
\end{equation}
Because $\mathsf C_{\SU3}$ is unimodular, the general argument of \Cref{sec:one-sided-general} proves immediately that the $B$-field class is unique modulo integer shifts. \Cref{eq:theta-manifest-general} then gives the Narain twist matrix in the simple-root lattice basis
\begin{equation}
 \widehat\Theta_{\SU3} =
 \begin{pmatrix}
 0&0&1&1\\
 0&0&0&1\\
 1&0&0&-1\\
 -1&1&1&1
 \end{pmatrix}\,.
 \label{eq:theta-A2-sr}
\end{equation}
From the Narain twist of \Cref{eq:theta-A2-sr}, either of the two methods of \Cref{sec:fixed-methods} yields three candidate fixed points (a naive projector scan modulo $\Z{}^4$ gives three transverse representatives). If we label the candidates as $\widehat{Y}_{\rm fix}^{(1)}$, $\widehat{Y}_{\rm fix}^{(2)}$ and $\widehat{Y}_{\rm fix}^{(3)}$ (these candidates are shown in \Cref{eq:A2-null-app,eq:A2-proj-app}), the fixed point condition~\eqref{eq:fpcondition-new} relates them to the specific elements of the Narain lattice $\widehat{N}^{(1)}$, $\widehat{N}^{(2)}$ and $\widehat{N}^{(3)}$, respectively. The explicit relations are
\begin{equation}
(\Id-\widehat\Theta_{\SU3})\widehat{Y}_{\rm fix}^{(j)}=\widehat{N}^{(j)}\,,\qquad j=1,2,3\,.
\end{equation}
As mentioned in \Cref{sec:phys-equiv-fp}, there is a residual lattice equivalence~\eqref{eq:fixed-equivalence} among these candidates, which has to be taken into account. We notice that $\widehat N^{(1)}=(0,0,0,0)$, $\widehat{N}^{(2)}=(5,9,-5,-4)$ and $\widehat{N}^{(3)} =(5,8,-5,-3)$ coincide physically; the last two candidates are equivalent to the first by $(\Id-\widehat\Theta_{\SU3})\widehat L$ for $\widehat L^{(2)}=(5,9,0,0)$ and $\widehat{L}^{(3)}=(5,8,0,0)$, respectively. Explicitly,
\begin{equation}
\widehat{N}^{(2)} = \widehat{N}^{(1)} + (\Id-\widehat\Theta_{\SU3})\widehat L^{(2)}
\qquad\text{and}\qquad
\widehat{N}^{(3)} = \widehat{N}^{(1)} + (\Id-\widehat\Theta_{\SU3})\widehat L^{(3)}\,.
\end{equation}
Thus, all three belong to the trivial class in $\mathcal A_{\Theta_{\SU3}}$, leading to
\begin{equation}
 |\mathcal A_{\Theta_{\SU3}}|= D^2 = 1
 \qquad \implies \qquad D = 1\,.
 \label{eq:A2-D1}
\end{equation}
This simple example clearly illustrates why quotienting by $(\Id-\widehat\Theta)\Z{}^{2d}$ in \Cref{eq:fixed-equivalence} is essential when invariant directions are present.

The six-dimensional factorized model is obtained by taking the direct sum of three such $\SU3$ blocks,
\begin{equation}
 Q=Q_{\SU3}^{\oplus3}\,,\qquad
 G_*=G_*^{\SU3\,\oplus3}\,,\qquad
 B_*=B_*^{\SU3\,\oplus3}\,,\qquad
 \vartheta_{\SU3^3}:=\vartheta_{\SU3}^{\oplus3}\,.
 \label{eq:A2cubed-background}
\end{equation}
Now $\mathsf C_{\SU3^3}:=\mathsf C_{\SU3}^{\oplus3}$ is again unimodular ($\det\mathsf C_{\SU3^3}=1$). Hence the full six-dimensional $B$-field class is unique modulo integral antisymmetric shifts: all cross-block entries between different $\SU3$ planes must be integral and can be removed by T-duality shifts, while each $\SU3$ block retains the half-integral representative in~\Cref{eq:A2-GB}. This follows since the unimodular transition matrix $\mathsf C_{\SU3^3}$ forces $\mathcal E=G_*+B$ to be integral; hence all cross-block $B$ entries are removable by integer shifts. The character formula~\eqref{eq:one-sided-rigid} confirms that there are no continuous $G$, $B$, or Wilson-line deformations, and the twisted ground-state degeneracy is simply
\begin{equation}
 D=(D_{\SU3})^3=1\,.
\end{equation}
Thus, the factorizable $(\SU3)^3$ asymmetric orbifold has $D=1$.

For completeness, we also summarize the massless spectrum of this six-dimensional model~\cite{Narain:1986qm}. To satisfy level matching and modular invariance, the right-moving $\Z3$ twist is accompanied by the standard-embedding gauge shift $V_{\rm g} = V^* = \frac13(1,1,2,0^5)(0^8)$, such that $3V^*\in\Gamma_{\E8\x\E8}$. This breaks $\E8\x\E8$ to $\E6^{\rm obs}\x\SU3\x\E8^{\rm hid}$, while the untwisted left-moving $(\SU3)^3$ compact root lattice generates three additional enhanced $\SU3^{\rm enh}$ gauge factors, leaving the full four-dimensional gauge group
\begin{equation}
 G_{\SU3^3}=\E6^{\rm obs}\x \SU3\x \E8^{\rm hid} \x \SU3_1^{\rm enh}\x \SU3_2^{\rm enh}\x \SU3_3^{\rm enh} \,.
 \label{eq:gauge-A2cubed}
\end{equation}
The untwisted charged matter consists of
\begin{equation}
 3\,(\rep{27},\rep3,\rep1;\rep1,\rep1,\rep1)\,,
 \label{eq:A2cubed-untwisted-spectrum}
\end{equation}
where the semicolon separates the representations under the three enhanced $\SU3_i$ gauge groups, and the multiplicity $3$ comes from the three right-moving internal complex planes.
In the twisted sector, massless states must satisfy the left-moving mass-shell condition
\begin{equation}
   \frac12 p_L^2 + \frac12(P+V^*)^2 + N_B - 1 = 0\,,
\end{equation}
where $p_L \in I^* \simeq (\SU3^*)^3$ is the compact left-moving momentum, $P \in \Gamma_{\E8\x\E8}$ is the gauge lattice momentum, and $N_B$ is the left-moving bosonic oscillator number (all states below have $N_B=0$). Listed according to the norms $p_L^2$ and $(P+V^*)^2$, the massless twisted states are~\cite{Narain:1986qm}
\begin{subequations}
\begin{align}
 p_L^2 &=0,  & (P+V^*)^2&=2,            &&(\crep{27},\rep3,\rep1;\rep1,\rep1,\rep1)\,,
 \label{eq:A2cubed-tw-a}\\
 p_L^2&=\frac23, & (P+V^*)^2&=\frac43,  &&(\rep{27},\rep1,\rep1;\underline{\rep3,\rep1,\rep1}) \oplus (\rep{27},\rep1,\rep1;\underline{\crep3,\rep1,\rep1})\,,
 \label{eq:A2cubed-tw-b}\\
 p_L^2&=\frac43, & (P+V^*)^2&=\frac23,  &&
 (\rep1,\crep3,\rep1;\underline{\rep3,\rep3,\rep1})
 \oplus
 (\rep1,\crep3,\rep1;\underline{\crep3,\crep3,\rep1})
 \oplus
 (\rep1,\crep3,\rep1;\underline{\rep3,\crep3,\rep1})\,.
 \label{eq:A2cubed-tw-c}
\end{align}
\end{subequations}
Here, the underline denotes all distinct permutations of the three $\SU3_i$ entries. Because $D=1$, none of these representations
carries an additional twisted-family degeneracy index: the $\SU3_i$ triplets are gauge representations, not flavor
multiplicities. The inverse twisted sector supplies the CPT-conjugate states.

\subsection{One-sided \texorpdfstring{$\mathds T^6/\Z3$}{T6/Z3} orbifold with \texorpdfstring{$\E6$}{E6} lattice}
\label{sec:E6-example}

\subsubsection{Orbifold geometry}

We now turn to our main benchmark: the non-factorizable one-sided $\mathds T^6/\Z3$ orbifold on the $\E6$ root lattice. We use the standard simple-root basis with Cartan matrix
\begin{equation}
 Q  :=  Q_{\E6} =
 \begin{pmatrix}
 2&-1&0&0&0&0\\
 -1&2&-1&0&0&0\\
 0&-1&2&-1&0&-1\\
 0&0&-1&2&-1&0\\
 0&0&0&-1&2&0\\
 0&0&-1&0&0&2
 \end{pmatrix},
 \qquad \det Q = 3\,.
 \label{eq:GE6-v2}
\end{equation}
The physical torus metric is fixed at
\begin{equation}
 G_*=\frac12Q\,,
 \label{eq:E6-Gstar}
\end{equation}
and one convenient integer background matrix $\mathcal E = G_* + B_*$ is
\begin{equation}
 \mathcal E=
 \begin{pmatrix}
 1&-1&0&0&0&0\\
 0&1&-1&0&0&0\\
 0&0&1&-1&0&0\\
 0&0&0&1&0&0\\
 0&0&0&-1&1&0\\
 0&0&-1&0&0&1
 \end{pmatrix},
 \qquad
 \mathcal E+\mathcal E^\top= Q\,,
 \qquad \det\mathcal E = 1\,.
 \label{eq:E6-polarization}
\end{equation}
Thus, the quantized Kalb--Ramond $B$-field is given by
\begin{equation}
 B_* = \frac12(\mathcal E-\mathcal E^\top) =
 \begin{pmatrix}
 0&-\frac12&0&0&0&0\\
 \frac12&0&-\frac12&0&0&0\\
 0&\frac12&0&-\frac12&0&\frac12\\
 0&0&\frac12&0&\frac12&0\\
 0&0&0&-\frac12&0&0\\
 0&0&-\frac12&0&0&0
 \end{pmatrix}.
 \label{eq:GB-star-values}
\end{equation}
Ordering the fifteen independent upper-triangular entries of $B$ as
\begin{equation}
 \mathbf b = (B_{12},B_{13},B_{14},B_{15},B_{16},B_{23},B_{24},B_{25},B_{26},B_{34},B_{35},B_{36},B_{45},B_{46},B_{56})\,,
 \label{eq:B-parameter-order}
\end{equation}
we have
\begin{equation}
 \mathbf b_* = \left(-\tfrac12,0,0,0,0,-\tfrac12,0,0,0,-\tfrac12,0,\tfrac12,\tfrac12,0,0\right)\,.
 \label{eq:E6-b15}
\end{equation}

Let $c$ denote the order-twelve Coxeter matrix of $\E6$ in the chosen simple-root basis. The right-moving coordinate rotation $\theta$ is chosen so that its lattice-basis representative is the order-three automorphism $\vartheta_{\E6}=c^4$~\cite{Narain:1986qm},
\begin{equation}
 \vartheta_{\E6} =
 \begin{pmatrix}
 0&0&0&0&-1&0\\
 1&0&0&0&-1&-1\\
 1&1&0&-1&-1&-1\\
 1&0&1&-1&-1&-1\\
 1&0&0&0&-1&0\\
 0&1&0&0&-1&-1
 \end{pmatrix}\,,
 \label{eq:E6-vartheta}
\end{equation}
with
\begin{equation}
 \vartheta_{\E6}^\top Q\vartheta_{\E6}=Q\,,
 \qquad \vartheta_{\E6}^3=\Id_6\,,
 \qquad \det(x\Id_6-\vartheta_{\E6})=(x^2+x+1)^3\,.
 \label{eq:E6-vartheta-properties}
\end{equation}
Thus, $\vartheta_{\E6}$ has no eigenvalue $+1$ and hence no invariant vector. Its dual action is $\vartheta_{\E6,*}=Q\vartheta_{\E6}Q^{-1}=\vartheta_{\E6}^{-\top}$ and the transition matrix of \Cref{eq:C-general} reads
\begin{equation}
 \mathsf C_{\E6}=Q^{-1}(\Id-\vartheta_{\E6,*})=(\Id-\vartheta_{\E6})Q^{-1}
 =\begin{pmatrix}
2&3&4&3&2&2\\
2&5&7&5&3&4\\
2&5&9&7&4&5\\
1&3&5&5&3&3\\
0&1&2&2&2&1\\
1&2&4&3&2&3
\end{pmatrix},
 \quad \det\mathsf C_{\E6}=9\,.
 \label{eq:E6-C}
\end{equation}
The fact that $\mathsf C_{\E6}$ is not unimodular ($\det\mathsf C_{\E6}=9\neq 1$) is precisely why proving the uniqueness of the $B$-field class for $\E6$ is more subtle than in the $\SU3$ examples. In \Cref{eq:theta-manifest-general}, one simply sets $\mathsf C_\vartheta=\mathsf C_{\E6}$.

\subsubsection{Integral Narain twist and the unique $B$-field class}

Substituting $\mathcal E$ and $\mathsf C_{\E6}$ into \Cref{eq:theta-manifest-general} gives the $12\x 12$ integral Narain twist
\begin{equation}
\widehat\Theta=
\mbox{\scriptsize$\begin{pmatrix}
2&1&-1&-3&1&2&2&3&4&3&2&2\\
3&3&-2&-5&2&3&2&5&7&5&3&4\\
3&4&-1&-7&3&4&2&5&9&7&4&5\\
2&2&0&-4&2&2&1&3&5&5&3&3\\
1&1&0&-2&1&1&0&1&2&2&2&1\\
1&2&-1&-3&1&2&1&2&4&3&2&3\\
2&1&-1&-2&1&1&1&2&3&2&1&2\\
0&2&0&-2&1&1&0&1&2&2&1&1\\
-1&-2&2&2&-1&-2&-1&-2&-3&-2&-1&-2\\
-2&-2&0&5&-2&-2&-1&-3&-5&-4&-3&-3\\
1&1&0&-3&2&1&1&2&3&3&2&2\\
2&2&-1&-4&2&3&1&3&5&4&2&3
\end{pmatrix}$}\,,
 \label{eq:theta12-v2}
\end{equation}
which obeys $\widehat\Theta^3=\Id_{12}$ and $\widehat\Theta^\top\widehat\eta\widehat\Theta=\widehat\eta$.

Keeping $G_*=Q/2$ fixed and allowing the fifteen independent components of $B$ to vary modulo integral antisymmetric shifts, the linear integrality conditions ($\mathsf C_{\E6}\mathcal E^\top, \mathcal E\mathsf C_{\E6} \in M_6(\Z{})$) leave three candidate discrete classes. The remaining quadratic condition is the integrality of the lower-left block $\mathcal E\mathsf C_{\E6}\mathcal E^\top$ in \Cref{eq:theta-manifest-general}; it excludes the two additional fractional classes.\footnote{For fixed $G_*=Q/2$ and $\mathsf C_\vartheta=(\Id-\vartheta)Q^{-1}$, integrality of the Narain twist requires $\mathsf C_\vartheta\mathcal E^\top$, $\mathcal E\mathsf C_\vartheta$ and $\mathcal E\mathsf C_\vartheta\mathcal E^\top$ to be integral, with $\mathcal E=G_*+B$. In the $\E6$ case, the linear conditions on the 15 independent $B$ entries have Smith normal form $\operatorname{diag}(1^{14},3)$, leaving three candidates $\mathbf b^{(k)}=\mathbf b_*+\tfrac{k}{3}(1,0,0,2,1,1,1,0,2,0,1,2,1,2,1)$, $k=0,1,2$, in the ordering of \Cref{eq:B-parameter-order}. The other two are excluded by $ (\mathcal E^{(1)}\mathsf C_{\E6}\mathcal E^{(1)\top})_{12}=2/3$ and $(\mathcal E^{(2)}\mathsf C_{\E6}\mathcal E^{(2)\top})_{12}=29/3$, while $k=0$ satisfies all integrality conditions.}
Hence, $[B]=[B_*]$ is the unique crystallographic $B$-field class for the chosen $\E6$ twist.
The compatible generalized metric is equivalently given by \Cref{eq:Hstar-general},
\begin{equation}
 \mathcal H_* = \mathcal H(G_*,B_*)
 = \frac13\widehat\eta\bigl(2\widehat\Theta+2\widehat\Theta^2-\Id_{12}\bigr)\,,
 \label{eq:E6-Hstar}
\end{equation}
as expected. Hence, all continuous geometric Narain moduli are frozen, in agreement with the character argument of \Cref{sec:rigidity}.

\subsubsection{Fixed points and degeneracy of twisted states}
\label{sec:E6glue}

With the sublattice embedding matrices
\begin{equation}
 B_K = \binom{\Id_6}{-\mathcal E}\,,
 \qquad
 B_I = \binom{\Id_6}{\mathcal E^\top}\,,
 \qquad
 \mathcal B = (B_K,\, B_I)\,,
 \label{eq:BI-BK-compact}
\end{equation}
one finds
\begin{equation}
 B_I^\top\widehat\eta B_I = Q\,,
 \qquad
 B_K^\top\widehat\eta B_K = -Q\,,
 \qquad
 B_I^\top\widehat\eta B_K = 0\,,
 \qquad |\det\mathcal B|=3\,.
 \label{eq:index-three-v2}
\end{equation}
Therefore (where $\E6$ denotes the $\E6$ root lattice)
\begin{equation}
 I  \simeq  \E6\,,
 \qquad K  \simeq  \E6(-1)\,,
 \qquad [\Gamma_{6,6}:K\oplus I] = 3\,,
 \label{eq:E6-IK}
\end{equation}
and in the $K\oplus I$ basis the twist is block-diagonal:
\begin{equation}
 \mathcal B^{-1}\widehat\Theta\mathcal B
 = \begin{pmatrix}\vartheta_{\E6}&0\\0&\Id_6 \end{pmatrix}\,.
 \label{eq:blockTheta-v2}
\end{equation}
Both discriminant groups $I^*/I$ and $K^*/K$ are isomorphic to $\Z3$, and the even unimodular Narain lattice $\Gamma_{6,6}$ is obtained by gluing $K\oplus I$ along matching non-trivial discriminant classes (see \Cref{sec:generic-IK} and \Cref{app:lattice-toolkit}).

A naive scan with the projector formula~\eqref{eq:GNformula-new} modulo $\Z{}^{12}$ generates $27$ transverse representatives. After the physical lattice equivalence~\eqref{eq:fixed-equivalence} is imposed, only nine inequivalent classes remain. A compact set of row-vector representatives is displayed in \Cref{app:fixed-points}. Equivalently, the Smith normal form of $(\Id_{12}-\widehat\Theta)$ has non-zero invariant factors $(1,1,1,1,3,3)$, so
\begin{equation}
 \mathcal A_\Theta  \cong  \Z3\x\Z3\,,
 \qquad |\mathcal A_\Theta| = 9\,.
 \label{eq:E6-ATheta}
\end{equation}
The asymmetric degeneracy formula~\eqref{eq:degeneracy-general} gives
\begin{equation}
 D = \sqrt{\frac{\det(\Id-\vartheta_{\E6})}{|\E6^*/\E6|}}
   = \sqrt{\frac{27}{3}}=3\,.
 \label{eq:E6-D}
\end{equation}
This realizes $|\mathcal A_\Theta|=D^2$ from \Cref{sec:degeneracy}: the nine fixed-point classes in $\mathcal A_\Theta\cong\Z3\x\Z3$ give a three-dimensional multiplicity space $\mathcal H_\Theta$ for the massless twisted states, with $\dim\mathcal H_\Theta=D=3$.

For the standard gauge embedding $V_{\rm g} = V^*$, the unbroken four-dimensional gauge group is
\begin{equation}
 G_{\E6} = \E6^{\rm obs}\x \SU3\x \E8^{\rm hid}\x \E6^{\rm enh}.
 \label{eq:gauge-E6-model}
\end{equation}
The final factor $\E6^{\rm enh}$ is generated by the purely left-moving invariant sublattice $I\simeq \E6$ and is therefore
an enhanced gauge symmetry. The untwisted sector contains the $\mathcal N=1$ supergravity multiplet, the
vector multiplets of~\Cref{eq:gauge-E6-model}, and
\begin{equation}
 3\,(\rep{27},\rep3,\rep1;\rep1)
 \label{eq:E6-untwisted-spectrum}
\end{equation}
charged chiral multiplets. In the representation ordering $(\E6^{\rm obs},\SU3,\E8^{\rm hid};\E6^{\rm enh})$, the twisted massless states are~\cite{Ibanez:1987pj}
\begin{subequations}
\begin{align}
 p_L^2 & = 0\,,      & (P+V^*)^2&=2\,,        &&3\,(\crep{27},\rep3,\rep1;\rep1)\,,
 \label{eq:E6-spectrum-a}\\
 p_L^2 & =\frac43\,, & (P+V^*)^2&=\frac23\,,  &&3\,(\rep1,\crep3,\rep1;\rep{27}) \oplus 3\,(\rep1,\crep3,\rep1;\crep{27})\,.
 \label{eq:E6-spectrum-b}
\end{align}
\label{eq:E6-spectrum-compact}
\end{subequations}
The overall multiplicity factor of $3$ in every twisted representation is precisely the twisted-state multiplicity~\eqref{eq:E6-D}. It is a true horizontal family multiplicity,
whereas the $\rep{27}$ or $\crep{27}$ in the last entry of \Cref{eq:E6-spectrum-b} is a gauge representation under $\E6^{\rm enh}$ (arising from the $27$ minimal-norm vectors of $p_L \in \E6^*$ with $p_L^2 = 4/3$). More explicitly, after fixing the gauge and oscillator quantum numbers of any massless solution, the multiplicity of massless twisted states is
\begin{equation}
 \dim\mathcal H_\Theta=3 \,.
 \label{eq:E6-gauge-family-factorization}
\end{equation}
Thus, each gauge representation occurs in $D=3$ degenerate twisted ground states. The three-dimensional space $\mathcal H_\Theta$, rather than the nine-element set $\mathcal A_\Theta$, carries the family index.

\section{Modular symmetries from space-group automorphisms}
\label{sec:general-symmetry}

\subsection{From Narain space-group automorphisms to linear T-dualities}
\label{sec:Narain2T-dualities}

An affine transformation $(\widehat\Sigma,t)$ is an automorphism of the Narain space group $\widehat S_{\rm Narain}$ when conjugation by $(\widehat\Sigma,t)$ maps every space-group element back into $\widehat S_{\rm Narain}$. Its fractional translational part $t$ generates the traditional flavor symmetries (such as fixed-point permutations and selection-rule phases), while its rotational part $\widehat\Sigma \in O_{\widehat\eta}(d,d;\Z{})$ is a target-space T-duality transformation normalizing the orbifold point group~\cite{Baur:2019kwi,Baur:2019iai,Nilles:2020nnc}. The two roles should be kept distinct: (a) the linear normalizer generated by $\widehat\Sigma$ controls modular transformations and twisted-sector relabelings,
and (b) fractional translations $t$ supply traditional flavor symmetries in string compactifications. The corresponding finite translations and their actions on matter are constructed in \Cref{sec:traditional-translations}.

For the geometric sector of a cyclic Narain orbifold in $d$ compact dimensions, the Narain point group can be expressed as
\begin{equation}
 P = \langle\widehat\Theta\rangle ~\subset~ O_{\widehat\eta}(d,d;\Z{})\,,
 \qquad P  \cong  \Z{N}\,.
 \label{eq:point-group-general}
\end{equation}
Then, the linear normalizer and centralizer of $P$ within the T-duality group can be written directly in terms of the generator $\widehat\Theta$ as
\begin{subequations}
\begin{align}
 N_{d,d}(P)
 & := \left\{\widehat\Sigma\in O_{\widehat\eta}(d,d;\Z{})\ \middle|\
 \widehat\Sigma\widehat\Theta\widehat\Sigma^{-1}
 =\widehat\Theta^{\,k}\ \text{for some }k\in(\Z{}/N\Z{})^\x\right\},
 \label{eq:normalizer-general}\\
 C_{d,d}(P)
 & := \left\{\widehat\Sigma\in O_{\widehat\eta}(d,d;\Z{})\ \middle|\
 \widehat\Sigma\widehat\Theta\widehat\Sigma^{-1}
 =\widehat\Theta\right\}.
 \label{eq:centralizer-general}
\end{align}
\end{subequations}
This form makes explicit that a general normalizer element may permute the non-trivial twisted sectors ($\widehat\Theta \mapsto \widehat\Theta^k$), whereas a centralizer element preserves each twisted sector individually.\footnote{When the gauge lattice is nontrivially embedded and we consider the full $(2d+16)$-dimensional Narain lattice, the same normalizer and centralizer conditions are imposed within $O_{\widehat\eta}(d,d+16;\Z{})$. In the benchmark analysis below, we first determine the geometric $O_{\widehat\eta}(d,d;\Z{})$ normalizer and centralizer.}  For the $\E6$ benchmark $d=6$, so the relevant geometric T-duality group is $O_{\widehat\eta}(6,6;\Z{})$.

\subsection{Normalizer versus outer automorphism: \CP and beyond}
\label{sec:OutP}

Conjugation by $\widehat\Sigma \in N_{d,d}(P)$ defines a group homomorphism
\begin{equation}
 \Phi:N_{d,d}(P) ~\longrightarrow~ \Aut(P),
 \qquad
 \Phi(\widehat\Sigma):\widehat\Theta~\longmapsto~\widehat\Theta^{\,k}\,,
 \label{eq:Phi-general}
\end{equation}
whose kernel is precisely the centralizer $C_{d,d}(P)$. For an Abelian point group $P$, the group of inner automorphisms $\Inn(P)$ is trivial, so $\Aut(P)=\Out(P)$, and the first isomorphism theorem yields
\begin{equation}
 \frac{N_{d,d}(P)}{C_{d,d}(P)}
 ~\subseteq~\Out(P)\,.
 \label{eq:N-over-C-Out-abelian}
\end{equation}
Equality holds if and only if every abstract outer automorphism of $P$ can be realized by an integral T-duality matrix in $O_{\widehat\eta}(d,d;\Z{})$.

For a cyclic point group $P \cong \Z{N}$,
\begin{equation}
 \Out(\Z{N}) = \Aut(\Z{N})  \cong  (\Z{}/N\Z{})^\x \,.
 \label{eq:Out-ZN}
\end{equation}
An integer $k$ coprime to $N$ acts on the $r$-th twisted sector $T_r$ (associated with the twist $\widehat\Theta^{\,r}$) by mapping $T_r\mapsto T_{kr \bmod N}$. In particular, the element with $k=-1 \bmod N$ exchanges $T_r$ with its anti-twisted conjugate sector $T_{-r}$ and thus induces a physical \CP-like transformation~\cite{Baur:2019iai}. For $N=3,4,6$, the unit group $(\Z{}/N\Z{})^\x$ is isomorphic to $\Z2=\{+1,-1\}$, so sector inversion ($k=-1$) is the only non-trivial outer automorphism.\footnote{The $N=2$ case is special: $(\Z{}/2\Z{})^\x$ is trivial because $\widehat\Theta^{-1}=\widehat\Theta$. Consequently, any \CP- or mirror-like T-duality commutes with the $\Z2$ twist and resides inside $C_{d,d}(P)$ rather than in the quotient $N_{d,d}(P)/C_{d,d}(P)$.}
For other $N$, however, $(\Z{}/N\Z{})^\x$ contains elements with $k\neq\pm1$; for example, $(\Z{}/5\Z{})^\x\cong\Z4$ and $(\Z{}/8\Z{})^\x\cong\Z2\x\Z2$. Whenever such a $k\neq \pm 1$ lies in $\Out(P)$, the Narain lattice realizes a genuine duality permutation between \emph{non-conjugate} twisted sectors (e.g.\ $T_1 \mapsto T_2$ in a $\Z5$ orbifold), generalizing the familiar \CP sector inversion. In a full heterotic model, gauge embeddings, Wilson lines, and worldsheet cocycles can further constrain which elements of $\operatorname{im}\Phi$ survive in the low-energy effective theory.

\subsection{Centralizer from the \texorpdfstring{$K\oplus I$}{K+I} decomposition}
\label{sec:generic-IK}

\Cref{eq:blockTheta-general-construction} already puts the
one-sided asymmetric twist in the form most useful for determining its
centralizer. In the $K\oplus I$-adapted basis $\mathcal B = (B_K\ B_I)$,
\begin{equation}
 \mathcal B^{-1}\widehat\Theta\mathcal B
 =
 \begin{pmatrix}
   \vartheta & 0\\
   0 & \Id_d
 \end{pmatrix}\,,
 \label{eq:blockTheta-centralizer}
\end{equation}
where the non-trivial order-$N$ rotation $\vartheta$ acts solely on the right-moving coinvariant sublattice $K$ (the twisted sublattice),
whereas the left-moving invariant sublattice $I$ is held fixed pointwise. Intrinsically, these two primitive integral
sublattices of the Narain lattice $\Gamma_{d,d}$ (which is now simply identified, in the Narain basis, as the set of elements $\widehat N\in\Z{}^{2d}$) are defined by
\begin{equation}
 I=\ker(\Id-\widehat\Theta)\cap \Gamma_{d,d}
 \qquad
 \text{and}
 \qquad
 K=I^\perp\cap \Gamma_{d,d} \,.
 \label{eq:IK-general}
\end{equation}
For the order-three models considered below one may equivalently write
$K=\ker(\Id+\widehat\Theta+\widehat\Theta^2)\cap \Gamma_{d,d}$.
The explicit bases constructed in
Equations~\eqref{eq:BI-BK-general}--\eqref{eq:blockTheta-general-construction}
give
\[
 I  \simeq  R
 \qquad\text{and}\qquad
 K  \simeq  R(-1),
\]
with $I$ positive definite (purely left-moving) and $K$ negative
definite (purely right-moving, carrying the twist $\vartheta$).

We now impose the centralizer condition~\eqref{eq:centralizer-general}. We write a candidate duality matrix $\widehat\Sigma \in O_{\widehat\eta}(d,d;\Z{})$ in
the same adapted basis as
\begin{equation}
 \mathcal B^{-1}\widehat\Sigma\,\mathcal B
 =
 \begin{pmatrix}
   b & u\\
   v & a
 \end{pmatrix}\,.
\end{equation}
Requiring that this matrix commute with $\mathcal B^{-1}\widehat\Theta\mathcal B$ in~\Cref{eq:blockTheta-centralizer} yields
\begin{equation}
 b\vartheta = \vartheta b\,,
 \qquad
 (\Id-\vartheta)u= 0\,,
 \qquad
 v(\Id-\vartheta) = 0 \,.
\end{equation}
Because our one-sided twists have no fixed directions on
$K$, $(\Id-\vartheta)$ is invertible. Hence
$u=v=0$, and every sector-preserving T-duality must take the block-diagonal form
\begin{equation}
 \mathcal B^{-1}\widehat\Sigma\,\mathcal B =
 \begin{pmatrix}
   b&0\\
   0&a
 \end{pmatrix},
 \qquad
 b\in C_{\Aut(K)}(\vartheta)\,,
 \qquad
 a\in\Aut(I)\,.
 \label{eq:centralizer-block-pair}
\end{equation}
Here, $\Aut(I)$ and $\Aut(K)$ denote the automorphism groups of the two lattices, i.e.\ their groups of lattice isometries. In particular,
\begin{equation}
 \Aut(I)=\{a\in\GL{d,\Z{}}\mid a^\top Q_I a=Q_I\}\,,
\end{equation}
where $Q_I$ is the Cartan matrix of $I$ in our root-lattice examples, and $C_{\Aut(K)}(\vartheta)$ is the subgroup
of $\Aut(K)$ commuting with the twist. For the simply-laced root lattices considered here,
\begin{equation}
 \Aut(I)\cong W(I)\rtimes\Out(I)\,,
 \label{eq:AutI=WIxOutI}
\end{equation}
where $\Out(I)=\Aut(I)/W(I)$ is represented by automorphisms of the corresponding Dynkin diagram and $W(I)$ denotes the Weyl group of $I$. For the $\SU3$ and $\E6$ lattices below, the same group can also be written as a direct product using a central representative of the outer coset.

Thus, before checking whether $\widehat\Sigma$ is an integer matrix in the full Narain lattice $\Gamma_{d,d}$, any centralizer element is specified by a pair of lattice automorphisms in
\begin{equation*}
 C_{\Aut(K)}(\vartheta)\x\Aut(I)\,.
\end{equation*}
This cleanly separates the two physically distinct sectors: $b \in C_{\Aut(K)}(\vartheta)$ acts on the twisted right-moving coinvariant lattice $K$, whereas $a \in \Aut(I)$ acts on the untwisted left-moving invariant lattice $I$.

There is, however, one crucial global consistency condition. In general, the columns of
$\mathcal B$ span only the finite-index root sublattice
\[
 K\oplus I ~\subset~ \Gamma_{d,d}\,,
\]
rather than the full self-dual Narain lattice $\Gamma_{d,d}$. To reconstruct the unimodular lattice $\Gamma_{d,d}$ from $K\oplus I$, one must include fractional weight vectors (so called {\it glue vectors}) whose separate projections onto $K$ and $I$ lie in the dual weight lattices $K^*$ and $I^*$, but whose combined Lorentzian norm $p_L^2 - p_R^2$ is an even integer.
A block-diagonal pair $(b,a)$ in~\Cref{eq:centralizer-block-pair} defines an integral Narain
T-duality $\widehat\Sigma \in O_{\widehat\eta}(d,d;\Z{})$ if and only if it maps glue vectors to glue vectors.

To write this gluing constraint explicitly, we consider the finite discriminant groups (the quotients of weight lattices by root lattices)
\begin{equation}
\label{eq:discriminants-general}
 A_K  :=  K^*/K
 \qquad\text{and}\qquad
 A_I  :=  I^*/I \,.
\end{equation}
Because $\Gamma_{d,d}$ is unimodular, the fractional weight classes of the glue vectors in $A_K$ and $A_I$ are locked together by a group isomorphism
\begin{equation}
  \phi:A_I ~\longrightarrow~ A_K \,,
\end{equation}
so that the coset decomposition of the full Narain lattice $\Gamma_{d,d}$ over $K\oplus I$ takes the diagonal form
\begin{equation}
 \frac{\Gamma_{d,d}}{K\oplus I}
  \simeq
 \left\{
 ([k],[i])\in A_K\x A_I
 \ \middle|\
 [k]=\phi([i])
 \right\}\,.
 \label{eq:Narain-glue-physical}
\end{equation}
Physically, this equation expresses the fact that in the full string lattice, fractional left-moving gauge weights $[i]\in A_I$ (e.g.\ $\Z3$ triality classes of $\SU3$ or $\E6$) and fractional right-moving quantum numbers $[k]\in A_K$ cannot appear independently, but are strictly paired.\footnote{More precisely, because $\Gamma_{d,d}$ is an even lattice ($p_L^2 - p_R^2 =0\bmod2$), the discriminant quadratic forms on
$A_I$ and $A_K$ must be opposite so that their fractional norms cancel modulo $2\Z{}$; $\phi$ is the corresponding discriminant
anti-isometry (see Refs.~\cite{Nikulin:1980,ConwaySloane:1999} and \Cref{app:lattice-toolkit}).}

Let $\bar a \in \Aut(A_I)$ and $\bar b \in \Aut(A_K)$ denote the finite transformations induced by $a\in \Aut(I)$ and $b\in \Aut(K)$ on the discriminant cosets
$A_I$ and $A_K$. The glue cosets~\eqref{eq:Narain-glue-physical} are preserved
if and only if $\bar a$ and $\bar b$ act compatibly across $\phi$:
\begin{equation}
 \bar b\circ\phi = \phi\circ\bar a \,.
 \label{eq:glue-condition-general}
\end{equation}
We therefore obtain the exact structure of the Narain centralizer as a fibered product:
\begin{equation}
 C_{d,d}(P)
  \cong
 \left\{
 (b,a)\in
 C_{\Aut(K)}(\vartheta)\x\Aut(I)
 \ \middle|\
 \bar b\circ\phi=\phi\circ\bar a
 \right\}\,.
 \label{eq:centralizer-fiber-general}
\end{equation}

The physical meaning of \Cref{eq:centralizer-fiber-general} is transparent:
commutation with the twist $\widehat\Theta$ first forces a
sector-preserving T-duality to act block-diagonally as $(b,a)$ on the twisted right-moving sublattice $K$ and the untwisted left-moving sublattice $I$. The gluing condition~\eqref{eq:glue-condition-general} then selects
those pairs $(b,a)$ whose induced actions on the fractional weight cosets match, ensuring that $\widehat\Sigma = \mathcal B\diag(b,a)\mathcal B^{-1}$ is an integer matrix on the \emph{full} Narain lattice $\Gamma_{d,d}$.
(If $K\oplus I$ were already unimodular, $A_I$ and $A_K$ would be trivial and the centralizer would simply be the direct product $C_{\Aut(K)}(\vartheta)\x\Aut(I)$.)

The normalizer $N_{d,d}(P)$ is obtained in the exact same way. Starting from
\Cref{eq:normalizer-general}, one replaces the commutation condition
$b\vartheta=\vartheta b$ on $K$ by the normalizer condition
\[
 b\vartheta b^{-1}=\vartheta^k,
 \qquad
 k\in(\Z{}/N\Z{})^\x,
\]
while imposing the identical gluing condition~\eqref{eq:glue-condition-general}. Thus the problem of finding the normalizer and centralizer in the infinite group
$O_{\widehat\eta}(d,d;\Z{})$ is reduced to a finite, tractable problem on definite root lattices:
first determine the finite automorphism groups of the $K$ and $I$ sublattices, and
then retain the pairs $(b,a)$ that respect the discriminant gluing~\eqref{eq:glue-condition-general}.

\subsection{Enhanced gauge symmetry and T-duality}
\label{sec:gauge-vs-flavor-general}

The two blocks $a\in \Aut(I)$ and $b\in C_{\Aut(K)}(\vartheta)$ in \Cref{eq:centralizer-fiber-general} play different physical roles in the four-dimensional effective theory:
\begin{itemize}
 \item \textbf{Automorphism group $\Aut(I)$ from the invariant block (enhanced gauge transformations):} Because the untwisted invariant sublattice $I$ is positive definite and purely left-moving, its norm-two root vectors give rise to massless Ka\v{c}--Moody gauge bosons of an enhanced four-dimensional gauge group $G^{\rm enh}$ (such as $\SU3^3$ or $\E6^{\rm enh}$). The Weyl group $W(I) \subset \Aut(I)$ consists of inner gauge rotations that permute the gauge weights within each multiplet of $G^{\rm enh}$, rather than mixing different matter families.

 \item \textbf{Orbifold-compatible automorphisms of $K$:} The purely right-moving coinvariant sublattice $K$ experiences the non-trivial orbifold twist $\vartheta$ and governs the twisted-state fixed-point classes $\mathcal A_\Theta$. Consequently, $C_{\Aut(K)}(\vartheta)$ is the T-duality stabilizer whose action on matter is studied in \Cref{sec:flavor-results}. It does not include the traditional flavor shifts.
\end{itemize}

\subsection{Benchmark centralizers and normalizers}
\label{sec:arithmetic-examples}

The centralizers of our four $\Z3$ benchmark models are summarized in \Cref{tab:normalizers-summary}. They are Narain T-duality stabilizers; the normalizer also allows transformations between twisted sectors, including the $\CP$ symmetry. For the one-sided cases, we also display the part left after removing the Weyl group of the enhanced gauge symmetry,
\begin{equation}
 G_{\rm parent}:=C_{d,d}(P)/W(I)\,.
 \label{eq:parent-flavor-general}
\end{equation}
$G_{\rm parent}$ corresponds to the parent modular flavor group: it is the part of the centralizer giving rise to modular flavor transformations, before taking its representation on matter. The traditional flavor shifts are treated separately in \Cref{sec:traditional-flavor}. Since for the symmetric benchmark $I=0$ and $W(I)$ is trivial, $G_{\rm parent}$ is the full centralizer. Its finite $\Z6^{(U)}$ factor contains the orbifold twist $P\cong\Z3$, and the remaining $\Z2$ is already shared with the K\"ahler modular group, so that $C_{2,2}(P)/P\cong\SL{2,\Z{}}_T$~\cite{Baur:2019kwi}.

\begin{figure}[h!]
\centering
\begin{tikzpicture}[>=stealth, every node/.style={align=center, font=\small},
  box/.style={draw=orange!70!black,rounded corners=3pt,inner sep=5pt,line width=0.6pt},
  arr/.style={->,line width=1.1pt,orange!85!black}]
 \node[box,fill=orange!5,minimum width=4.5cm,minimum height=1.15cm] (kr) at (-3.7,2.5)
   {$C_{\Aut(K)}(\vartheta)$\\[2pt] twisted right-movers};
 \node[box,fill=orange!5,minimum width=4.5cm,minimum height=1.15cm] (il) at (3.7,2.5)
   {$\Aut(I)$\\[2pt] invariant gauge lattice};
 \node[box,fill=orange!4,minimum width=4.0cm,minimum height=0.9cm] (cen) at (0,-0.35) {$C_{d,d}(P)$};
 \node[box,fill=orange!8,minimum width=5.6cm,minimum height=0.9cm] (par) at (0,-2.6)
   {$G_{\rm parent}=C_{d,d}(P)/W(I)$};
 \coordinate (m) at (0,0.65);
 \draw[arr] (kr.south east) -- (m);
 \draw[arr] (il.south west) -- (m);
 \draw[arr] (m) -- (cen.north);
 \node[fill=white,inner sep=2.5pt] at (0,1.5) {$\bar b\circ\phi=\phi\circ\bar a$};
 \draw[arr] (cen.south) -- node[right=4pt,text=black] {remove $W(I)$} (par.north);
\end{tikzpicture}
\caption{The gluing condition selects $C_{d,d}(P)$ from compatible lattice automorphisms.
Removing the enhanced-gauge Weyl group gives $G_{\rm parent}$, as listed in \Cref{tab:normalizers-summary}.}
\label{fig:gluing-parent-flavor}
\end{figure}
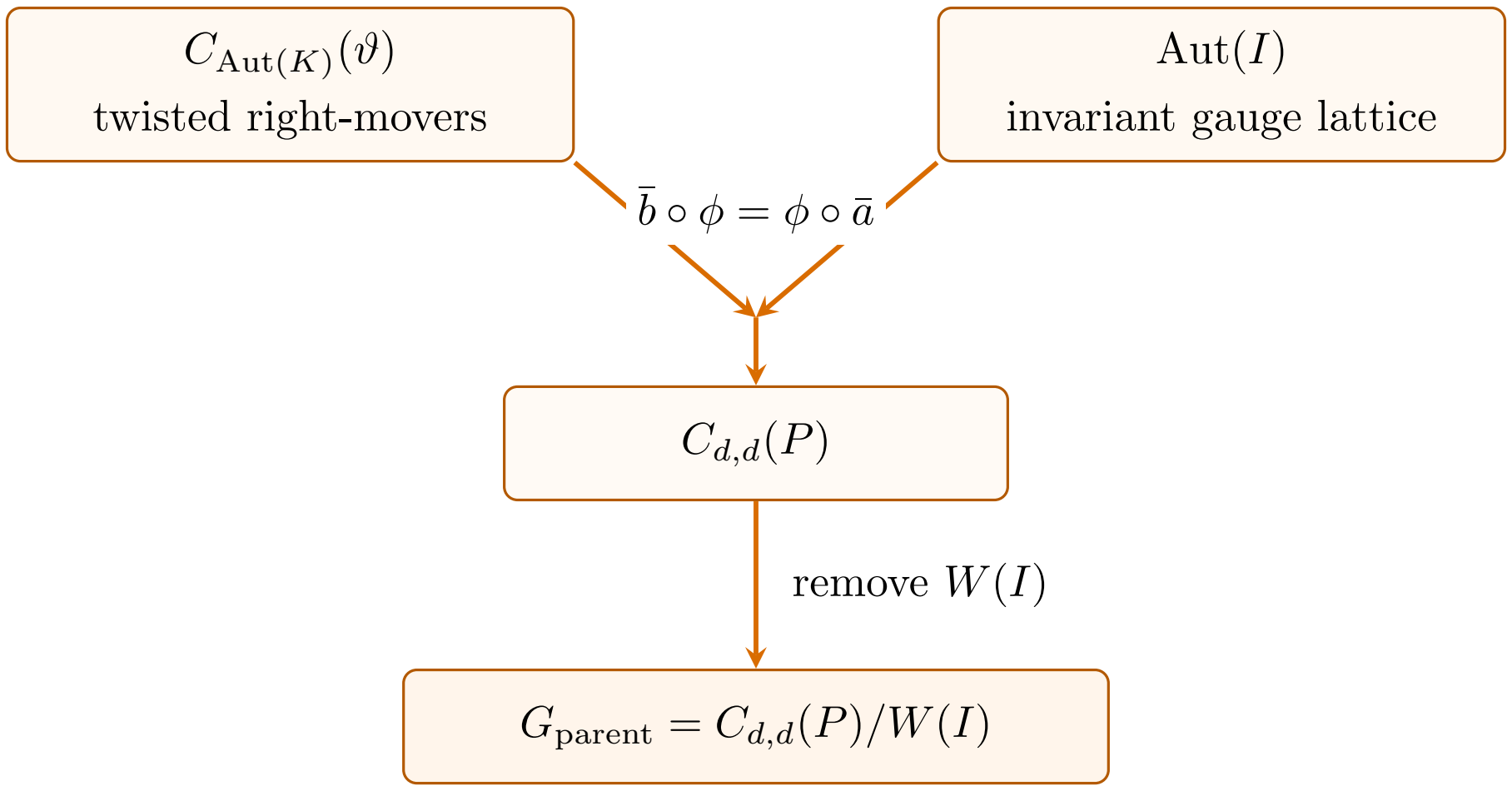

For the one-sided models, each $\SU3$ or $\E6$ discriminant group is $\Z3$. Its non-trivial automorphism exchanges the two nonzero classes of the discriminant group, represented by $1$ and $2$ modulo $3$, and is denoted by a sign $\epsilon=\pm1$. The gluing condition~\eqref{eq:glue-condition-general} requires the signs induced on $K$ and $I$ to agree. Equivalently, the surviving inversion is the diagonal subgroup
\begin{equation*}
 \Z2^{\rm diag}:=\{(\epsilon,\epsilon)\mid \epsilon=\pm1\}  \subset \Z2^{(K)}\x\Z2^{(I)}\,.
\end{equation*}
Thus, the two inversions survive only as a simultaneous action, not independently. As illustrated in \Cref{fig:gluing-parent-flavor}, the gluing condition first selects compatible pairs in $C_{\Aut(K)}(\vartheta)\x\Aut(I)$ and then, after removing the pure gauge Weyl group $W(I)$, yields $G_{\rm parent}$. For three $\SU3$ blocks, the same matching holds in each block, and any permutation of the blocks must also act on $K$ and $I$ simultaneously.

\begin{table}[t!]
\centering
\begingroup
\footnotesize
\setlength{\tabcolsep}{5pt}
\renewcommand{\arraystretch}{1.1}
\begin{tabular}{@{}p{0.3\textwidth}p{0.24\textwidth}p{0.16\textwidth}p{0.23\textwidth}@{}}
\toprule
\textbf{Model} & $\boldsymbol{C_{d,d}(P)}$ & $\boldsymbol{|C_{d,d}(P)|}$ & $\boldsymbol{G_{\rm parent}}$ \\
\midrule
\rowcolor{black!3}
Symmetric $\mathds T^2/\Z3$ & $\bigl(\SL{2,\Z{}}_T\x\Z6^{(U)}\bigr)/\Z2$ & $\infty$ & $\bigl(\SL{2,\Z{}}_T\x\Z6^{(U)}\bigr)/\Z2$  \\
\addlinespace[1pt]
One-sided $\mathds T^2/\Z3$ on \SU3 & $\Z6\x S_3$ & $36$ & $\Z6$ \\
\addlinespace[1pt]
\rowcolor{black!3}
One-sided $\mathds T^6/\Z3$ on $(\SU3)^3$ & $(\Z6\x S_3)^3\rtimes S_3$ & $279\,936$ & $(\Z6)^3\rtimes S_3$ \\
\addlinespace[1pt]
One-sided $\mathds T^6/\Z3$ on $\E6$ & $G_{26}\x W(\E6)$ & $67\,184\,640$ & $G_{26}\cong[1296,2895]$ \\
\bottomrule
\end{tabular}
\endgroup
\caption{Narain T-duality centralizers and $G_{\rm parent}$. For the one-sided models, we remove the Weyl group $W(I)$, whose elements are gauge transformations of the enhanced gauge group.
In the symmetric benchmark $I=0$, so $G_{\rm parent}=C_{2,2}(P)$ and $G_{\rm parent}/P\cong\SL{2,\Z{}}_T$.}
\label{tab:normalizers-summary}
\end{table}

\subsubsection{One-sided \texorpdfstring{$\mathds T^2/\Z3$}{T2/Z3} orbifold with \texorpdfstring{$\SU3$}{SU(3)} lattice}
\label{sec:A2-arithmetic}

For a single one-sided $\SU3$ block, the invariant and coinvariant lattices are $I\simeq\SU3$ and $K\simeq\SU3(-1)$. The relevant automorphism groups are
\begin{equation}
 \Aut(\SU3)\cong W(\SU3)\x\Z2^{(I)}\cong S_3\x\Z2^{(I)}\,,\qquad
 C_{\Aut(K)}(\vartheta_{\SU3})\cong\Z3\x\Z2^{(K)}\,.
 \label{eq:A2-coinvariant-groups}
\end{equation}
Here, $W(I)\cong S_3$ and $\Out(I)=\Aut(I)/W(I)\cong\Z2^{(I)}$, represented by the central inversion $-\Id_2$. Since $-\Id_2$ is central and does not belong to $W(\SU3)$, the decomposition is a direct product in this case, consistently with the general semidirect product in \Cref{eq:AutI=WIxOutI}. The two discriminant groups are $A_I\cong A_K\cong\Z3$. The order-three twist $\vartheta_{\SU3}$ is a Weyl rotation and hence acts trivially on these classes, whereas $-\Id_2$ exchanges the two nonzero classes of $A_I=I^*/I$. The gluing condition~\eqref{eq:glue-condition-general} therefore pairs the inversion on $K$ with that on $I$, leading to
\begin{equation}
\label{eq:A2-full-C}
   C_{2,2}(P)\cong\Z6\x_{\Z2}\Aut(\SU3) \cong\Z6\x S_3\,,
   \qquad |C_{2,2}(P)|=36\,.
\end{equation}
More explicitly, the gluing involution is the simultaneous inversion $(-\Id_2,-\Id_2)$ on $K\oplus I$, generating the diagonal subgroup $\Z2^{\rm diag}=\langle(-\Id_2,-\Id_2)\rangle\subset \Z2^{(K)}\x\Z2^{(I)}$. In particular, the $\Z6$ factor in \Cref{eq:A2-full-C} decomposes as $\langle\vartheta_{\SU3}\rangle\times\Z2^{\rm diag}$.
Since $W(I)\cong S_3$ is the pure gauge Weyl factor, the corresponding $G_{\rm parent}$ is
\begin{equation}
  G_{\rm parent}^{\SU3}=C_{2,2}(P)/W(\SU3)\cong\Z6
  \qquad\text{and}\qquad
  G_{\rm parent}^{\SU3}/P\cong\Z2\,.
 \label{eq:A2-parent-flavor}
\end{equation}
The normalizer also contains a twist-inverting reflection $s_K\in W(\SU3)$ on $K$, with $s_K\vartheta_{\SU3}s_K^{-1}=\vartheta_{\SU3}^{-1}$. Since $s_K$ acts trivially on $A_K\cong\Z3$, it can be paired with the identity on $I$ and hence respects the gluing. Writing $r$ for a generator of the coinvariant $\Z6$, we may choose $s_K^2=1$ and $s_Krs_K^{-1}=r^{-1}$. The full normalizer and the corresponding \CP-extended parent flavor group are therefore
\begin{equation}
 \begin{aligned}
 N_{2,2}(P)                &\cong(\Z6\rtimes\Z2^{\CP})\x S_3\,,               & |N_{2,2}(P)|&=72\,,\\
 G_{\rm parent}^{\SU3,\CP} &:=N_{2,2}(P)/W(I)\cong\Z6\rtimes\Z2^{\CP}\,, \quad& |G_{\rm parent}^{\SU3,\,\CP}|&=12\,.
 \end{aligned}
 \label{eq:A2-CP-extended-parent}
\end{equation}
Here, $\Z2^{\CP}$ acts by inversion on $\Z6$, rather than forming a direct product with it. After quotienting by $P\cong\Z3$, the lattice-level group reduces to $(\Z6\rtimes\Z2^{\CP})/P\cong\Z2\x\Z2$ of order $4$. The massless twisted-state multiplicity nevertheless remains $D=1$, and the \CP-like transformation only exchanges the $\Theta$ and $\Theta^2$ twisted sectors (see \Cref{sec:A2-flavor}).

\subsubsection{One-sided \texorpdfstring{$\mathds T^6/\Z3$}{T6/Z3} orbifold with \texorpdfstring{$\SU3^3$}{SU(3) cubed} lattice}
\label{sec:A2cubed-arithmetic}

For three identical $\SU3$ blocks, the root lattice $I\simeq\SU3^3$ has Weyl group $W(I)\cong(S_3)^3$ and outer automorphisms $\Out(I)\cong(\Z2)^3\rtimes S_3$: the three $\Z2$ factors invert the individual discriminant classes, while $S_3$ permutes the three blocks. Accordingly, $\Aut(I)\cong(S_3\x\Z2)^3\rtimes S_3$. The coinvariant centralizer is
\begin{equation}
   C_{\Aut(K)}(\vartheta_{\SU3^3})\cong(\Z6)^3\rtimes S_3\,,\qquad
   |C_{\Aut(K)}(\vartheta_{\SU3^3})|=1\,296\,,
 \label{eq:A2cubed-CK}
\end{equation}
where each $\Z6\cong\Z3\x\Z2$ must be understood as in \Cref{eq:A2-coinvariant-groups}.
The gluing happens componentwise: the three $\Z2$ inversions on $K$ must be paired with the corresponding three inversions on $I$, giving $(\Z2^{\rm diag})^3$. Moreover, the same $S_3$ must permute the three blocks on both sides. This permutation acts non-trivially on the three factors, for example by exchanging the first and second $\Z6$ factors, which explains the semidirect product below. The full centralizer, including the enhanced-gauge Weyl transformations, is
\begin{equation}
  C_{6,6}(P)\cong(\Z6\x S_3)^3\rtimes S_3\,,\qquad
  |C_{6,6}(P)|=279\,936\,.
 \label{eq:A2cubed-full-C}
\end{equation}
Removing the gauge Weyl group $(S_3)^3$ yields $G_{\rm parent}$ as
\begin{equation}
\label{eq:A2cubed-parent-flavor}
   G_{\rm parent}^{\SU3^3}=C_{6,6}(P)/(S_3)^3 \cong(\Z6)^3\rtimes S_3\,,
   \qquad
   |G_{\rm parent}^{\SU3^3}|=1\,296\,.
\end{equation}
Here, $P\cong\Z3$ is the diagonal twist, so $|G_{\rm parent}^{\SU3^3}/P|=432$. A normalizer element inverting this twist can be chosen to act by the same order-two Weyl reflection on each of the three $K$ blocks and trivially on $I$. Its action on the discriminant groups is trivial, so the gluing remains compatible. This additional $\Z2^{\CP}$ inverts all three $\Z6$ generators and commutes with the permutation $S_3$. Consequently,
\begin{equation}
 \begin{aligned}
 N_{6,6}(P)&\cong C_{6,6}(P)\rtimes\Z2^{\CP}\,, &|N_{6,6}(P)|&=559\,872\,,\\
 G_{\rm parent}^{\SU3^3,\,\CP} &:=N_{6,6}(P)/(S_3)^3\cong(\Z6)^3\rtimes(S_3\x\Z2^{\CP})\,,\quad
 &\bigl|G_{\rm parent}^{\SU3^3,\,\CP}\bigr|&=2\,592\,.
 \end{aligned}
 \label{eq:A2cubed-CP-extended-parent}
\end{equation}
After modding out the diagonal point group $P$, the lattice-level group is $\bigl((\Z6)^3/\Z3^{\rm diag}\bigr)\rtimes(S_3\x\Z2^{\CP})$ of order $864$. As before, the twisted ground-state degeneracy is only $D=1$. However, as we shall discuss in \Cref{sec:A2-flavor}, the outer $S_3$ instead permutes the three {\it untwisted} families, which leads in fact to a nontrivial flavor-group structure. On the other hand, recalling that the \CP interpretation refers to the twist-inverting lattice transformation, we observe here that its realization in the complete heterotic CFT also depends on the gauge embedding.

\subsubsection{One-sided \texorpdfstring{$\mathds T^6/\Z3$}{T6/Z3} orbifold with \texorpdfstring{$\E6$}{E6} lattice}
\label{sec:E6-arithmetic}

For the non-factorizable $\E6$ model of \Cref{sec:E6glue}, we have $I\simeq \E6$ and $K\simeq \E6(-1)$. The full automorphism group of the $\E6$ root lattice is the direct product of the $\E6$ Weyl group $W(\E6)$ (of order $51\,840$) and overall lattice inversion $-\Id_6$, i.e.
\begin{equation}
 \Aut(\E6)= W(\E6)\x\langle-\Id_6\rangle
 \qquad \text{with}\qquad
 |\Aut(\E6)|= 103\,680\,.
 \label{eq:E6-aut-full}
\end{equation}
Here $\Out(I)=\Aut(I)/W(I)\cong\Z2$. The general decomposition~\eqref{eq:AutI=WIxOutI} is written as a semidirect product because a Dynkin-diagram automorphism need not commute with the Weyl group. For $\E6$, however, the non-trivial outer coset can instead be represented by the central lattice inversion $-\Id_6\notin W(\E6)$. Indeed, the diagram involution is $(-\Id_6)w_0$, where $w_0\in W(\E6)$ is the longest Weyl element. Since $-\Id_6$ commutes with every Weyl transformation, the $\Z2$ in~\eqref{eq:E6-aut-full} forms, as in the previous cases, a \emph{direct} product.
On the twisted right-moving coinvariant lattice $K\simeq \E6(-1)$, the centralizer of the order-three twist $\vartheta_{\E6}=c^4$ is isomorphic to the Shephard--Todd complex reflection group $G_{26}$~\cite{ShephardTodd:1954}, as one finds by computing all automorphisms of $K$ that commute with $\vartheta_{\E6}$ (explicit generators are listed in \Cref{sec:generators}), i.e.
\begin{equation}
 C_{\Aut(K)}(\vartheta_{\E6}) \cong G_{26} \cong \Z2 \x G_{25} \cong[1296,2895]\,.
 \label{eq:G26-centralizer}
\end{equation}
In fact, $G_{25}=C_{W(\E6)}(\vartheta_{\E6})\cong[648,533]$ and $G_{26}=G_{25}\x\langle-\Id_K\rangle$, where the extra $\Z2=\langle-\Id_K\rangle$ is central, just as the inversion on $I$. The appearance of a complex reflection group is natural: commuting with $\vartheta_{\E6}$ means acting complex-linearly on $K\otimes\mathbb R\cong\mathds C^3$, with the complex structure defined by $\vartheta_{\E6}$.
Both discriminant groups are $A_I \cong A_K \cong \Z3$, with $\Aut(\Z3)\cong\Z2=\{\pm 1\}$. On the untwisted left-moving gauge lattice $I\simeq \E6$, every Weyl rotation in $W(\E6)$ acts trivially ($+1$) on the $\Z3$ weight cosets $A_I \cong \E6^*/\E6 \cong \Z3$, whereas overall lattice inversion $-\Id_6$ exchanges the two non-trivial $\Z3$ triality classes ($\rep{27}\leftrightarrow\crep{27}$, acting as $-1$). Consequently, for any right-moving symmetry $b \in C_{\Aut(K)}(\vartheta_{\E6}) \cong G_{26}$, the gluing condition~\eqref{eq:glue-condition-general} uniquely locks the sign of $\langle -\Id_6\rangle$ on $I$ to match the discriminant sign of $b$, while leaving the Weyl group $W(\E6)$ completely free. Thus, \Cref{eq:centralizer-fiber-general} yields the direct product
\begin{equation}
 C_{6,6}(P) \cong  G_{26}\x_{\Z2}\Aut(\E6)  \cong  G_{26}\x W(\E6)
 \qquad \text{with}\qquad
 |C_{6,6}(P)|= 67\,184\,640\,.
 \label{eq:fiber-product-v2}
\end{equation}
Equivalently, the gluing involution generates the diagonal subgroup $\Z2^{\rm diag}=\langle(-\Id_K,-\Id_I)\rangle$, rather than two independent inversions. Since this simultaneous inversion commutes with $G_{25}$ and $W(\E6)$, the preceding direct product can also be written as
\[
 C_{6,6}(P)\cong G_{25}\x\Z2^{\rm diag}\x W(\E6)\,.
\]
Removing the gauge Weyl group $W(\E6)$ leaves
\begin{equation}
 G_{\rm parent}^{\E6}=C_{6,6}(P)/W(\E6)\cong G_{26}\,,\qquad
 |G_{\rm parent}^{\E6}|=1\,296\,.
 \label{eq:E6-parent-flavor}
\end{equation}
Its finite action on the massless twisted states will be examined in \Cref{sec:E6-physical-triplet}.
An integral twist-inverting T-duality $\widehat W_{\CP}\in O_{\widehat\eta}(6,6;\Z{})$ ($\widehat W_{\CP}\widehat\Theta\widehat W_{\CP}^{-1} = \widehat\Theta^2$) realizes the non-trivial element of $\Out(\Z3)$ and doubles the group to the full normalizer:
\begin{equation}
 N_{6,6}(P) = C_{6,6}(P)\rtimes\Z2^{\CP}
 \qquad \text{with}\qquad
 |N_{6,6}(P)| = 134\,369\,280\,.
 \label{eq:E6-normalizer-orders}
\end{equation}
Thus, in this model, the homomorphism~\eqref{eq:Phi-general} is surjective and
\begin{equation}
 \frac{N_{6,6}(P)}{C_{6,6}(P)}
  \cong
 \Out(\Z3)  \cong  \Z2^{\CP}\,.
 \label{eq:E6-realized-Out}
\end{equation}
Modding out the orbifold point group $P\cong \Z3$ gives the coset orders
\begin{equation}
 |C_{6,6}(P)/P| = 22\,394\,880
 \qquad \text{and}\qquad
 |N_{6,6}(P)/P| = 44\,789\,760\,.
 \label{eq:E6-faithful-arithmetic}
\end{equation}
As we shall see, $G_{26}$ acts on $\mathcal A_\Theta$ through its quotient $\SL{2,3}\cong T'$,
whose explicit representation on matter states is studied in \Cref{sec:flavor-results}.


\section{Fractional translations and traditional flavor symmetries}
\label{sec:traditional-flavor}

Having determined the linear T-duality automorphisms of the Narain space group in \Cref{sec:general-symmetry}, we now turn to its fractional translational automorphisms, which are the source of the traditional flavor transformations of twisted states. As we shall see, the allowed fractional translations are classified by the same finite quotient $\mathcal A_\Theta$ that labels the inequivalent Narain fixed-point classes, while their action on physical twisted states is fixed by the worldsheet vertex operators. The general upshot is simple. Classically, the fractional translations form the finite Abelian group $G_{\rm trans}\cong\mathcal A_\Theta$ (see \Cref{sec:traditional-translations}). On the $D$ twisted states, they are represented by $D\x D$ matrices that commute only up to phases (see \Cref{sec:traditional-quantum}). In our cases, for $\mathcal A_\Theta\cong\Z3\x\Z3$, this leads to $\Delta(27)$, whereas for trivial $\mathcal A_\Theta$ only the symmetry associated with the point-group selection rule remains (see \Cref{sec:traditional-benchmarks}).

\subsection{Fractional translational outer automorphisms}
\label{sec:traditional-translations}

Consider the Narain space group $\widehat S_{\rm Narain}=\Gamma_{d,d}\rtimes P$, where $P=\langle\widehat\Theta\rangle\cong\Z3$. In the standard affine notation, the product and inverse of $\widehat S_{\rm Narain}$ elements are
\begin{equation}
 (\widehat\Theta^k,\widehat N)(\widehat\Theta^\ell,\widehat M) = (\widehat\Theta^{k+\ell},\widehat N+\widehat\Theta^k\widehat M)\,,\qquad
 (\widehat\Theta^k,\widehat N)^{-1} = (\widehat\Theta^{-k},-\widehat\Theta^{-k}\widehat N)\,.
 \label{eq:traditional-affine-product}
\end{equation}
An arbitrary translation $h_t=(\Id,t)$ need not belong to $\widehat S_{\rm Narain}$, but it defines an automorphism whenever conjugation maps the space group into itself. In general, we have
\begin{equation}
 h_t(\widehat\Theta,\widehat N)h_t^{-1}
 =\bigl(\widehat\Theta,\widehat N+(\Id-\widehat\Theta)t\bigr)\,.
 \label{eq:frac-translation-conjugation}
\end{equation}
Since the lattice translations $(\Id,\widehat N)$ are unchanged, the condition for $h_t$ to normalize the space group is simply
\begin{equation}
 (\Id-\widehat\Theta)t\in \Gamma_{d,d}\,.
 \label{eq:fractional-shift-condition}
\end{equation}
Integer lattice translations already belong to the space group. Furthermore, shifts in the invariant directions do not move the transverse fixed-point classes. To isolate the finite traditional symmetry, we restrict $t$ to $V_\perp:=\operatorname{im}(\Id-\widehat\Theta)$ and identify translations which differ by the transverse projection of a lattice vector.
Hence,
\begin{equation}
 G_{\rm trans}:=
 \frac{\{t\in V_\perp\mid(\Id-\widehat\Theta)t\in \Gamma_{d,d}\}} {\widehat{\mathcal P}^{\perp}_\Theta \Gamma_{d,d}}
 \cong \frac{\Lambda_\Theta}{(\Id-\widehat\Theta)\Gamma_{d,d}} =\mathcal A_\Theta\,,
 \label{eq:translation-fixedpoint-isomorphism}
\end{equation}
where the isomorphism sends $[t]$ to $[(\Id-\widehat\Theta)t]$, and $\widehat{\mathcal P}^{\perp}_\Theta$ and $\Lambda_\Theta$ are defined in \Cref{eq:translationSublattice,eq:projectors-new}. Thus, $G_{\rm trans}$ is a finite Abelian group of fractional \emph{outer} automorphisms. Each of its elements corresponds to one Narain fixed-point class. Note that $G_{\rm trans}\cong\mathcal A_\Theta$ does not require a choice of geometric fixed points.

\begin{figure}[t]
\centering
\begin{tikzpicture}[>=stealth, scale=0.9, transform shape, every node/.style={align=center,font=\footnotesize}]
 \node[font=\small\bfseries] at (2.8,4.75) {Classical: Narain translations};
 \draw[->,thick,black!70] (0,0) -- (5.6,0);
 \node[anchor=west] at (5.65,0.02) {$V_\parallel$\\[-1pt]{\scriptsize left-moving}};
 \draw[->,thick,black!70] (0,0) -- (0,3.4);
 \node[anchor=south] at (0,3.45) {$V_\perp$\\[-1pt]{\scriptsize right-moving, twisted}};
 \draw[line width=3.2pt,orange!55] (0.3,0) -- (5.2,0);
 \node[anchor=north] at (2.2,-0.12) {(i) continuous: Cartan torus of the gauge group};
 \foreach \y in {0.7,1.4,2.1,2.8} \fill[orange!85!black] (0,\y) circle (2.4pt);
 \node[anchor=west] at (0.25,1.05) {(ii) discrete\\[-1pt]translations};
 \fill[black] (3.6,2.1) circle (2.2pt);
 \draw[dashed,black!60] (3.6,2.1) -- (3.6,0);
 \draw[dashed,black!60] (3.6,2.1) -- (0,2.1);
 \node[anchor=south] at (3.6,2.2) {(iii) glue vector $\lambda$};
 \node[anchor=east] at (-0.08,2.1) {$\lambda_K$};
 \node[anchor=south west] at (3.62,0.04) {$\lambda_I$};
 \node[anchor=north west] at (3.7,1.95) {$\lambda_K\sim-\lambda_I$:\\[-1pt]gauge center};
 \draw[->,very thick,orange!85!black] (6.0,1.8) -- (7.85,1.8);
 \node[anchor=south] at (6.925,1.85) {remove (iii)};
 \node[anchor=north] at (6.925,1.75) {$G_{\rm trans}\cong\mathcal A_\Theta$};
 \node[font=\small\bfseries] at (12.2,4.75) {Quantum: three twisted states ($\E6$)};
 \foreach \a in {0,1,2}{\foreach \b in {0,1,2}{
   \fill[orange!85!black] (8.85+0.55*\a,1.25+0.55*\b) circle (2.6pt);}}
 \draw[->,semithick] (8.85,0.92) -- node[below=-1pt] {$X$} (9.95,0.92);
 \draw[->,semithick] (8.52,1.25) -- node[left=-1pt] {$Z$} (8.52,2.35);
 \node at (9.4,0.2) {$9$ classes,\\[-1pt]commuting};
 \draw[->,very thick,orange!85!black] (10.35,1.8) -- (11.95,1.8);
 \node[anchor=south] at (11.15,1.85) {quantum};
 \node[anchor=north] at (11.15,1.75) {$XZ=\omega ZX$};
 \node[circle,draw=orange!75!black,fill=orange!22,minimum size=4.6mm,inner sep=0pt] (s0) at (12.95,2.5) {};
 \node[circle,draw=orange!75!black,fill=orange!22,minimum size=4.6mm,inner sep=0pt] (s1) at (12.95,1.8) {};
 \node[circle,draw=orange!75!black,fill=orange!22,minimum size=4.6mm,inner sep=0pt] (s2) at (12.95,1.1) {};
 \draw[->,semithick] (s1) to[bend left=35] (s0);
 \draw[->,semithick] (s2) to[bend left=35] (s1);
 \draw[->,semithick] (s0) to[bend right=80,looseness=1.7] (s2);
 \node[anchor=east] at (12.15,2.6) {$X$};
 \node[anchor=west] at (13.25,2.98) {$Z$};
 \node[anchor=west] at (13.25,2.5) {$1$};
 \node[anchor=west] at (13.25,1.8) {$\omega$};
 \node[anchor=west] at (13.25,1.1) {$\omega^2$};
 \node at (12.95,0.2) {$\Delta(27)=\langle X,Z\rangle$};
 \node[draw=orange!75!black,dashed,rounded corners=3pt,fill=orange!6,inner sep=3pt] (om) at (15.4,1.8)
   {$+\,T'$ (Sec.~\ref{sec:flavor-results})\\[1pt]$\Rightarrow\ \Omega(1)$};
 \draw[->,dashed,thick,orange!85!black] (13.85,1.8) -- (om.west);
\end{tikzpicture}
\caption{Traditional flavor symmetry in a one-sided $\Z3$ orbifold. The labels (i)--(iii) refer to the text. Left (classical): translations along the untwisted, left-moving directions $V_\parallel$ remain continuous and form the Cartan torus of the enhanced gauge group; along the twisted, right-moving directions $V_\perp$ only discrete translations survive; through glue vectors some of them coincide with the center of the gauge group and are removed, leaving $G_{\rm trans}\cong\mathcal A_\Theta$. Right (quantum, shown for the nontrivial $\E6$ model): the nine classes are generated by two commuting translations; on the three twisted states, they become the transformation matrices $X$ and $Z$ introduced in \Cref{sec:3Dfamilyspace}, which commute only up to $\omega$ and generate $\Delta(27)$. Together with the modular group $T'$ of \Cref{sec:flavor-results}, they generate $\Omega(1)$.}
\label{fig:fractional-translations}
\end{figure}
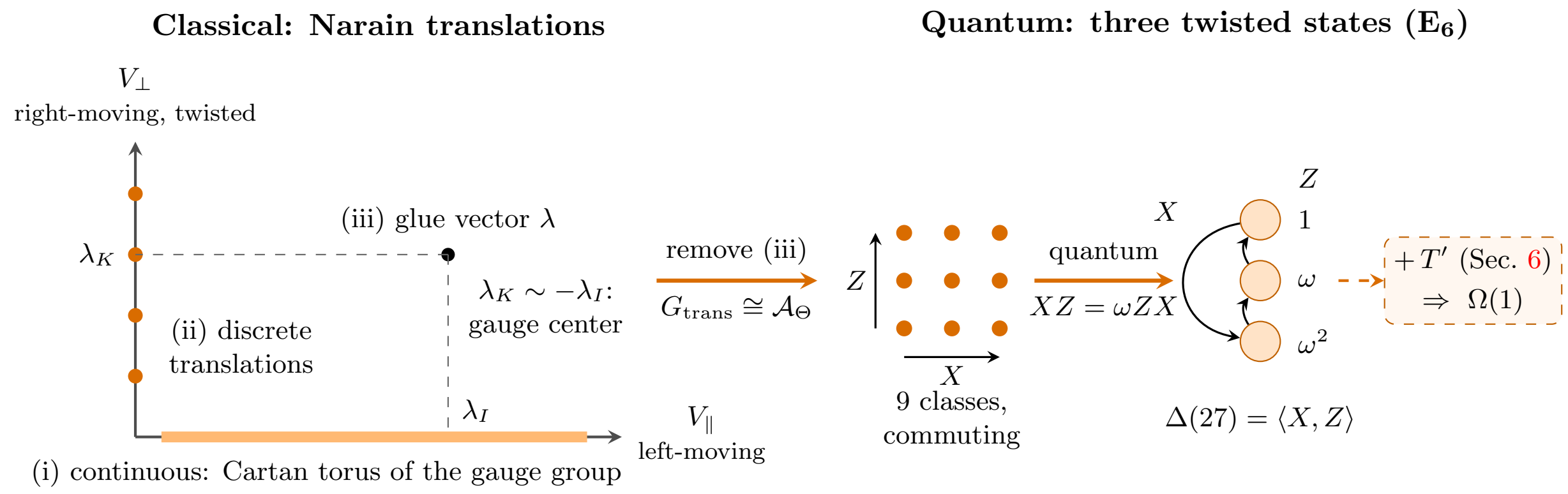

\paragraph{Physical interpretation.}
The quotient in \Cref{eq:translation-fixedpoint-isomorphism} has a simple meaning in any one-sided model, illustrated in \Cref{fig:fractional-translations}. In the parent Narain compactification, a translation $t\in\Gamma_{d,d}\otimes\mathbb R$ multiplies an untwisted state of Narain momentum $p$ by $\e^{2\pi\I\langle p,t\rangle}$, where $\langle\cdot,\cdot\rangle$ denotes the inner product with metric $\widehat\eta$. These translations form the gauge group $\U1^d_{\rm left}\x\U1^d_{\rm right}$ of the parent theory: its gauge bosons are built from the left-moving currents $\partial y_L$ and the right-moving currents $\bar\partial y_R$, respectively, and the charges are $p_L$ and $p_R$. The $d$ right-moving gauge bosons are the graviphotons of the parent theory. In a one-sided model the twist acts only on the right-movers, and three facts follow:

(i) Translations along the invariant directions $V_\parallel=I\otimes\mathbb R$ commute with $\widehat\Theta$. They remain continuous symmetries and form the Cartan torus of the left-moving gauge group, which is enhanced to a non-Abelian group with root lattice $I$, e.g.\ $\SU3^{\rm enh}$ or $\E6^{\rm enh}$.

(ii) Along the twisted directions $V_\perp=K\otimes\mathbb R$, the twist projects out the gauge bosons of $\U1^d_{\rm right}$, since $\vartheta$ has no invariant vectors. Only the translations obeying \Cref{eq:fractional-shift-condition} survive, i.e.\ $(\Id-\vartheta)t\in \Gamma_{d,d}\cap V_\perp=K$, or $t\in(\Id-\vartheta)^{-1}K$; modulo lattice translations they form a finite group of order $\det(\Id-\vartheta)$. Since the right-movers are supersymmetric, $\U1^d_{\rm right}$ is never enhanced to a non-Abelian group, at any point in moduli space.

(iii) Some of these discrete translations are gauge transformations. For a glue vector $\lambda=\lambda_I+\lambda_K\in\Gamma_{d,d}$, with $\lambda_I\in I^*$ and $\lambda_K\in K^*$, the translation by $\lambda$ itself is trivial. Hence, the translation by $\lambda_K$ acts as the translation by $-\lambda_I$ along $V_\parallel$, which is a central element of the enhanced gauge group. These elements form $K^*/K\cong I^*/I$, and removing them, i.e.\ taking the quotient by $\widehat{\mathcal P}^\perp_\Theta \Gamma_{d,d}=K^*$ in \Cref{eq:translation-fixedpoint-isomorphism}, yields
\begin{equation}
 G_{\rm trans}\cong\frac{(\Id-\vartheta)^{-1}K}{K^*}\,,\qquad
 |G_{\rm trans}|=\frac{\det(\Id-\vartheta)}{|I^*/I|}=D^2\,.
 \label{eq:Gtrans-order}
\end{equation}
For the $\E6$ model $|G_{\rm trans}|=27/3=9$, whereas for an $\SU3$ block $|G_{\rm trans}|=3/3=1$; there, the only fractional translations are center elements of the enhanced gauge group. Hence, $G_{\rm trans}$ is the discrete remnant of the broken right-moving $\U1^d_{\rm right}$, taken modulo the center of the enhanced gauge group; it is not contained in the unbroken enhanced gauge group.

To see their action explicitly, a fixed-point class is represented by $\widehat N=(\Id-\widehat\Theta)\widehat Y_{\rm fix}$. The fractional translation $h_t$ sends it to
\begin{equation}
 [\widehat N] \longmapsto  [\widehat N]+[(\Id-\widehat\Theta)t]\,,
 \label{eq:translation-regular-action}
\end{equation}
which is the regular translation action of $\mathcal A_\Theta$ on itself. For the $\E6$ example, the nine classes consequently build the group $G_{\rm trans}\cong\Z3\x\Z3$, with two independent generators and nine group elements. By comparison, a linear centralizer element fixes the origin and acts by an automorphism of this finite group. The fractional and linear transformations therefore play different roles, even though both originate from space-group automorphisms.

\subsection{Quantum action on twisted states}
\label{sec:traditional-quantum}

To find how the fractional translations act on twisted strings, we first recall how untwisted states couple to them. In the construction of Narain, Sarmadi, and Vafa~\cite{Narain:1986qm}, the emission of an untwisted state with momentum and winding vector $p=(p_R,p_L)$ from a twisted string is described, suppressing oscillator and gauge factors, by
\begin{equation}
 V_p(z,\bar z)=T_p:\!\exp\!\left[\I p_L\cdot y_L(z)+\I p_R\cdot y_R(\bar z)\right]\!:\,,
 \label{eq:vertex-operator-main}
\end{equation}
where the finite matrix $T_p$ acts on the twisted-state multiplicity space $\mathcal H_\Theta$. (In this expression we follow the normalization of Ref.~\cite{Narain:1986qm}, in which the compact coordinates have period $2\pi\lambda$; a translation $y\mapsto y+2\pi t$ then multiplies $V_p$ by $\e^{2\pi\I\langle p,t\rangle}$, in agreement with the convention of \Cref{sec:Narainform}.) For momenta $p\in\Lambda_\Theta$ along the twisted directions, $T_p$ depends, up to a phase, only on the class $u=[p]\in\mathcal A_\Theta$, and worldsheet consistency fixes the commutator of two such matrices,
\begin{equation}
 T_uT_v=C(u,v)T_vT_u,\qquad
 C(u,v)=\omega^{\beta(u,v)},\qquad
 \omega=\e^{2\pi\I/3}.
 \label{eq:traditional-commutator-general}
\end{equation}
For the $\Z3$ twists of this paper, the cocycle of Ref.~\cite{Narain:1986qm} reduces to
\begin{equation}
 \beta(u,v)=\bigl\langle(\widehat\Theta-\widehat\Theta^2)u,v\bigr\rangle\bmod3\,.
 \label{eq:beta-general}
\end{equation}
This pairing is alternating because $\widehat\Theta$ preserves $\widehat\eta$. Moreover, $(\Id-\widehat\Theta)^2=-3\widehat\Theta$ on $V_\perp$ implies $\beta(u,v)\equiv0$ for $u\in(\Id-\widehat\Theta)\Gamma_{d,d}$ and $v\in\Lambda_\Theta$, so $\beta$ is well defined on $\mathcal A_\Theta$. The classical translations commute; their quantum matrices need only commute up to this cocycle phase.

The fractional translations, however, are symmetries rather than emission operators. A symmetry transformation $h_t$ must multiply every untwisted vertex operator by its classical phase, $h_tV_ph_t^{-1}=\e^{2\pi\I\langle p,t\rangle}V_p$. Since a twisted string carries no continuous zero modes along the twisted directions, on $\mathcal H_\Theta$ this becomes the matrix condition $h_tT_ph_t^{-1}=\e^{2\pi\I\langle p,t\rangle}T_p$. For $\Z3$ twists this phase is itself given by the cocycle pairing. Writing $\widehat N=(\Id-\widehat\Theta)t$ with $t\in V_\perp$, one has $t=\tfrac13(\Id-\widehat\Theta^2)\widehat N$. Since $\Id-\widehat\Theta^2=\widehat\Theta^2-\widehat\Theta-3\widehat\Theta^2$ on $V_\perp$ and $\langle p,\widehat\Theta^2\widehat N\rangle\in\Z{}$, we obtain
\begin{equation}
 \e^{2\pi\I\langle p,t\rangle}=\omega^{-\beta(\widehat N,p)}\qquad
 \text{for all }p\in\Gamma_{d,d}\,.
 \label{eq:translation-character}
\end{equation}
Here $\beta(\widehat N,p)$ is given by the same expression as in \Cref{eq:beta-general}, now for arbitrary $p\in\Gamma_{d,d}$; since $(\widehat\Theta-\widehat\Theta^2)\widehat N\in V_\perp$, it depends only on the projection of $p$ onto $V_\perp$. On the other hand, \Cref{eq:traditional-commutator-general} gives $T_{\widehat N}^{-1}T_pT_{\widehat N}=\omega^{-\beta(\widehat N,p)}T_p$. When $\beta$ is non-degenerate, the matrices $T_p$ act irreducibly on $\mathcal H_\Theta$, and Schur's lemma fixes the action of the fractional translation up to an overall phase,
\begin{equation}
 h_t\big|_{\mathcal H_\Theta}\simeq T_{\widehat N}^{-1}\,,\qquad
 \widehat N=(\Id-\widehat\Theta)t\,.
 \label{eq:translation-equals-emission}
\end{equation}
This is the precise sense in which a single finite group plays three roles: it labels the Narain fixed-point classes, the fractional translations, and the emission matrices. In particular, the symmetry operators obey the same commutator~\eqref{eq:traditional-commutator-general}. Neither \Cref{eq:translation-character} nor \Cref{eq:translation-equals-emission} assumes geometric fixed points, so the lift applies equally to symmetric and asymmetric $\Z3$ orbifolds.

For a direct construction, introduce an auxiliary basis $\{|v\rangle_{\rm aux}\}_{v\in\mathcal A_\Theta}$ of the $|\mathcal A_\Theta|=D^2$ fixed-point classes.
A quantum translation acts by a shift together with a phase,
\begin{equation}
 T^{\rm aux}_u|v\rangle_{\rm aux}=\xi(u,v)|u+v\rangle_{\rm aux}\,,\qquad
 \frac{\xi(v,w)\xi(u,v+w)}{\xi(u,w)\xi(v,u+w)}=C(u,v)\,.
 \label{eq:traditional-nine-general}
\end{equation}
The latter relation follows directly by imposing the commutator of \Cref{eq:traditional-commutator-general} on the $D^2\x D^2$ matrices $T^{\rm aux}_u$, acting on $|w\rangle_{\rm aux}$. For a non-degenerate pairing, the resulting $D^2$-dimensional auxiliary representation decomposes into $D$ equivalent irreducible representations of dimension $D$~\cite{Narain:1986qm}. One such representation gives the $D$-fold multiplicity of physical twisted states. Thus the $D^2$ Narain classes describe quantum shifts among $D$ physical states.
A basis of $\mathcal H_\Theta$ is singled out by a maximal commuting subgroup $\ell\subset\mathcal A_\Theta$, i.e.\ a subgroup of order $D$ on which $\beta$ vanishes (a Lagrangian subgroup, in symplectic terminology). Its $D$ operators commute, and their common eigenvectors form a basis. In this basis the operators of $\ell$ act by phases, those of a complementary subgroup permute the basis vectors (cyclically, for $D=3$), and all others act as products of both. In this sense the twisted states are labeled by the $D$ points of a complementary subgroup rather than by all $D^2$ classes. This is the finite analogue of describing a quantum particle either in the position or in the momentum basis.

For a rank-two translation group $\mathcal A_\Theta\cong\Z3^2$ with non-degenerate pairing, we may choose two quantum shifts $X,Z$ with $XZ=\omega ZX$ and $X^3=Z^3=\Id_3$. These generate the finite Heisenberg group $\Delta(27)$, a central extension of the classical translations (right panel of \Cref{fig:fractional-translations}),
\begin{equation}
 1\longrightarrow\langle\omega\Id_3\rangle\cong\Z3
 \longrightarrow\Delta(27)
 \longrightarrow\mathcal A_\Theta\cong\Z3^2
 \longrightarrow1\,.
 \label{eq:traditional-extension}
\end{equation}
The extra central $\Z3$ records the quantum phase. Being a product of commutators of translations, it acts trivially on untwisted states and as the same phase $\omega$ on every $\Theta$-twisted state. It is therefore the familiar point-group selection rule, which we denote by $\Z3^{\rm PG}$. This $\Z3^{\rm PG}$ is present in every $\Z3$ orbifold, as the quantum symmetry of the orbifold, also when $\mathcal A_\Theta$ is trivial; in that case it is the entire traditional group. The explicit calculation for our $\E6$ model is given in \Cref{app:E6-quantization-check}.

\subsection{Traditional flavor symmetries in the benchmark models}
\label{sec:traditional-benchmarks}

\paragraph{One-sided $\SU3$ and $(\SU3)^3$.}
Both models have a trivial fixed-point quotient, $\mathcal A_\Theta=\{0\}$, with $D=1$ (see \Cref{eq:A2-D1} and \Cref{sec:A2-benchmark}). Therefore $G_{\rm trans}$ is trivial. By \Cref{eq:Gtrans-order}, the only translations along $K$ that survive the twist form $K^*/K\cong\Z3$ for each $\SU3$ block, and the glue identifies them with the center of the corresponding enhanced $\SU3$, which is a gauge transformation. The quantum lift does not change this conclusion. With $D=1$ there is no cocycle, and every lifted operator is a phase on the single twisted ground state. Apart from these gauge phases, the only remaining traditional transformation is the point-group selection rule $\Z3^{\rm PG}$ of \Cref{sec:traditional-quantum}. For the standard embedding of the $(\SU3)^3$ model, it coincides on the massless spectrum of \Cref{eq:A2cubed-untwisted-spectrum,eq:A2cubed-tw-a,eq:A2cubed-tw-b,eq:A2cubed-tw-c} with the central element of $\E6^{\rm obs}\x\SU3$ that acts as $\omega$ on the $\rep{27}$ and as $\omega^2$ on the $\rep3$. Hence these models have no non-trivial traditional flavor symmetry beyond an Abelian phase that is redundant with gauge invariance. Their eclectic group on matter therefore reduces to the residual modular group discussed in \Cref{sec:A2-flavor}.

\paragraph{One-sided $\E6$.}
For the non-factorizable $\E6$ lattice, our fixed-point calculation gives
\begin{equation}
 G_{\rm trans}\cong\mathcal A_\Theta\cong\Z3\x\Z3\,,\qquad
 |\mathcal A_\Theta|=9,\qquad D=3\,.
 \label{eq:E6-traditional-classical}
\end{equation}
The cocycle on these nine classes is non-degenerate, as shown in \Cref{app:E6-quantization-check}. In a convenient basis of the three twisted states, the two fractional translations are represented by
\begin{equation}
 X=\begin{pmatrix}0&1&0\\0&0&1\\1&0&0\end{pmatrix},\qquad
 Z=\diag(1,\omega,\omega^2).
 \label{eq:E6-shift-clock-main}
\end{equation}
They satisfy
\begin{equation}
 X^3=Z^3=\Id_3,\qquad XZ=\omega ZX\,,\qquad
 \omega=\e^{2\pi\I/3}\,,
 \label{eq:E6-XZ-commutator}
\end{equation}
and generate the traditional flavor group
\begin{equation}
 G_{\rm trad}=\langle X,Z\rangle\cong\Delta(27),\qquad
 \Delta(27)/\langle\omega\Id_3\rangle\cong G_{\rm trans}\,.
 \label{eq:E6-traditional-lift}
\end{equation}
The nine translation classes correspond to the nine operators $X^aZ^b$ up to their central phases, acting on three massless twisted states. This is the same shift-and-clock algebra familiar from the symmetric $\mathds T^2/\Z3$ orbifold, although here it arises at a rigid asymmetric background without geometric fixed points.

This realization differs from the symmetric orbifold in two respects. First, since every vector of $K$ takes the form $B_Kx=(x,-\mathcal Ex)^\top$ in the Narain basis (\Cref{eq:BI-BK-compact}), all eight non-trivial classes of $\mathcal A_\Theta\cong\Z3\x\Z3$ mix winding and momentum. Consequently, none of the four maximal commuting subgroups of $\mathcal A_\Theta$ corresponds to a geometric fixed-point basis. Each of them defines an orthonormal basis of $\mathcal H_\Theta$; any two of these four bases have uniform overlaps $|\langle e|f\rangle|^2=1/3$, and the modular transformations of \Cref{sec:E6-physical-triplet} permute them (\Cref{app:E6-quantization-check}). The basis of \Cref{eq:E6-shift-clock-main}, which diagonalizes $\{\Id_3,Z,Z^2\}$, is therefore merely a convenient convention. Second, all four-dimensional gauge bosons, including those of $\E6^{\rm enh}$, carry $p_R=0$ and thus trivial multiplicity matrices. As a result, the gauge group acts trivially on $\mathcal H_\Theta$ and commutes with $G_{\rm trad}\cong\Delta(27)$, so that the traditional flavor symmetry is independent of the enhanced gauge sector (see also \Cref{sec:scope-4d}).

\paragraph{Symmetric $\mathds T^2/\Z3$.}
In the doubled Narain description the symmetric benchmark also has $\mathcal A_\Theta\cong\Z3^2$, now with $V_\perp$ the full four-dimensional Narain space, and the quantum lift~\eqref{eq:translation-equals-emission} applies without change. The difference lies in the maximal commuting subgroups. The pure-winding vector $\widehat N=(1,1,0,0)^\top$ and the pure-momentum vector $\widehat N=(0,0,1,0)^\top$ each generate such a subgroup, and $\beta$ pairs the two non-trivially. The corresponding fractional translations, $t=(\tfrac13,\tfrac23,0,0)^\top$ and $t=(0,0,\tfrac13,\tfrac13)^\top$, are a geometric shift that permutes the three fixed points and a shift of the T-dual coordinate that produces the space-group selection-rule phases~\cite{Baur:2019kwi,Baur:2019iai}. The common eigenbasis of the momentum subgroup consists of the states localized at the three geometric fixed points. The familiar fixed-point parity extends the resulting $\Delta(27)$ to $\Delta(54)$; its relation to modular transformations is explained in \Cref{sec:symmetric-flavor}.

The relation to enhanced gauge symmetry is also different. In the symmetric orbifold the twist rotates the left-movers as well. At the point $T=\omega$, the parent theory has an enhanced $\SU3_L$, which the twist breaks to $\U1^2$, the invariant combinations of its currents. Away from this point the $\U1^2$ is broken further, and $\Delta(54)$ can be understood as the remnant of $\SU3_L$~\cite{Beye:2014nxa}. In the Narain language, at $T=\omega$ the lattice contains $A_2\oplus A_2(-1)$, with the left-moving block spanned by the $\SU3_L$ roots, and $\widehat\Theta_{\rm sym}$ preserves both blocks. However, both blocks are now twisted, and the roots of $\SU3_L$ have non-trivial classes in $\mathcal A_\Theta$. Their emission matrices therefore act non-trivially on the twisted triplet. In the one-sided models the left-moving block $I$ lies in the invariant directions $V_\parallel$, so its roots do not appear in $\mathcal A_\Theta$ at all and the enhanced gauge group acts trivially on the family index. In short, in the symmetric orbifold $\Delta(54)$, and hence its subgroup $\Delta(27)$, can be viewed as a discrete remnant of the left-moving gauge group $\SU3_L$, which is broken by the twist. In the one-sided $\E6$ model, $\Delta(27)/\Z3$ is instead a discrete remnant of the six right-moving $\U1$ gauge symmetries of the parent torus compactification (step (ii) of \Cref{sec:traditional-translations}), which are broken by the twist and, since the right-movers are supersymmetric, can never be enhanced to a non-Abelian group. The only relation to $\E6^{\rm enh}$ is through the glue $K^*/K\cong I^*/I$: the fractional translations in $K^*/K$ coincide with center elements of $\E6^{\rm enh}$, and they are precisely the ones removed in \Cref{eq:Gtrans-order}.

\section{Residual modular symmetries and eclectic flavor groups}
\label{sec:flavor-results}

We now return to the centralizers computed in \Cref{sec:general-symmetry}. After removing the enhanced-gauge Weyl transformations, their action on massless matter gives the residual modular representations. Together with the traditional transformations of \Cref{sec:traditional-flavor}, they determine the eclectic flavor groups of our examples. In a twisted sector the two kinds of transformations act very differently on the fixed-point classes: a fractional translation shifts them, $u\mapsto u+[\widehat N]$, whereas a centralizer element fixes the origin and acts linearly, $u\mapsto gu$, preserving $\beta$. On the twisted states of the $\E6$ model, the former yield $\Delta(27)$ and the latter $T'$.

\subsection{From the Narain centralizer to matter representations}
\label{sec:modular-on-matter}

For the one-sided models, we defined the parent group of flavor modular symmetries $G_{\rm parent}=C_{d,d}(P)/W(I)$ in \Cref{eq:parent-flavor-general}. The group $W(I)$ acts within multiplets of the enhanced gauge group, while the remaining T-dualities can act on their multiplicity spaces. For a chosen set of massless states $\Phi$, the finite modular matrix image is
\begin{equation}
 G_{\rm mod}(\Phi)=\rho_\Phi(G_{\rm parent}) \cong G_{\rm parent}/\ker\rho_\Phi\,.
 \label{eq:modular-image-matter}
\end{equation}
In a twisted sector, the action on the fixed-point classes first determines a finite linear transformation of $\mathcal A_\Theta$. Its action on the quantum twisted states must preserve the cocycle commutator,
\begin{equation}
 \rho(g)\,T_u\,\rho(g)^{-1} \propto T_{g u}\,,
 \qquad
 C(gu,gv)=C(u,v),
 \label{eq:modular-cocycle-compatibility}
\end{equation}
where the proportionality factor includes the phases in the action on the matrices $T_u$ (cf.\ \Cref{eq:E6-Weil-conjugations}), and $\rho(g)$ denotes the matrix representing the centralizer element $g$ on $\mathcal H_\Theta$. For non-degenerate $\beta$, the induced transformations lie in the symplectic group of $(\mathcal A_\Theta,\beta)$, which is $\SL{2,3}$ for $\mathcal A_\Theta\cong\Z3\x\Z3$. Their action on the twisted states can be constructed in terms of Weil matrices, as demonstrated explicitly for the $\E6$ model in \Cref{app:E6-quantization-check}. The matrix group generated by these modular operators and the traditional translations is the eclectic flavor group on the corresponding matter states. The normalizer transformations inverting the orbifold twist also exchange the twisted sectors and provide the possible $\CP$ extension.

\subsection{One-sided $\SU3$ and $(\SU3)^3$ models}
\label{sec:A2-flavor}

\paragraph{A single $\SU3$ block.}
The twisted-state multiplicity is $D=1$, and the traditional group reduces to the phase $\Z3^{\rm PG}$ (\Cref{sec:traditional-benchmarks}). The coinvariant centralizer $C_{\Aut(K)}(\vartheta_{\SU3})\cong\Z6$ contains the orbifold twist $P\cong\Z3$; hence the residual modular quotient is
\begin{equation}
 \frac{C_{\Aut(K)}(\vartheta_{\SU3})}{\langle\vartheta_{\SU3}\rangle} \cong\Z2\,,
 \label{eq:A2-residual-Z2}
\end{equation}
which can act on the unique twisted ground state only by a character,
\begin{equation}
 \rho_{\rm tw}(r)=\bigl(\chi_r\bigr),\qquad \chi_r=\pm1\,.
 \label{eq:A2-one-dimensional-character}
\end{equation}
Thus the twisted-state eclectic matrix image is Abelian: it is generated by $\chi_r$ and the point-group phase $\omega$, i.e.\ it is at most $\Z6$, and the $\Z3^{\rm PG}$ part is redundant with gauge invariance on the massless spectrum. The actual sign depends on the quantum numbers of the physical state. The inversion has an order-four lift on right-moving Ramond states, whose square is $(-1)^{F_{\rm st}}$. The twist-inverting normalizer exchanges the $\Theta$ and $\Theta^2$ sectors as a $\CP$ transformation.

\paragraph{The factorized $(\SU3)^3$ model.}
Again $D=1$ and the traditional group reduces to $\Z3^{\rm PG}$, which on the massless spectrum coincides with a gauge center element (\Cref{sec:traditional-benchmarks}). Here the coinvariant residual modular group is $((\Z6)^3\rtimes S_3)/\Z3^{\rm diag}$, of order $432$. On a single twisted ground state its ordinary action is a one-dimensional character. Writing $g=((n_1,n_2,n_3),\sigma)$, the characters are
\begin{equation}
 \chi(g)=\exp\!\left[\frac{2\pi\I k}{6}(n_1+n_2+n_3)\right] (\operatorname{sgn}\sigma)^\ell\,, \qquad
 k\in\Z6,\quad\ell\in\Z2\,,
 \label{eq:A2cubed-tw-characters}
\end{equation}
so the Abelianization is $\Z6\x\Z2$, and the scalar image of an individual character is a subgroup of $\Z6$. The quantum numbers of the twisted field select its character.

More interestingly, the massless \emph{untwisted} spectrum of \Cref{eq:A2cubed-untwisted-spectrum} contains three families with identical gauge quantum numbers, associated with the three internal complex planes. Their fields $\Phi_U=(\Phi_1,\Phi_2,\Phi_3)^\top$ carry the plane-permutation representation
\begin{equation}
 \rho_U(r)=\begin{pmatrix}0&1&0\\0&0&1\\1&0&0\end{pmatrix},\qquad
 \rho_U(s)=\begin{pmatrix}0&1&0\\1&0&0\\0&0&1\end{pmatrix},\qquad
 r^3=s^2=(sr)^2=\Id_3\,,
 \label{eq:A2cubed-S3-matrices}
\end{equation}
\begin{equation}
 \rho_U(S_3)\cong S_3\,,\qquad
 \rep3_{\rm perm}=\rep1\oplus\rep2\,.
 \label{eq:A2cubed-S3-image}
\end{equation}
This non-Abelian action on massless untwisted families is a finite modular representation, not a traditional fixed-point permutation. Their scalar fields transform as above. The right-moving spinorial lift may carry additional phases: the two generators can be chosen so that
\begin{equation}
 \widehat r^3=1,\qquad
 \widehat s^2=(-1)^{F_{\rm st}},\qquad
 \widehat s\widehat r\widehat s^{-1}=\widehat r^{-1}\,,
 \label{eq:A2cubed-S3-spin-lift}
\end{equation}
giving a twelve-element extension on Ramond states. In the twisted spectrum, the same permutations may also exchange the three enhanced $\SU3_i$ gauge factors, so their action depends on the corresponding gauge representation.

\subsection{The $\E6$ model: modular $T'$ and eclectic $\Omega(1)$}
\label{sec:E6-physical-triplet}

For our main example, \Cref{sec:traditional-benchmarks} established the traditional $\Delta(27)=\langle X,Z\rangle$ on the three massless twisted states. The independent modular transformations arise from the coinvariant centralizer $C_{\Aut(K)}(\vartheta_{\E6})\cong G_{26}$. On the nine Narain classes, its $12\x12$ generators $\widehat C_7,\widehat C_8,\widehat C_9$ induce the symplectic transformations computed in \Cref{app:fixed-points}. Their image is
\begin{equation}
 \operatorname{im}\!\left[G_{26}\longrightarrow\Aut(\mathcal A_\Theta)\right]
 =\SL{2,3}\cong T',\qquad |T'|=24\,,
 \label{eq:E6-phase-space-Tprime}
\end{equation}
with $\widehat C_9$ acting trivially on the nine classes. In the three-dimensional twisted-state space these transformations are represented by the familiar Weil matrices $W_S=\frac{\I}{\sqrt3}\,(\omega^{-rs})_{r,s=0,1,2}$ and $W_T=\diag(\omega^2,1,1)$, i.e.\ the discrete Fourier transform and a diagonal phase matrix (cf.\ \Cref{eq:sym-Tprime-matrices}), which are determined up to phases by their conjugation action on $X,Z$:
\begin{equation}
\begin{aligned}
 W_SXW_S^{-1}&=Z,&\qquad W_SZ W_S^{-1}&=X^{-1},\\
 W_TXW_T^{-1}&=\omega XZ,& W_TZW_T^{-1}&=Z\,.
\end{aligned}
\label{eq:E6-Weil-conjugations}
\end{equation}
With the conventions of \Cref{eq:sym-Tprime-matrices}, the lattice generators $\widehat C_7$ and $\widehat C_8$ induce $W_SW_T$ and $(W_TW_S)^2$, respectively. \Cref{app:E6-quantization-check} checks this directly on the nine fixed-point classes and their quantum operators. The modular image on the three twisted states is therefore $T'$, whereas the traditional operators generate the separate $\Delta(27)$. Their closure is
\begin{equation}
 \langle X,Z,W_S,W_T\rangle \cong\Delta(27)\rtimes T'\cong\Omega(1)\,,\qquad
 |\Omega(1)|=648\,.
 \label{eq:zero-mode-flavor}
\end{equation}
The corresponding classical action on the nine translation classes is the affine group $\Z3^2\rtimes T'$ of order $216$, related to the quantum group by
\begin{equation}
 \Omega(1)/\langle\omega\Id_3\rangle
 \cong(\Z3\x\Z3)\rtimes T'\,.
 \label{eq:Hessian-main}
\end{equation}
This relation, including the different sources of the two factors, is illustrated in the right panel of \Cref{fig:fractional-translations}.

The $G_{26}$ generator $\widehat C_9$ has trivial action on the nine classes, but its left-moving part exchanges conjugate enhanced-gauge representations. Its overall action on the physical twisted states is fixed only after including those quantum numbers. The normalizer generator $\widehat W_{\CP}$ exchanges the $\Theta$ and $\Theta^2$ sectors.

\begin{table}[t]
\centering
\begingroup
\small
\setlength{\tabcolsep}{5pt}
\renewcommand{\arraystretch}{1.30}
\begin{tabular}{@{}p{0.18\textwidth}p{0.16\textwidth}p{0.19\textwidth}p{0.36\textwidth}@{}}
\toprule
\textbf{One-sided model} & $\boldsymbol{G_{\rm trans}}$ & \textbf{Traditional group} & \textbf{Finite matrix action on matter} \\
\midrule
$\SU3$ & $\{1\}$ & $\Z3^{\rm PG}$ & Twisted: Abelian phase ($\subseteq\Z6$) \\
\addlinespace[2pt]
\rowcolor{black!3}
$(\SU3)^3$ & $\{1\}$ & $\Z3^{\rm PG}$ & Twisted: Abelian phase ($\subseteq\Z6$); untwisted: $S_3$ \\
\addlinespace[2pt]
$\E6$ & $\Z3\x\Z3$ & $\Delta(27)\supset\Z3^{\rm PG}$ & Twisted: $\Omega(1)\cong\Delta(27)\rtimes T'$ \\
\bottomrule
\end{tabular}
\endgroup
\caption{Traditional and modular transformations on massless matter in the three one-sided $\Z3$ models. $\Z3^{\rm PG}$ denotes the point-group selection rule, which is the center of $\Delta(27)$ in the $\E6$ model; for the standard embedding of the $(\SU3)^3$ and $\E6$ models it coincides with a gauge center element on the massless spectrum. The scalar characters in the first two rows depend on the physical state.}
\label{tab:onesided-matter-images}
\end{table}

\subsection{Comparison with the symmetric $\mathds T^2/\Z3$ orbifold}
\label{sec:symmetric-flavor}

For the symmetric $\mathds T^2/\Z3$ benchmark, the K\"ahler modulus $T$ is unfixed and the residual modular symmetry is $\SL{2,\Z{}}_T$. Its generators act on the twisted triplet $\Phi=(\Phi_1,\Phi_2,\Phi_3)^\top$ of modular weight $-2/3$ as~\cite{Lauer:1990tm,Baur:2019iai,Nilles:2020nnc}
\begin{equation}
 \rho(\widehat K_S)=\frac{\I}{\sqrt3}
 \begin{pmatrix}1&1&1\\1&\omega^2&\omega\\1&\omega&\omega^2\end{pmatrix},
 \qquad \rho(\widehat K_T)=\diag(\omega^2,1,1)\,,
 \label{eq:sym-Tprime-matrices}
\end{equation}
i.e.\ $\rho(\widehat K_S)=W_S$ and $\rho(\widehat K_T)=W_T$ of \Cref{sec:E6-physical-triplet}. They generate the finite modular image
\begin{equation}
 \Tprime\cong\Gamma_3':=\SL{2,\Z{}}/\Gamma(3) \cong\SL{2,3}\,,\qquad
 |T'|=24\,.
 \label{eq:sym-Tprime}
\end{equation}
The twisted triplet decomposes as $\rep2'\oplus\rep1$ under $T'$. Its traditional fractional translations, discussed in \Cref{sec:traditional-benchmarks}, have the familiar matrices
\begin{equation}
 \rho(A)=\begin{pmatrix}0&1&0\\0&0&1\\1&0&0\end{pmatrix},\qquad
 \rho(B)=\diag(1,\omega,\omega^2),\qquad
 \langle\rho(A),\rho(B)\rangle\cong\Delta(27),
 \label{eq:sym-AB-Delta27}
\end{equation}
and together with fixed-point parity they give $\Delta(54)$,
\begin{equation}
 \rho(C_{\rm fp})=-\begin{pmatrix}1&0&0\\0&0&1\\0&1&0\end{pmatrix},\qquad
 \langle\rho(A),\rho(B),\rho(C_{\rm fp})\rangle\cong\Delta(54)\,,
 \label{eq:Delta54-sym}
\end{equation}
with the overlap
\begin{equation}
 \rho(C_{\rm fp})=\rho(\widehat K_S)^2\,.
 \label{eq:sym-overlap}
\end{equation}
Consequently the combined matrix group is once again $\Omega(1)\cong\Delta(27)\rtimes T'$ of order $648$~\cite{Baur:2019iai,Nilles:2020nnc}.

\subsubsection{The two realizations of $\Omega(1)$}
\label{sec:rigid-eclectic}

The symmetric $\mathds T^2/\Z3$ orbifold and the rigid one-sided $\E6$ model yield the same three-dimensional eclectic group $\Omega(1)\cong\Delta(27)\rtimes T'$. In the Narain formulation the algebraic mechanism is identical in both cases: $\Delta(27)$ is the lift~\eqref{eq:translation-equals-emission} of nine fractional Narain translations, and $T'$ acts through the Weil matrices of $\SL{2,3}$, the group of transformations of $\mathcal A_\Theta$ preserving $\beta$. Their physical origins, however, are rather different. In the symmetric orbifold the cocycle pairs winding with momentum classes; the states localized at the three geometric fixed points diagonalize the pure-momentum subgroup and are permuted by the pure-winding one. In the $\E6$ model the cocycle comes from the twisted lattice $K\simeq\E6(-1)$, no maximal commuting subgroup is geometric, and $T'$ is the image of a finite lattice centralizer rather than of $\SL{2,\Z{}}_T$. This comparison is summarized in \Cref{tab:sym-vs-asym}.
\begin{table}[t]
\centering
\small
\setlength{\tabcolsep}{6pt}
\begin{tabular}{@{}>{\raggedright\arraybackslash}p{0.17\textwidth}>{\raggedright\arraybackslash}p{0.37\textwidth}>{\raggedright\arraybackslash}p{0.37\textwidth}@{}}
\toprule
Ingredient & Symmetric $\mathds T^2/\Z3$ & One-sided asymmetric $\E6$ \\
\midrule
Fixed-point classes & $\mathcal A_\Theta\cong\Z3^2$; $D=3$ & $\mathcal A_\Theta\cong\Z3^2$; $D=3$ \\
Cocycle $\beta$ & Pairs pure-winding with pure-momentum classes & Twisted pairing on $K\simeq\E6(-1)$; all classes mix winding and momentum \\
Family basis & Geometric: states localized at the three fixed points, labeled by the winding classes & No geometric choice; four equivalent bases (overlaps $1/3$) permuted by $T'$ \\
$\Delta(27)$ & Geometric shift (fixed-point permutation) and T-dual shift (selection-rule phases) & Fractional Narain translations along $K$, lifted by~\eqref{eq:translation-equals-emission} \\
$\Tprime$ & Finite matrix image of $\SL{2,\Z{}}_T$ & Finite image of the coinvariant centralizer $G_{26}$ on $\mathcal A_\Theta$ \\
Relation to gauge symmetry & Remnant of the left-moving $\SU3_L$ broken by the twist (enhanced at $T=\omega$) & Remnant of the right-moving $\U1^6_{\rm right}$ broken by the twist; commutes with the unbroken $\E6^{\rm enh}$ \\
Eclectic group & $\Omega(1)\cong\Delta(27)\rtimes T'$ & $\Omega(1)\cong\Delta(27)\rtimes T'$ \\
Narain moduli & K\"ahler modulus $T$ unfixed & All continuous Narain moduli fixed \\
\bottomrule
\end{tabular}
\caption{The two realizations of the eclectic group $\Omega(1)$ in the symmetric and one-sided asymmetric $\Z3$ orbifolds. Both have nine Narain fixed-point classes and three twisted states.}
\label{tab:sym-vs-asym}
\end{table}

As an aside, the same abstract groups also appear inside the lattice centralizer itself:
\begin{equation}
 G_{26}\supset G_{25}\supset\Delta(27),\qquad
 G_{25}/\Delta(27)\cong T',\qquad G_{25}\cong\Omega(1)\,.
 \label{eq:G26-topdown-chain}
\end{equation}
Here $\Delta(27)$ is the kernel of $G_{25}\to T'$, i.e.\ a subgroup of \emph{linear} T-dualities. It acts trivially on the nine classical fixed-point classes, and its center is generated by the orbifold twist $\vartheta_{\E6}$ itself. It is therefore a different group from the traditional $\Delta(27)=\langle X,Z\rangle$ generated by the lifted \emph{fractional translations}, although the two are isomorphic as abstract groups.

The resulting matrices also constrain trilinear couplings, see \Cref{sec:scope-4d}.\footnote{\label{fn:trilinear-R}For three triplets $\Phi,\Psi,\Xi$, the totally antisymmetric contraction $\varepsilon_{rst}\Phi_r\Psi_s\Xi_t$ is $\Delta(27)$-invariant, while $W_S:\varepsilon\mapsto\varepsilon$ and $W_T:\varepsilon\mapsto\omega^2\varepsilon$; equivalently, $\det\rho(\widehat C_7)=\omega^2$ and $\det\rho(\widehat C_8)=\omega$. If the three triplets carry the same one-dimensional character $\chi$ of $G_{26}$, this phase cannot be compensated, because $G_{26}^{\rm ab}\cong\Z6$ implies $\chi^3=\pm1$; for triplets with different characters, the product $\chi_\Phi\chi_\Psi\chi_\Xi$ must be examined case by case. If the resulting phase is non-trivial, a non-vanishing coupling of this type requires the superpotential to transform accordingly, as for a discrete $R$-symmetry.}

\subsection{Scope of the four-dimensional flavor group}
\label{sec:scope-4d}

The matrices above describe the traditional and modular transformations of the relevant twisted and untwisted matter fields. Their realization in a complete heterotic vacuum is determined together with the gauge embedding, worldsheet phases, and orbifold and GSO projections. In the $\E6$ benchmark they already give a concrete three-dimensional realization of the eclectic group $\Omega(1)$.

\paragraph{Flavor versus enhanced gauge symmetry.}
Since the one-sided $\E6$ model has a large enhanced gauge group, one may ask whether $\Omega(1)$ is secretly part of it. It is not. As explained in \Cref{sec:traditional-benchmarks}, the four-dimensional gauge group, including $\E6^{\rm enh}$, acts only on the gauge indices of the massless twisted states and trivially on their family space $\mathcal H_\Theta$, whereas $\Omega(1)$ acts irreducibly on $\mathcal H_\Theta$. The two groups commute and can overlap at most in scalar matrices. The only scalars in $\Omega(1)$ form the center $\langle\omega\Id_3\rangle$ of $\Delta(27)$, which acts as $\omega$ on every $\Theta$-twisted state and trivially on the massless untwisted states. This is the point-group selection rule $\Z3^{\rm PG}$. For the standard embedding, it coincides on the massless spectrum of \Cref{eq:E6-untwisted-spectrum,eq:E6-spectrum-compact} with the central element of $\E6^{\rm obs}\x\SU3$ that acts as $\omega$ on the $\rep{27}$ and as $\omega^2$ on the $\rep3$, and not with an element of $\E6^{\rm enh}$. In contrast, the quotient $\Delta(27)/\Z3\cong G_{\rm trans}$ is the discrete remnant of the right-moving translations broken by the twist (\Cref{sec:traditional-translations}), and $T'$ is the image of $C_{\Aut(K)}(\vartheta)$, from which the gauge Weyl group $W(I)$ has already been removed. Both act non-trivially on the family index. This differs from the symmetric orbifold near $T=\omega$, where the twisted triplet feels the parent $\SU3_L$ (\Cref{sec:traditional-benchmarks}).

\paragraph{Constraints on the effective theory.}
Consequently, the eclectic group constrains the family structure of the effective theory beyond what gauge invariance and the residual modular group $T'$ alone imply. Gauge invariance allows an arbitrary hermitian K\"ahler metric $K_{r\bar s}$ for the three twisted families, and $T'$ alone still allows two parameters because $\rep3=\rep2'\oplus\rep1$. The irreducible $\Delta(27)$ enforces $K_{r\bar s}\propto\delta_{r\bar s}$, and the same holds for the soft scalar masses of these families. Gauge symmetry constrains the family structure only indirectly, through Bose symmetry. For example, the trilinear coupling of three $(\crep{27},\rep3,\rep1;\rep1)$ families uses the contraction $d_{\alpha\beta\gamma}\epsilon_{ijk}$ of $\E6^{\rm obs}\x\SU3$, which is antisymmetric under the exchange of any two fields; Bose symmetry then forces $Y_{rst}=y\,\varepsilon_{rst}$, and the same argument applies to $(\rep1,\crep3,\rep1;\rep{27})^3$. In such cases $\Omega(1)$ provides a consistency condition, namely the $R$-phase discussed in footnote~\ref{fn:trilinear-R}, rather than a further restriction. Finally, all moduli are frozen in the one-sided model, so these symmetries cannot be broken spontaneously by moduli vacuum expectation values, in contrast to the modular $T'$ of the symmetric orbifold at generic $T$.

\section{Summary and Outlook}
\label{sec:conclusions}

We have analyzed the properties of Narain orbifolds. As they
also include asymmetric orbifolds, the simple geometrical
interpretation of symmetric orbifolds is lost. A first question
concerns the multiplicity of twisted states. In symmetric
orbifolds, they correspond to the number of fixed points in
the $d$-dimensional compactified space. Ignoring the gauge degrees of freedom, the Narain space is
$(d,d)$-dimensional as it corresponds to winding and momentum
modes built from the left- and right-movers of string theory.
The multiplicity of twisted states thus needs a more elaborate
discussion. In the case of a symmetric twist there is an equal
contribution from the left and right movers that individually
corresponds to the square root of this multiplicity and the
product is an integer. In the asymmetric case we also have
a ``square root contribution'' from each of them, but now we have
to relate them to the fixed points of the $(d,d)$-dimensional
Narain lattice. One might then worry whether the left- and right-moving
contributions lead to a multiplicity of the twisted states that is
still an integer. This is in fact related to special
consistency conditions for asymmetric orbifolds that require
frozen moduli. In the case of the one-sided twisted orbifolds
discussed here, all moduli are frozen. This leads to enhanced
gauge symmetries like \SU3 or \E6 in the examples discussed
here. In addition to these gauge symmetries, we might have
flavor symmetries that act nontrivially on the twisted states.

The multiplicity of twisted states is related to the square root
of the number of inequivalent Narain fixed-point classes. Properties of the Narain lattice make sure that this is an integer.
These classes also label fractional translations of the Narain space group.
We have studied their traditional flavor transformations in \Cref{sec:traditional-flavor}
and combined them with the modular representations in \Cref{sec:flavor-results}.
To determine the multiplicity of twisted states, we have discussed
two methods: (i) the ``Null-Space''  method discussed in the
original asymmetric orbifold constructions and (ii) the
``Projector'' method designed for Narain orbifolds in general.
A naive application of these methods might lead to different
answers. A careful inspection shows, however, that one needs
additional restrictions in both cases to isolate independent
Narain fixed points to avoid overcounting. The explicit
discussion is given in \Cref{sec:fixed-methods}. Once these constraints
are fulfilled, the results of the two methods agree. For
explicit calculations the projector method seems to be
preferred, especially in the more complicated cases as e.g.\
the one-sided \E6 orbifold as discussed in \Cref{sec:E6glue,app:fixed-points}.

Symmetries of the system, including enhanced gauge symmetries
and flavor symmetries, arise from the $O_{\widehat\eta}(d,d;\Z{})$ centralizer
of the orbifold point group defined in \Cref{sec:Narain2T-dualities} (again we
can identify translational and rotational symmetries of the
twisted Narain lattice). In addition, we have a candidate for
\CP symmetry that arises from the outer automorphisms of the
point group $P$, completing the centralizer to the normalizer.
In the \Z3 case discussed here $\mathrm{Out}(P)\cong\Z2$ is the standard
\CP-enhancement of this orbifold~\cite{Baur:2019kwi}.

Since symmetric orbifolds are well understood,
we have concentrated here, for simplicity, on orbifolds with a one-sided twist
acting only on the right-movers, in order to explain the subtleties of asymmetric orbifolds.
In this case, enhanced gauge symmetries and flavor symmetries can be cleanly disentangled.
Technically, this is achieved by means of the sublattices $I$ and $K$ defined
in \Cref{sec:generic-IK} (see \Cref{eq:IK-general}), where $I$ ($K$) lies along the left-moving (right-moving) directions.
Hence, the twist acts only on $K$, whereas $I$ gives rise to the enhanced gauge symmetries
(such as \SU3 and \E6 in our examples), whose Weyl groups are contained in $\Aut(I)$.
In one-sided asymmetric orbifolds, all Narain moduli are fixed, the Narain centralizer is finite,
and its action on matter can be determined independently of the enhanced gauge symmetry.
In contrast, symmetric orbifolds may retain continuous moduli, and their centralizer can be infinite,
such as $\SL{2,\Z{}}_T$. On the twisted triplet of our symmetric benchmark,
the finite representation matrices generate $T'$.

We have illustrated our general results via special benchmark
examples. As a warm-up, we have discussed the 2-dimensional
asymmetric \Z3 orbifold with \SU3 gauge enhancement and
trivial multiplicity of the twisted states. Its centralizer is $\Z6\x S_3$;
after removing the gauge Weyl group $S_3$, one obtains $G_{\rm parent}=\Z6$,
whose action on a massless twisted state reduces to at most a sign after modding out the orbifold twist.
Results for our examples are shown in \Cref{tab:normalizers-summary}.
The $\SU3^3$ model in $d=6$ has also trivial twisted
multiplicity. Its centralizer is $(\Z6\x S_3)^3\rtimes S_3$, with $G_{\rm parent}=(\Z6)^3\rtimes S_3$
after removing the gauge Weyl factors. Here $P$ is only the diagonal $\Z3$.
The massless twisted-state multiplicity is $D=1$, whereas three massless untwisted families carry a non-Abelian $S_3$ permutation representation.

Nontrivial flavor multiplicity $D=3$ appears in the model
with enhanced \E6. The centralizer includes the Weyl group
of \E6 (with 51\,840 elements) as well as $G_{26}$ of order $1\,296$.
Its action on the nine fixed-point classes has image $T'$.
The nine classes also form the fractional translation group $\Z3\x\Z3$; their vertex-operator cocycle yields the traditional $\Delta(27)$ on the three massless twisted states.
Combined with $T'$, it leads to the eclectic group $\Omega(1)\cong\Delta(27)\rtimes T'$.
It commutes with $\E6^{\rm enh}$, which acts trivially on the family index, and $\Delta(27)/\Z3$ is the discrete remnant of the right-moving translations broken by the twist.
The same eclectic group appears in the symmetric $\mathds T^2/\Z3$ orbifold~\cite{Baur:2019kwi,Baur:2019iai,Nilles:2020kgo}, where it arises from the same quantum lift of nine fractional Narain translations but with a geometric choice of family basis.
The appearance of the same group $\Omega(1)$ in two such different benchmarks is intriguing. Whether it is a universal feature of $\Z3$ orbifolds with three twisted families, or a coincidence of these two examples, can only be decided by a systematic study of further asymmetric orbifolds.
It is interesting to see that the same group also appears in a different construction from
a bottom-up perspective~\cite{Feruglio:2026xxo,Liu:2026xsi}. It would be interesting
to find a top-down explanation of this example as well.

In the present paper we have discussed the question of flavor
symmetries in Narain orbifolds from general principles and
illustrated our results in some examples based on one-sided
\Z3 twists. Further constructions~\cite{Beye:2013moa,Beye:2013ola} could
be analyzed to reveal the full complexity of Narain orbifolds.

\vspace{-4mm}
\section*{Acknowledgments}
This work was partly supported by UNAM-PAPIIT IN117226. The work of X-G.L. is supported by
Universidad Nacional Aut\'onoma de M\'exico Postdoctoral Program (POSDOC).
While the ideas, methods and algorithms presented in this work were conceived and developed by the authors,
we acknowledge the use of Claude and ChatGPT to assist with routine tasks and some calculations, all of which were independently verified by the authors.

\appendix
\crefalias{section}{appendix}

\section{Narain nomenclature and conventions}
\label{app:lattice-toolkit}

This appendix provides a concise guide to the lattice concepts used in the main text. We review the essential ingredients, such as Cartan/Gram matrices, dual lattices and discriminant groups, lattice gluing, invariant/coinvariant sublattices, and the Smith normal form, and illustrate them using our two recurring root lattices, $\SU3$ and $\E6$. For comprehensive mathematical treatments, see Nikulin~\cite{Nikulin:1980} and Conway--Sloane~\cite{ConwaySloane:1999}. We provide \Cref{tab:lattice-dictionary} as a reference for these concepts.

\begin{table}[h!]
\centering
\small
\setlength{\tabcolsep}{6pt}
\begin{tabular}{@{}p{0.37\textwidth}p{0.55\textwidth}@{}}
\toprule
Lattice concept & Physical role in this paper \\
\midrule
Cartan/Gram matrix $Q$ & Integral bilinear inner product; sets the torus metric $G_* = Q/2$ \\
Even, self-dual lattice $\Gamma_{d,d+16}$ & Modular-invariant heterotic momentum--winding--gauge lattice \\
Norm-two left-moving vectors & Massless Ka\v{c}--Moody root vectors of enhanced gauge symmetries \\
Discriminant group $A_\Lambda=\Lambda^*/\Lambda$ & Fractional weight classes modulo roots; data used for lattice gluing \\
Glue vectors / anti-isometry $\phi$ & Correlated fractional left/right vectors reconstructing $\Gamma_{d,d}$ from $K\oplus I$ \\
Finite-order lattice automorphism & Crystallographic orbifold twist $\vartheta \in \Aut(\Lambda)$ \\
Invariant / coinvariant sublattices $I$, $K$ & Left/right sublattices fixed ($I$) or nontrivially rotated ($K$) by the twist \\
Centralizer / normalizer & T-dualities preserving each twisted sector ($C$) / permuting twisted sectors ($N$) \\
Smith normal form (SNF) & Algorithm to extract the structure and order of finite lattice quotients \\
\bottomrule
\end{tabular}
\caption{``Dictionary'' between the integral lattice concepts reviewed in this appendix and their physical roles in the main text.}
\label{tab:lattice-dictionary}
\end{table}

\subsection{Root lattices and discriminant groups}

For a lattice $\Lambda$ generated by basis vectors $\alpha_i$, the Gram matrix $Q_{ij}=\alpha_i\cdot\alpha_j$ determines the squared norm $v^2=n^\top Qn$ of a lattice vector $v=\sum_i n_i\alpha_i$ with $n\in\Z{}^r$. The lattice is integral when $Q$ has integer entries and even when $v^2\in 2\Z{}$ for every lattice vector. In our convention $G_*=Q/2$. The dual lattice $\Lambda^*$ consists of all vectors in the real span of $\Lambda$ that have integral inner products with all vectors in $\Lambda$. For an integral lattice, $\Lambda\subseteq\Lambda^*$, and the finite quotient $A_\Lambda=\Lambda^*/\Lambda$, called the discriminant group, has order $|\det Q|$; for simply-laced root lattices it is the familiar quotient of weights by roots. Thus,
\begin{equation}
 A_{\SU3}\cong A_{\E6}\cong\Z3,\qquad
 A_{\E8}=0,\qquad |A_\Lambda|=|\det Q|.
 \label{eq:app-discriminant}
\end{equation}
For an even lattice, the fractional squared norm $q_\Lambda([x])=x^2\bmod{2\Z{}}$ also descends to $A_\Lambda$. For a lattice $R$, the notation $R(-1)$ denotes the same lattice with the opposite Gram matrix $-Q$.

\subsection{Gluing and invariant lattices}
The Narain lattice $\Gamma_{d,d}$ is even and self-dual. In the one-sided examples of this paper its invariant and coinvariant sublattices $I=\ker(\Id-\widehat\Theta)\cap \Gamma_{d,d}$ and $K=I^\perp\cap \Gamma_{d,d}$ satisfy $I\simeq R$ and $K\simeq R(-1)$. Their direct sum generally has finite index in $\Gamma_{d,d}$: for $R=\SU3$ or $\E6$, $[\Gamma_{d,d}:K\oplus I]=3$. The vectors of $\Gamma_{d,d}$ that are not in $K\oplus I$ are sums $k+i$ of fractional weight vectors $k\in K^*$ and $i\in I^*$ whose discriminant classes are paired by the glue map, $[k]=\phi([i])$, with opposite fractional norms so that the full Narain vector remains even.

A block-diagonal pair $(b,a)\in\Aut(K)\x\Aut(I)$ is therefore an integral Narain duality precisely when its induced actions obey $\bar b\circ\phi=\phi\circ\bar a$, the condition used in \Cref{eq:glue-condition-general}. This explains why lattice automorphisms of $I$ and $K$ cannot always be chosen independently.

\subsection{Smith normal form}
The Smith normal form (SNF) of an integer matrix $M$ is $UMV=\operatorname{diag}(d_1,\ldots,d_s,0,\ldots,0)$ with $U,V$ unimodular and $d_i\mid d_{i+1}$. The non-unit $d_i$ give the torsion factors $\bigoplus_i\Z{d_i}$ of $\Z{}^r/M\Z{}^r$, while each zero gives a free factor $\Z{}$; for $M=\Id-\widehat\Theta$, these are the invariant directions. For the $\E6$ example, $\operatorname{SNF}(\Id-\widehat\Theta)=\operatorname{diag}(1^4,3^2,0^6)$, which gives the nine-element transverse quotient $\mathcal A_\Theta\cong\Z3^2$. This counts Narain fixed-point classes, not independent quantum twisted states: the latter have degeneracy $D=3$, as explained in \Cref{sec:degeneracy}.

\section{Generalized metric for one-sided asymmetric $\Z3$ orbifolds}
\label{sec:HmetricAsymmetricZ3}

To derive the generalized metric~\eqref{eq:Hstar-general}, we restrict to the compact $(d,d)$ sector of one-sided orbifolds, $\theta_L=\Id_d$, and start from eq.~(3.7) of Ref.~\cite{GrootNibbelink:2020dib},
\begin{equation}
  \frac{\mathcal{H}+\widehat{\eta}}{2}=\mathcal{H}\widehat{\mathcal{P}}_L=E^\top \mathcal{P}_L E\,,
\end{equation}
where $\widehat{\mathcal P}_L$ is the left-projector in the Narain lattice basis, and the left-projector $\mathcal{P}_L$ is written as
\begin{equation}
\mathcal{P}_L=
\begin{pmatrix}
0 & 0 \\
0 & \Id_d
\end{pmatrix}.
\end{equation}
On the other hand, we have invariant and transverse projectors from \eqref{eq:projectors-new}.
When $\theta_R$ has no eigenvalue one, as in our examples, the $\widehat\Theta$-invariant subspace is precisely the left-moving one, so that
\begin{equation}
\widehat{\mathcal{P}}_L=\widehat{\mathcal P}_{\Theta}^{\parallel} =\frac1N\sum_{k=0}^{N-1}\widehat\Theta^k\,,
\end{equation}
and the first equality gives $\mathcal H(2\widehat{\mathcal P}_\Theta^\parallel-\Id)=\widehat\eta$. Since $(2\widehat{\mathcal P}_\Theta^\parallel-\Id)^2=\Id$, this implies $\mathcal H=\widehat\eta\,(2\widehat{\mathcal P}_\Theta^\parallel-\Id)$ for a one-sided orbifold of any order $N$. For $N=3$ this reads
\begin{equation}
\mathcal{H}=\frac{1}{3}\widehat{\eta}(2\widehat{\Theta}+2\widehat{\Theta}^2 -\Id).
\end{equation}
This reproduces \eqref{eq:Hstar-general}.

\section{Narain fixed-point quotient and its centralizer action}
\label{app:fixed-points}

This appendix lists the explicit fixed-point representatives used to verify the equivalence of the projector and null-space methods after imposing \Cref{eq:fixed-equivalence}, and details the induced action of the centralizer $G_{26}\cong[1296,2895]$ on the fixed-point classes $\mathcal A_\Theta$ for the $\E6$ model. Throughout, we use the same $(n,m)$ Narain basis as in the main text.

\subsection{Symmetric $\mathds T^2/\Z3$}

For the symmetric twist $\widehat\Theta_{\rm sym}$ in \Cref{eq:theta-symmetric-A2}, the nine projector representatives of $\mathcal A_{\Theta_{\rm sym}} \cong \Z3\x\Z3$ are
\begin{equation}
\begin{aligned}
\mathcal F_{\rm sym}=\frac13\Bigl\{&
(0,0,0,0),\ (1,2,0,0),\ (2,1,0,0),\\
&(0,0,1,1),\ (1,2,1,1),\ (2,1,1,1),\\
&(0,0,2,2),\ (1,2,2,2),\ (2,1,2,2)
\Bigr\}.
\end{aligned}
\label{eq:fixed-sym-app}
\end{equation}
Because $\Id_4 - \widehat\Theta_{\rm sym}$ has no zero eigenvalues, all nine representatives are inequivalent under \Cref{eq:fixed-equivalence}.

\subsection{One-sided $\mathds T^2/\Z3$ with $\SU3$ lattice}

For the one-sided $\SU3$ twist $\widehat\Theta_{\SU3}$ in \Cref{eq:theta-A2-sr}, the raw null-space and projector scans modulo $\Z{}^4$ yield the three transverse representatives
\begin{align}
\mathcal F_{\SU3}^{\rm null}
 &=\frac13\Bigl\{(0,0,0,0),\ (1,2,-1,2),\ (2,1,-2,1)\Bigr\},
 \label{eq:A2-null-app}\\
\mathcal F_{\SU3}^{\rm proj}
 &=\frac13\Bigl\{(0,0,0,0),\ (1,14,-1,-13),\ (2,13,-2,-11)\Bigr\}.
 \label{eq:A2-proj-app}
\end{align}
The corresponding lattice translation vectors $\widehat N = (\Id_4 - \widehat\Theta_{\SU3})\widehat Y_{\rm fix}$ for the projector representatives are $(0,0,0,0)$, $(5,9,-5,-4)$, and $(5,8,-5,-3)$, which satisfy
\begin{equation}
\begin{aligned}
(5,9,-5,-4)^\top &= (\Id_4-\widehat\Theta_{\SU3})(5,9,0,0)^\top,&
(5,8,-5,-3)^\top &= (\Id_4-\widehat\Theta_{\SU3})(5,8,0,0)^\top.
\end{aligned}
\end{equation}
Hence all three representatives are equivalent to $(0,0,0,0)$ under \Cref{eq:fixed-equivalence}, confirming $|\mathcal A_{\Theta_{\SU3}}| = 1$. Notice as well that the candidates from the two methods are equivalent by the residual lattice equivalence \eqref{eq:fixed-equivalence}; in fact, they already coincide modulo $\Z{}^4$, since they differ by $(0,4,0,-5)$ and $(0,4,0,-4)$.

\subsection{One-sided $\mathds T^6/\Z3$ with $\E6$ lattice}

For the $12\x 12$ $\E6$ twist $\widehat\Theta$ in \Cref{eq:theta12-v2}, the null-space and projector constructions (after quotienting by \Cref{eq:fixed-equivalence}) yield the nine inequivalent transverse representatives
\begingroup
\scriptsize
\setlength{\arraycolsep}{2.5pt}
\begin{equation}
\mathcal F_{\E6}^{\rm null}=\frac13
\begin{pmatrix}
0&0&0&0&0&0&0&0&0&0&0&0\\
0&2&1&0&0&-2&2&-1&-1&0&0&0\\
0&0&-2&-1&0&0&0&-2&-2&1&-1&-2\\
0&0&2&-2&0&0&0&2&-1&2&-2&2\\
0&2&0&1&0&1&2&-2&1&-1&1&-1\\
0&2&2&2&0&1&2&0&0&-2&2&1\\
0&1&2&0&0&2&1&1&-2&0&0&0\\
0&1&1&1&0&2&1&0&0&-1&1&-1\\
0&1&0&2&0&2&1&-1&2&-2&2&-2
\end{pmatrix},
\qquad
\mathcal F_{\E6}=\frac13
\begin{pmatrix}
0&1&1&1&0&2&1&0&0&2&1&2\\
0&2&2&2&0&1&2&0&0&1&2&1\\
0&0&0&0&0&0&0&0&0&0&0&0\\
1&2&2&2&2&0&1&0&0&1&0&2\\
1&0&0&0&2&2&2&0&0&0&1&1\\
1&1&1&1&2&1&0&0&0&2&2&0\\
2&0&0&0&1&1&1&0&0&0&2&2\\
2&1&1&1&1&0&2&0&0&2&0&1\\
2&2&2&2&1&2&0&0&0&1&1&0
\end{pmatrix},
\label{eq:9-fixed-E6-null-app}
\end{equation}
\endgroup
where each row is one representative $\widehat Y_{\rm fix}^\top$. The two sets do not need to match row by row before quotienting, since the two algorithms pick different coset representatives of the same quotient group $\mathcal A_\Theta$.
Indeed, the raw projector scan modulo $\Z{}^{12}$ produces $27$ transverse representatives (corresponding to $K/(\Id-\vartheta_{\E6})K \cong \Z3^3$), which are reduced by the glue-vector equivalences in \Cref{eq:fixed-equivalence} to the nine classes above; the null-space method gives a different set of nine representatives spanning the exact same quotient $\mathcal A_\Theta\cong\Z3^2$. This can also be seen directly from the Smith normal form of $\Id_{12}-\widehat\Theta$ over $\Z{}^{12}$:
\begin{equation}
 \operatorname{SNF}(\Id_{12}-\widehat\Theta)
 =\diag(1,1,1,1,3,3,0,0,0,0,0,0),
 \label{eq:A6-SNF}
\end{equation}
where the six zeros correspond to the rank-six invariant sublattice $I\simeq \E6$, and the two non-unit invariant factors $(3,3)$ show directly that $\mathcal A_\Theta \cong \Z3\x\Z3$. By \Cref{eq:translation-fixedpoint-isomorphism}, these nine classes also label nine fractional translational outer automorphisms of the Narain space group.

\paragraph{Centralizer action on the fixed-point classes $\mathcal A_\Theta$.}
If $\widehat\Sigma \in C_{6,6}(P)$ commutes with $\widehat\Theta$, then
$\widehat\Sigma\Gamma_{6,6}=\Gamma_{6,6}$ and
\begin{equation}
 \widehat\Sigma(\Id-\widehat\Theta)\Gamma_{6,6}
 =(\Id-\widehat\Theta)\Gamma_{6,6}.
 \label{eq:centralizer-preserves-relations-app}
\end{equation}
Hence every centralizer element induces a well-defined group automorphism
$[\widehat N]\mapsto[\widehat\Sigma \widehat N]$ on $\mathcal A_\Theta \cong K/(\Id-\vartheta_{\E6})K^*$. Expressing vectors of the coinvariant sublattice $K$ as $B_K x$ with $x\in \Z{}^6$ in the six-dimensional basis $B_K$ of \Cref{eq:BI-BK-compact}, the projection from $x\in \Z{}^6$ onto the two $\Z3$ generators of $\mathcal A_\Theta \cong \Z3\x\Z3$ is given explicitly by the $2\x 6$ reduction matrix $\mathsf L_\Theta$:
\begin{equation}
 q(x)=\mathsf L_\Theta x\bmod3,
 \qquad
 \mathsf L_\Theta=
 \begin{pmatrix}1&2&2&2&1&0\\1&0&2&2&0&1\end{pmatrix}.
 \label{eq:q-map-app}
\end{equation}
In \Cref{sec:generators}, the coinvariant centralizer $G_{26}$ is generated by the $6\x 6$ $B_K$-blocks $b_7, b_8, b_9$ of the $12\x 12$ Narain matrices $\widehat C_7,\widehat C_8,\widehat C_9$. Defined by $q(b_a x) = \overline b_a q(x) \bmod 3$, their induced $2\x2$ matrices on $\mathcal A_\Theta \cong \Z3\x\Z3$ are
\begin{equation}
 \overline b_7=\begin{pmatrix}2&1\\2&0\end{pmatrix},
 \qquad
 \overline b_8=\begin{pmatrix}2&2\\1&0\end{pmatrix},
 \qquad
 \overline b_9=\Id_2
 \bmod~3\,.
 \label{eq:bbar-app}
\end{equation}
The matrices $\overline b_7$ and $\overline b_8$ have determinant $1 \bmod 3$ and generate the 24-element group $\SL{2,3} \cong \Tprime$, while $\overline b_9 = \Id_2 \bmod 3$ shows explicitly that $b_9$, which extends $G_{25}$ to $G_{26}$, acts trivially on $\mathcal A_\Theta$, so that $G_{25}$ and $G_{26}$ have the same image $\Tprime$: any $g\in G_{25}$ and $b_9g$ induce the exact same transformation on the finite set of fixed-point classes.
Furthermore, comparing \Cref{eq:bbar-app} with the conjugation action of
$G_{25}/\Delta(27) \cong T'$ on $\Delta(27)/Z(\Delta(27)) \cong \Z3\x\Z3$, where $\Delta(27)$ denotes the kernel of $G_{25}\to T'$ in \Cref{eq:G26-topdown-chain} (not the traditional $\langle X,Z\rangle$), establishes the $T'$-module isomorphism
\begin{equation}
 \mathcal A_\Theta\cong_{T'}\Delta(27)/Z(\Delta(27))\cong\Z3\x\Z3\,,
 \label{eq:ATheta-H3-app}
\end{equation}
which matches the symplectic action used in the twisted-state construction in \Cref{sec:E6-physical-triplet}.

\section{Fractional translations and quantum operators in the $\E6$ model}
\label{app:E6-quantization-check}

This appendix provides the explicit calculations underlying \Cref{sec:traditional-flavor} and the $\E6$ results of \Cref{sec:E6-physical-triplet}. We first compute the worldsheet cocycle on the nine $\E6$ fixed-point classes, then show explicitly how the nine-dimensional auxiliary space decomposes into the three-dimensional physical family space $\mathcal H_\Theta\cong\mathds C^3$ on which $X$ and $Z$ act, and finally derive the $3\x3$ modular and \CP matrices induced by the Narain normalizer generators.

\subsection{Vertex operators and the fractional-translation cocycle}

Following Narain, Sarmadi, and Vafa~\cite{Narain:1986qm}, an untwisted state of Narain momentum $p=(p_R,p_L)$ is emitted from a twisted sector by a vertex operator of the form
\begin{equation}
 V_p(z,\bar z)=T_p:\!\exp\!\left[\I p_L\cdot y_L(z)+\I p_R\cdot y_R(\bar z)\right]\!:\,,
 \label{eq:E6-vertex-operator-app}
\end{equation}
where oscillator and gauge factors are suppressed, and the finite matrix $T_p$ acts on the twisted ground states. Worldsheet consistency for two untwisted emissions requires~\cite{Narain:1986qm}
\begin{equation}
 T_p T_{p'} = C(p,p')\,T_{p'} T_p\,.
 \label{eq:E6-original-vertex-commutator}
\end{equation}
In our one-sided $\E6$ model, the relevant shifts along the twisted right-moving directions are labeled by $x,y\in K\simeq\E6(-1)$. Specializing the order-three cocycle~\eqref{eq:beta-general} to the twist $\vartheta_{\E6}$ and the negative-definite inner product $-Q$ of $K$ yields
\begin{equation}
 C(x,y)=\omega^{\beta(x,y)}\,,\qquad
 \beta(x,y)=x^\top Q(\vartheta_{\E6}-\vartheta_{\E6}^2)y\bmod 3\,,\qquad
 \omega=\e^{2\pi\I/3}\,.
 \label{eq:E6-derived-cocycle}
\end{equation}
Because $\vartheta_{\E6}$ preserves $Q$ and satisfies $\vartheta_{\E6}^3=\Id_6$, the $6\x6$ integer matrix $Q(\vartheta_{\E6}-\vartheta_{\E6}^2)$ is antisymmetric. Substituting the explicit matrices of \Cref{eq:GE6-v2,eq:E6-vartheta} gives the congruence
\begin{equation}
 Q(\vartheta_{\E6}-\vartheta_{\E6}^2)
 \equiv -\mathsf L_\Theta^\top J_0 \mathsf L_\Theta \bmod 3\,,\qquad
 J_0=\begin{pmatrix}0&1\\-1&0\end{pmatrix}\,,
 \label{eq:E6-cocycle-L-identity}
\end{equation}
where $\mathsf L_\Theta$ is the $2\x6$ quotient matrix of \Cref{eq:q-map-app}. Hence $\beta(x,y)$ depends only on the nine fixed-point classes in $\mathcal A_\Theta\cong\Z3\x\Z3$, has rank two modulo $3$ with radical $\ker\mathsf L_\Theta$, and defines a non-degenerate antisymmetric pairing on $\mathcal A_\Theta$. Flipping the sign of the second coordinate via
\begin{equation}
 q(x)=\mathsf L_\Theta x\,,\qquad
 \widetilde q(x)=Fq(x)=(a,b)^\top\in\Z3\x\Z3\,,\qquad
 F=\diag(1,-1)\,,
 \label{eq:E6-signed-coordinates}
\end{equation}
brings the pairing into the canonical symplectic form
\begin{equation}
 \beta(x,y)=\widetilde q(x)^\top J_0\,\widetilde q(y)\bmod 3\,.
 \label{eq:E6-cocycle-canonical}
\end{equation}
In particular, the two basis classes $(1,0)^\top$ and $(0,1)^\top$ do not commute, acquiring the cocycle phase $\omega$.

\subsection{The three-dimensional family space and reduction from nine classes}
\label{sec:3Dfamilyspace}

For each massless twisted gauge multiplet in \Cref{eq:E6-spectrum-compact}---such as $3\,(\crep{27},\rep3,\rep1;\rep1)$---modular invariance fixes the twisted ground-state degeneracy to $D=3$ (\Cref{eq:E6-D}). The three degenerate ground states span the three-dimensional family space $\mathcal H_\Theta\cong\mathds C^3$, which carries the horizontal generation index of the four-dimensional chiral superfields $\Phi=(\Phi_0,\Phi_1,\Phi_2)^\top$.

Because the two $\Z3$ generators of $\mathcal A_\Theta\cong\Z3\x\Z3$ have commutator $\omega$, their quantum operators $X$ and $Z$ on $\mathcal H_\Theta$ obey $X^3=Z^3=\Id_3$ and $XZ=\omega ZX$, and therefore cannot be diagonalized simultaneously. We choose an orthonormal basis $\{|0\rangle,|1\rangle,|2\rangle\}$ of $\mathcal H_\Theta$ consisting of $Z$-eigenstates,
\begin{equation}
 Z|r\rangle = \omega^r|r\rangle\,,\qquad
 X|r\rangle = |r-1\rangle\qquad (r=0,1,2\bmod 3)\,.
\end{equation}
This basis labels the three physical families and fixes the $3\x3$ shift and clock matrices
\begin{equation}
 X=\begin{pmatrix}0&1&0\\0&0&1\\1&0&0\end{pmatrix}\,,\qquad
 Z=\diag(1,\omega,\omega^2)\,,\qquad
 XZ=\omega ZX\,,
 \label{eq:E6-clock-shift-app}
\end{equation}
which generate the traditional flavor group $\Delta(27)=\langle X,Z\rangle$ with center $\langle\omega\Id_3\rangle$. It is convenient to associate to each class $v=(a,b)^\top\in\Z3\x\Z3$ the normalized shift operator
\begin{equation}
 T(a,b)=\omega^{ab}X^aZ^b\,,\qquad
 T(a,b)^3=\Id_3\,,\qquad
 T(v)T(u)=\omega^{v^\top J_0 u}\,T(u)T(v)\,,
 \label{eq:E6-Weyl-ops}
\end{equation}
where the phase $\omega^{ab}$ ensures that the modular matrices below act on $T(v)$ without residual phases. Comparing with \Cref{eq:E6-cocycle-canonical}, the emission matrix of a momentum $x\in K$ is $T_x\simeq T(\widetilde q(x))$, which is why we use the same letter, and by \Cref{eq:translation-equals-emission} the fractional translation associated with a fixed-point class $\widetilde q$ acts on $\mathcal H_\Theta$ as $T(\widetilde q)^{-1}$ (up to an overall phase). We have verified the phase identity~\eqref{eq:translation-character} directly for all eighteen representatives in \Cref{eq:9-fixed-E6-null-app} and all $p\in K$. \Cref{tab:E6-Weyl-dictionary} lists the correspondence between the nine projector representatives $\mathcal F_{\E6}$ of \Cref{eq:9-fixed-E6-null-app} and the operators $T(a,b)$.

\begin{table}[h]
\centering
\small
\setlength{\tabcolsep}{8pt}
\begin{tabular}{@{}c|ccc@{}}
\toprule
$a\backslash b$ & $0$ & $1$ & $2$ \\
\midrule
$0$ & 3: $\Id_3$ & 1: $Z$ & 2: $Z^2$ \\
$1$ & 9: $X$ & 7: $\omega XZ$ & 8: $\omega^2XZ^2$ \\
$2$ & 6: $X^2$ & 4: $\omega^2X^2Z$ & 5: $\omega X^2Z^2$ \\
\bottomrule
\end{tabular}
\caption{The nine $\E6$ fixed-point classes $\widetilde q=(a,b)^\top$ and their operators $T(a,b)$ on $\mathcal H_\Theta$. Each entry specifies the row number of the corresponding representative in the projector list $\mathcal F_{\E6}$ of \Cref{eq:9-fixed-E6-null-app}.}
\label{tab:E6-Weyl-dictionary}
\end{table}

More generally, $\mathcal A_\Theta\cong\Z3\x\Z3$ contains four maximal commuting subgroups of order three, generated by $(0,1)$, $(1,0)$, $(1,1)$, and $(1,2)$---corresponding to $Z$, $X$, $\omega XZ$, and $\omega^2XZ^2$. Each subgroup defines a common orthonormal eigenbasis of $\mathcal H_\Theta$, and any two of these four bases have uniform overlaps $|\langle e|f\rangle|^2=1/3$. None of the four bases is distinguished by geometry; as shown below, the modular $T'$ transformations permute them.

To see explicitly how the three-dimensional space $\mathcal H_\Theta$ emerges from the nine fixed-point classes in the auxiliary construction of Ref.~\cite{Narain:1986qm}, let $\{|a,b\rangle_{\rm aux}\}_{a,b\in\Z3}$ denote the nine-dimensional auxiliary basis labeled by $\mathcal A_\Theta\cong\Z3\x\Z3$. Including the cocycle phases of \Cref{eq:traditional-nine-general}, the two quantum translations $X_{\rm aux}=T^{\rm aux}_{(1,0)}$ and $Z_{\rm aux}=T^{\rm aux}_{(0,1)}$ act on $\mathds C^9$ as the $9\x9$ phase-weighted shift matrices
\begin{equation}
 \begin{aligned}
 X_{\rm aux}|a,b\rangle_{\rm aux}&=\omega^{-b}|a+1,b\rangle_{\rm aux}\,,\\
 Z_{\rm aux}|a,b\rangle_{\rm aux}&=\omega^{a}|a,b+1\rangle_{\rm aux}\,,
 \end{aligned}\qquad
 X_{\rm aux}Z_{\rm aux}=\omega Z_{\rm aux}X_{\rm aux}\,,
 \label{eq:E6-aux-monomial}
\end{equation}
with indices understood modulo $3$. Performing a discrete Fourier transform over $b$ defines a new orthonormal basis of $\mathds C^9$,
\begin{equation}
 |\psi_{r;\,c}\rangle := \frac{1}{\sqrt3}\sum_{b=0}^{2}\omega^{b(c+r)}\,|c-r,b\rangle_{\rm aux}\,,
 \qquad r,c\in\{0,1,2\}\bmod 3\,.
 \label{eq:E6-aux-fourier-basis}
\end{equation}
Applying \Cref{eq:E6-aux-monomial} directly yields
\begin{equation}
 Z_{\rm aux}|\psi_{r;\,c}\rangle = \omega^r|\psi_{r;\,c}\rangle\,,\qquad
 X_{\rm aux}|\psi_{r;\,c}\rangle = |\psi_{r-1;\,c}\rangle\,.
 \label{eq:E6-aux-block-diag}
\end{equation}
Thus $X_{\rm aux}$ and $Z_{\rm aux}$ act only on the physical family index $r$ and never mix different values of the copy index $c$. In this basis, the nine-dimensional auxiliary space splits into three identical, decoupled copies of the three-dimensional $\Delta(27)$ representation,
\begin{equation}
 \mathds C^9 = \mathcal V_0 \oplus \mathcal V_1 \oplus \mathcal V_2\,,\qquad
 X_{\rm aux}\simeq \diag(X,X,X)\,,\qquad
 Z_{\rm aux}\simeq \diag(Z,Z,Z)\,,
 \label{eq:E6-aux-three-copies}
\end{equation}
where $\mathcal V_c=\operatorname{span}\{|\psi_{0;\,c}\rangle,|\psi_{1;\,c}\rangle,|\psi_{2;\,c}\rangle\}$. Retaining a single irreducible three-dimensional component gives the physical twisted-state space $\mathcal H_\Theta\cong\mathds C^3$ carrying the matrices $X$ and $Z$ of \Cref{eq:E6-clock-shift-app}~\cite{Narain:1986qm}.

\subsection{Action of the Narain centralizer and modular matrices}

We now determine the $3\x3$ matrices induced on $\mathcal H_\Theta$ by the coinvariant centralizer generators $\widehat C_7,\widehat C_8,\widehat C_9$ of \Cref{sec:generators}. In the $\widetilde q$ basis of \Cref{eq:E6-signed-coordinates}, the $2\x2$ matrices $\overline b_7,\overline b_8$ from \Cref{eq:bbar-app} become
\begin{equation}
 \widetilde b_7 = F\overline b_7 F = \begin{pmatrix}2&2\\1&0\end{pmatrix}\,,\qquad
 \widetilde b_8 = F\overline b_8 F = \begin{pmatrix}2&1\\2&0\end{pmatrix} \bmod 3\,,
 \label{eq:E6-reduced-symplectic}
\end{equation}
while $\widetilde b_9=\Id_2\bmod 3$. Both $\widetilde b_7$ and $\widetilde b_8$ preserve the symplectic pairing $J_0$ and generate $\SL{2,3}\cong T'$. On the four maximal commuting subgroups of $\mathcal A_\Theta$, $\widetilde b_7$ fixes the subgroup generated by $(1,1)^\top$ and cyclically permutes the other three, while $\widetilde b_8$ fixes $(1,2)^\top$, so $T'$ permutes the four equivalent family bases through $T'/\Z2\cong A_4$.

To lift $\widetilde b_7$ and $\widetilde b_8$ to $3\x3$ unitary matrices on $\mathcal H_\Theta$, we use the standard Weil matrices $W_S:=\rho(\widehat K_S)$ and $W_T:=\rho(\widehat K_T)$ of \Cref{eq:sym-Tprime-matrices}. Their conjugation action~\eqref{eq:E6-Weil-conjugations} on $X$ and $Z$ induces the $2\x2$ symplectic matrices
\begin{equation}
 M_S=\begin{pmatrix}0&-1\\1&0\end{pmatrix}\,,\qquad
 M_T=\begin{pmatrix}1&0\\1&1\end{pmatrix}\bmod 3\,,\qquad
 M_S^4=M_T^3=(M_SM_T)^3=\Id_2\,,
 \label{eq:E6-symplectic-ST-app}
\end{equation}
such that $W_S T(v) W_S^{-1}=T(M_S v)$ and $W_T T(v) W_T^{-1}=T(M_T v)$ hold with no extra phase. Comparing \Cref{eq:E6-reduced-symplectic,eq:E6-symplectic-ST-app} immediately gives
\begin{equation}
 \widetilde b_7 = M_S M_T\,,\qquad
 \widetilde b_8 = (M_T M_S)^2 \bmod 3\,.
 \label{eq:E6-bar-words}
\end{equation}
Hence the Narain centralizer generators $\widehat C_7$ and $\widehat C_8$ act on the three twisted families via $\rho(\widehat C_7)=W_SW_T$ and $\rho(\widehat C_8)=(W_TW_S)^2$:
\begin{equation}
 \rho(\widehat C_7)=\frac{\I}{\sqrt3}
 \begin{pmatrix}\omega^2&1&1\\\omega^2&\omega^2&\omega\\\omega^2&\omega&\omega^2\end{pmatrix}\,,\qquad
 \rho(\widehat C_8)=\rho(\widehat C_7)^*=-\frac{\I}{\sqrt3}
 \begin{pmatrix}\omega&1&1\\\omega&\omega&\omega^2\\\omega&\omega^2&\omega\end{pmatrix}\,,
 \label{eq:E6-rho-C7-C8}
\end{equation}
which satisfy $\rho(\widehat C_7)^3=\rho(\widehat C_8)^3=\Id_3$, $\det\rho(\widehat C_7)=\omega^2$, $\det\rho(\widehat C_8)=\omega$, and $\rho(\widehat C_g)T(v)\rho(\widehat C_g)^{-1}=T(\widetilde b_g v)$ for $g=7,8$. In the orthonormal basis $\{|0\rangle,\,(|1\rangle+|2\rangle)/\sqrt2,\,(|1\rangle-|2\rangle)/\sqrt2\}$, both generators are simultaneously block diagonal,
\begin{equation}
 \rho(\widehat C_7)\simeq\begin{pmatrix}R&0\\0&1\end{pmatrix}\,,\qquad
 \rho(\widehat C_8)\simeq\begin{pmatrix}R^*&0\\0&1\end{pmatrix}\,,\qquad
 R=\frac{\I}{\sqrt3}\begin{pmatrix}\omega^2&\sqrt2\\\sqrt2\,\omega^2&-1\end{pmatrix}\,,
 \label{eq:E6-doublet-singlet}
\end{equation}
exhibiting the decomposition $\rep3\to\rep2'\oplus\rep1$ under $T'$, with the $T'$-invariant singlet given by $|s\rangle=(|1\rangle-|2\rangle)/\sqrt2$.

This also clarifies how the modular action fits into the nine-dimensional auxiliary space. On the nine projector representatives of \Cref{tab:E6-Weyl-dictionary}, the $12\x12$ matrices $\widehat C_7,\widehat C_8,\widehat C_9$ induce the permutations
\begin{equation}
 P_7=(1\,6\,8)(2\,9\,4)\,,\qquad
 P_8=(1\,9\,5)(2\,6\,7)\,,\qquad
 P_9=\Id_9\,,
 \label{eq:E6-nine-permutations}
\end{equation}
which act on the auxiliary basis as $P_g|v\rangle_{\rm aux}=|\widetilde b_g v\rangle_{\rm aux}$ ($g=7,8$). While $\Delta(27)$ leaves each copy $\mathcal V_c$ in \Cref{eq:E6-aux-three-copies} invariant, the permutations $P_7$ and $P_8$ also rotate the copy index $c$ (decomposing $\mathds C^9$ into $\rep6\oplus\rep3$ under the full eclectic group). Combining the copies along the $T'$-singlet direction $|s\rangle$ yields the unique three-dimensional subspace of $\mathds C^9$ closed under both $\Delta(27)$ and $T'$, spanned by
\begin{equation}
 |\psi_{r;\,s}\rangle := \frac{1}{\sqrt2}\bigl(|\psi_{r;\,1}\rangle - |\psi_{r;\,2}\rangle\bigr)\,,
 \qquad r=0,1,2\,,
 \label{eq:E6-unique-3d-subspace}
\end{equation}
on which $X_{\rm aux},Z_{\rm aux}$ act as $X,Z$ and $P_7,P_8$ act precisely as $\rho(\widehat C_7),\rho(\widehat C_8)$.

Combining the traditional matrices $\langle X,Z\rangle\cong\Delta(27)$ with the modular matrices $\langle\rho(\widehat C_7),\rho(\widehat C_8)\rangle=\langle W_S,W_T\rangle\cong T'$ generates the eclectic flavor group $\Omega(1)\cong\Delta(27)\rtimes T'$ on $\mathcal H_\Theta$, with
\begin{equation}
 |\langle X,Z,W_S,W_T\rangle|=648\,,\qquad
 |\langle X,Z,W_S,W_T\rangle/\langle\omega\Id_3\rangle|=216\,.
 \label{eq:E6-closure-app}
\end{equation}
Note that the $27$-element lattice kernel of $G_{25}\to T'$ acts trivially on $\mathcal A_\Theta$ and is distinct from the traditional translation group $\langle X,Z\rangle$. Likewise, $\widehat C_9$ acts trivially on $\mathcal A_\Theta$. Its matrix on $\mathcal H_\Theta$ must be proportional to some $T(w)$. Non-trivial $T(w)$ have order three projectively, so an order-two lift of $\widehat C_9$ on $\mathcal H_\Theta$ can only be $\pm\Id_3$. Moreover, $\widehat C_9$ is not the central inversion $-\Id_K$ of \Cref{eq:G26-centralizer}, which acts as $v\mapsto-v$ on $\mathcal A_\Theta$; it combines an order-two element of $G_{26}\setminus G_{25}$ on $K$ with $-\Id_6$ on $I$. For a given action on the emission operators, linear modular representations can differ by one-dimensional characters of $G_{26}$ ($G_{26}^{\rm ab}\cong\Z6$); determining these overall phases in the full four-dimensional theory requires including the gauge and spinorial quantum numbers.

Finally, the twist-inverting \CP generator $\widehat W_{\CP}$ induces $\widetilde w_{\CP}=\diag(-1,1)$ on $\mathcal A_\Theta$ and exchanges the $\Theta$ and $\Theta^2$ twisted sectors. In the conventions of \Cref{eq:sym-Tprime-matrices}, it acts antiunitarily on the twisted triplet as $\Phi\mapsto W_S^2\,\overline\Phi$, which reduces to canonical conjugation $\Phi\mapsto\overline\Phi$ after composing with the modular element $(\widehat C_7\widehat C_8)^2$ (consistent with $\rho(\widehat C_8)=\rho(\widehat C_7)^*$).

\section{Explicit Narain-basis generators for the \E6 example}
\label{sec:generators}

We list here a generating set for the centralizer $C_{6,6}(P)$ and normalizer $N_{6,6}(P)$ in the same $12\x 12$ simple-root $(n,m)$ Narain basis as \Cref{sec:E6-example}.
In the $K\oplus I$ decomposition~\eqref{eq:blockTheta-v2}, the first six generators $\widehat C_1,\ldots,\widehat C_6$ act as the identity $\Id_6$ on $K$ and generate the $\E6$ Weyl group $W(\E6)$ on $I$, while $\widehat C_7,\widehat C_8,\widehat C_9$ generate the coinvariant centralizer $G_{26}$ on $K$ (paired with $-\Id_6$ on $I$ where required by the discriminant gluing condition~\eqref{eq:glue-condition-general}), so that $C_{6,6}(P)=\langle \widehat C_1,\ldots,\widehat C_9\rangle \cong G_{26}\x W(\E6)$.
Each $\widehat C_a$ preserves $\widehat\eta$ ($\widehat C_a^\top \widehat\eta \widehat C_a = \widehat\eta$) and commutes with $\widehat\Theta$, and together they generate a finite matrix group of order $67\,184\,640$, which can be verified directly in GAP or Magma:

\begingroup
\renewcommand{\arraystretch}{0.86}
\setlength{\arraycolsep}{1.6pt}
\begin{align}
\nonumber
\widehat C_{1} &= \mbox{\tiny$\begin{pmatrix}0 & 0 & 0 & 1 & 0 & 0 & -1 & -1 & -1 & 0 & 0 & 0 \\
-1 & 1 & 0 & 1 & 0 & 0 & -1 & -1 & -1 & 0 & 0 & 0 \\
-1 & 0 & 1 & 1 & 0 & 0 & -1 & -1 & -1 & 0 & 0 & 0 \\
0 & 0 & 0 & 1 & 0 & 0 & 0 & 0 & 0 & 0 & 0 & 0 \\
0 & 0 & 0 & 0 & 1 & 0 & 0 & 0 & 0 & 0 & 0 & 0 \\
0 & 0 & 0 & 0 & 0 & 1 & 0 & 0 & 0 & 0 & 0 & 0 \\
-1 & 0 & 0 & 1 & 0 & 0 & 0 & -1 & -1 & 0 & 0 & 0 \\
0 & 0 & 0 & 0 & 0 & 0 & 0 & 1 & 0 & 0 & 0 & 0 \\
0 & 0 & 0 & 0 & 0 & 0 & 0 & 0 & 1 & 0 & 0 & 0 \\
1 & 0 & 0 & -1 & 0 & 0 & 1 & 1 & 1 & 1 & 0 & 0 \\
0 & 0 & 0 & 0 & 0 & 0 & 0 & 0 & 0 & 0 & 1 & 0 \\
0 & 0 & 0 & 0 & 0 & 0 & 0 & 0 & 0 & 0 & 0 & 1\end{pmatrix}$}, &
\widehat C_{2} &= \mbox{\tiny$\begin{pmatrix}1 & 0 & 0 & 0 & 0 & 0 & 0 & 0 & 0 & 0 & 0 & 0 \\
0 & 0 & 0 & 1 & -1 & 0 & 0 & -1 & -1 & -1 & -1 & 0 \\
0 & -1 & 1 & 1 & -1 & 0 & 0 & -1 & -1 & -1 & -1 & 0 \\
0 & -1 & 0 & 2 & -1 & 0 & 0 & -1 & -1 & -1 & -1 & 0 \\
0 & -1 & 0 & 1 & 0 & 0 & 0 & -1 & -1 & -1 & -1 & 0 \\
0 & 0 & 0 & 0 & 0 & 1 & 0 & 0 & 0 & 0 & 0 & 0 \\
0 & 0 & 0 & 0 & 0 & 0 & 1 & 0 & 0 & 0 & 0 & 0 \\
0 & -1 & 0 & 1 & -1 & 0 & 0 & 0 & -1 & -1 & -1 & 0 \\
0 & 0 & 0 & 0 & 0 & 0 & 0 & 0 & 1 & 0 & 0 & 0 \\
0 & 1 & 0 & -1 & 1 & 0 & 0 & 1 & 1 & 2 & 1 & 0 \\
0 & -1 & 0 & 1 & -1 & 0 & 0 & -1 & -1 & -1 & 0 & 0 \\
0 & 0 & 0 & 0 & 0 & 0 & 0 & 0 & 0 & 0 & 0 & 1\end{pmatrix}$}, \\[5pt] \nonumber
\widehat C_{3} &= \mbox{\tiny$\begin{pmatrix}1 & 0 & 0 & 0 & 0 & 0 & 0 & 0 & 0 & 0 & 0 & 0 \\
0 & 0 & 0 & 1 & -1 & -1 & 0 & -1 & -2 & -2 & -1 & -1 \\
0 & -2 & 1 & 2 & -2 & -2 & 0 & -2 & -4 & -4 & -2 & -2 \\
0 & -2 & 0 & 3 & -2 & -2 & 0 & -2 & -4 & -4 & -2 & -2 \\
0 & -1 & 0 & 1 & 0 & -1 & 0 & -1 & -2 & -2 & -1 & -1 \\
0 & -1 & 0 & 1 & -1 & 0 & 0 & -1 & -2 & -2 & -1 & -1 \\
0 & 0 & 0 & 0 & 0 & 0 & 1 & 0 & 0 & 0 & 0 & 0 \\
0 & -1 & 0 & 1 & -1 & -1 & 0 & 0 & -2 & -2 & -1 & -1 \\
0 & 0 & 0 & 0 & 0 & 0 & 0 & 0 & 1 & 0 & 0 & 0 \\
0 & 1 & 0 & -1 & 1 & 1 & 0 & 1 & 2 & 3 & 1 & 1 \\
0 & -1 & 0 & 1 & -1 & -1 & 0 & -1 & -2 & -2 & 0 & -1 \\
0 & -1 & 0 & 1 & -1 & -1 & 0 & -1 & -2 & -2 & -1 & 0\end{pmatrix}$}, &
\widehat C_{4} &= \mbox{\tiny$\begin{pmatrix}0 & 0 & 1 & 0 & 0 & 0 & -1 & -1 & 0 & 0 & 0 & 0 \\
-1 & 1 & 1 & 0 & 0 & 0 & -1 & -1 & 0 & 0 & 0 & 0 \\
0 & 0 & 1 & 0 & 0 & 0 & 0 & 0 & 0 & 0 & 0 & 0 \\
0 & 0 & 0 & 1 & 0 & 0 & 0 & 0 & 0 & 0 & 0 & 0 \\
0 & 0 & 0 & 0 & 1 & 0 & 0 & 0 & 0 & 0 & 0 & 0 \\
0 & 0 & 0 & 0 & 0 & 1 & 0 & 0 & 0 & 0 & 0 & 0 \\
-1 & 0 & 1 & 0 & 0 & 0 & 0 & -1 & 0 & 0 & 0 & 0 \\
0 & 0 & 0 & 0 & 0 & 0 & 0 & 1 & 0 & 0 & 0 & 0 \\
1 & 0 & -1 & 0 & 0 & 0 & 1 & 1 & 1 & 0 & 0 & 0 \\
0 & 0 & 0 & 0 & 0 & 0 & 0 & 0 & 0 & 1 & 0 & 0 \\
0 & 0 & 0 & 0 & 0 & 0 & 0 & 0 & 0 & 0 & 1 & 0 \\
0 & 0 & 0 & 0 & 0 & 0 & 0 & 0 & 0 & 0 & 0 & 1\end{pmatrix}$}, \\[5pt] \nonumber
\widehat C_{5} &= \mbox{\tiny$\begin{pmatrix}1 & 0 & 0 & 0 & 0 & 0 & 0 & 0 & 0 & 0 & 0 & 0 \\
0 & 1 & 0 & 0 & 0 & 0 & 0 & 0 & 0 & 0 & 0 & 0 \\
0 & 0 & 0 & 1 & -1 & 0 & 0 & 0 & -1 & -1 & -1 & 0 \\
0 & 0 & -1 & 2 & -1 & 0 & 0 & 0 & -1 & -1 & -1 & 0 \\
0 & 0 & -1 & 1 & 0 & 0 & 0 & 0 & -1 & -1 & -1 & 0 \\
0 & 0 & 0 & 0 & 0 & 1 & 0 & 0 & 0 & 0 & 0 & 0 \\
0 & 0 & 0 & 0 & 0 & 0 & 1 & 0 & 0 & 0 & 0 & 0 \\
0 & 0 & 0 & 0 & 0 & 0 & 0 & 1 & 0 & 0 & 0 & 0 \\
0 & 0 & -1 & 1 & -1 & 0 & 0 & 0 & 0 & -1 & -1 & 0 \\
0 & 0 & 1 & -1 & 1 & 0 & 0 & 0 & 1 & 2 & 1 & 0 \\
0 & 0 & -1 & 1 & -1 & 0 & 0 & 0 & -1 & -1 & 0 & 0 \\
0 & 0 & 0 & 0 & 0 & 0 & 0 & 0 & 0 & 0 & 0 & 1\end{pmatrix}$}, &
\widehat C_{6} &= \mbox{\tiny$\begin{pmatrix}0 & 0 & 1 & 1 & 0 & -1 & -1 & -1 & -1 & 0 & 0 & -1 \\
-1 & 1 & 1 & 1 & 0 & -1 & -1 & -1 & -1 & 0 & 0 & -1 \\
-1 & 0 & 2 & 1 & 0 & -1 & -1 & -1 & -1 & 0 & 0 & -1 \\
0 & 0 & 0 & 1 & 0 & 0 & 0 & 0 & 0 & 0 & 0 & 0 \\
0 & 0 & 0 & 0 & 1 & 0 & 0 & 0 & 0 & 0 & 0 & 0 \\
-1 & 0 & 1 & 1 & 0 & 0 & -1 & -1 & -1 & 0 & 0 & -1 \\
-1 & 0 & 1 & 1 & 0 & -1 & 0 & -1 & -1 & 0 & 0 & -1 \\
0 & 0 & 0 & 0 & 0 & 0 & 0 & 1 & 0 & 0 & 0 & 0 \\
1 & 0 & -1 & -1 & 0 & 1 & 1 & 1 & 2 & 0 & 0 & 1 \\
1 & 0 & -1 & -1 & 0 & 1 & 1 & 1 & 1 & 1 & 0 & 1 \\
0 & 0 & 0 & 0 & 0 & 0 & 0 & 0 & 0 & 0 & 1 & 0 \\
-1 & 0 & 1 & 1 & 0 & -1 & -1 & -1 & -1 & 0 & 0 & 0\end{pmatrix}$},
\end{align}
\endgroup

\begingroup
\renewcommand{\arraystretch}{0.8}
\setlength{\arraycolsep}{1.6pt}
\begin{align}
\nonumber
\widehat C_{7} &= \mbox{\tiny$\begin{pmatrix}1 & 0 & 0 & -2 & 1 & 1 & 2 & 2 & 2 & 2 & 1 & 1 \\
1 & 1 & 0 & -3 & 1 & 2 & 2 & 3 & 3 & 3 & 2 & 1 \\
2 & 1 & 1 & -5 & 2 & 3 & 2 & 4 & 5 & 5 & 3 & 2 \\
1 & 0 & 1 & -2 & 1 & 1 & 1 & 2 & 2 & 3 & 2 & 1 \\
1 & 0 & 0 & -2 & 1 & 1 & 1 & 2 & 2 & 2 & 2 & 1 \\
1 & 0 & 0 & -2 & 1 & 2 & 1 & 2 & 2 & 2 & 1 & 1 \\
1 & 0 & 0 & -1 & 0 & 1 & 1 & 1 & 1 & 1 & 1 & 0 \\
1 & 1 & 0 & -2 & 1 & 1 & 0 & 2 & 2 & 2 & 1 & 1 \\
-1 & -1 & 1 & 2 & -1 & -2 & -1 & -2 & -2 & -2 & -1 & -1 \\
-1 & 0 & -1 & 3 & -1 & -1 & -1 & -2 & -2 & -2 & -2 & -1 \\
0 & 0 & 1 & -1 & 1 & 0 & 0 & 0 & 0 & 1 & 1 & 0 \\
1 & 1 & 0 & -3 & 1 & 2 & 1 & 2 & 3 & 3 & 2 & 2\end{pmatrix}$}, &
\widehat C_{8} &= \mbox{\tiny$\begin{pmatrix}1 & 0 & 0 & -2 & 1 & 1 & 2 & 2 & 2 & 2 & 1 & 1 \\
1 & 1 & -1 & -3 & 1 & 2 & 3 & 4 & 4 & 3 & 2 & 2 \\
2 & 1 & -1 & -5 & 2 & 4 & 4 & 6 & 7 & 5 & 3 & 3 \\
2 & 1 & -1 & -4 & 2 & 3 & 3 & 5 & 6 & 5 & 3 & 3 \\
1 & 0 & 0 & -2 & 1 & 1 & 1 & 2 & 2 & 2 & 2 & 1 \\
1 & 1 & -1 & -3 & 1 & 3 & 2 & 3 & 4 & 3 & 2 & 2 \\
1 & 0 & -1 & -1 & 0 & 1 & 2 & 2 & 2 & 1 & 1 & 1 \\
1 & 1 & -1 & -2 & 1 & 2 & 1 & 3 & 3 & 2 & 1 & 1 \\
0 & 0 & 1 & 0 & 0 & -1 & -1 & -1 & 0 & 0 & 0 & 0 \\
-2 & -1 & 1 & 5 & -2 & -3 & -3 & -5 & -6 & -4 & -3 & -3 \\
1 & 1 & -1 & -3 & 2 & 2 & 2 & 3 & 4 & 3 & 2 & 2 \\
1 & 0 & -1 & -2 & 1 & 2 & 2 & 3 & 3 & 2 & 1 & 2\end{pmatrix}$}, \\[5pt]
\widehat C_{9} &= \mbox{\tiny$\begin{pmatrix}-1 & 0 & 0 & 0 & 0 & 0 & 0 & 0 & 0 & 0 & 0 & 0 \\
-2 & -1 & 1 & 1 & -1 & -1 & 0 & -2 & -2 & -1 & 0 & -1 \\
-2 & -2 & 1 & 2 & -2 & -2 & 0 & -2 & -4 & -2 & 0 & -2 \\
-1 & -1 & 0 & 1 & -2 & -1 & 0 & -1 & -2 & -2 & 0 & -1 \\
0 & 0 & 0 & 0 & -1 & 0 & 0 & 0 & 0 & 0 & 0 & 0 \\
-1 & -1 & 1 & 1 & -1 & -1 & 0 & -1 & -2 & -1 & 0 & -2 \\
-2 & 0 & 1 & 1 & -1 & -1 & -1 & -2 & -2 & -1 & 0 & -1 \\
0 & -2 & 1 & 1 & -1 & -1 & 0 & -1 & -2 & -1 & 0 & -1 \\
1 & 1 & -2 & 0 & 0 & 1 & 0 & 1 & 1 & 0 & 0 & 1 \\
1 & 1 & 0 & -2 & 2 & 1 & 0 & 1 & 2 & 1 & 0 & 1 \\
-1 & -1 & 0 & 2 & -2 & -1 & 0 & -1 & -2 & -2 & -1 & -1 \\
-1 & -1 & 1 & 1 & -1 & -2 & 0 & -1 & -2 & -1 & 0 & -1\end{pmatrix}$}.
\end{align}
\endgroup

The twist-inverting \CP generator $\widehat W_{\CP}$ is
\begingroup
\renewcommand{\arraystretch}{1.0}
\setlength{\arraycolsep}{1.6pt}
\begin{equation}
\widehat W_{\CP} = \mbox{\tiny$\begin{pmatrix}1 & 0 & 0 & 0 & 0 & 0 & 0 & 0 & 0 & 0 & 0 & 0 \\
2 & 1 & 0 & -2 & 1 & 1 & 0 & 2 & 2 & 2 & 1 & 1 \\
2 & 2 & 1 & -4 & 2 & 2 & 0 & 2 & 4 & 4 & 2 & 2 \\
2 & 2 & 0 & -3 & 2 & 2 & 0 & 2 & 4 & 4 & 2 & 2 \\
1 & 1 & 0 & -2 & 1 & 1 & 0 & 1 & 2 & 2 & 2 & 1 \\
1 & 1 & 0 & -2 & 1 & 2 & 0 & 1 & 2 & 2 & 1 & 1 \\
2 & 0 & 0 & -2 & 1 & 1 & 1 & 2 & 2 & 2 & 1 & 1 \\
0 & 2 & 0 & -2 & 1 & 1 & 0 & 1 & 2 & 2 & 1 & 1 \\
0 & 0 & 0 & 0 & 0 & 0 & 0 & 0 & 1 & 0 & 0 & 0 \\
-2 & -2 & 0 & 4 & -2 & -2 & 0 & -2 & -4 & -3 & -2 & -2 \\
1 & 1 & 0 & -2 & 2 & 1 & 0 & 1 & 2 & 2 & 1 & 1 \\
1 & 1 & 0 & -2 & 1 & 1 & 0 & 1 & 2 & 2 & 1 & 2\end{pmatrix}$}.
\label{eq:WCP-matrix-v2}
\end{equation}
\endgroup

It satisfies
\begin{equation}
  \widehat W_{\CP}^\top\widehat\eta\widehat W_{\CP}=\widehat\eta\,,
  \qquad
  \widehat W_{\CP}^2=\Id_{12}\,,
  \qquad
  \widehat W_{\CP}\widehat\Theta\widehat W_{\CP}^{-1}=\widehat\Theta^2\,.
\label{eq:WCP-properties-v2}
\end{equation}
Therefore, the full normalizer is
\begin{equation}
  N_{6,6}(P)=\langle \widehat C_1,\ldots,\widehat C_9,\widehat W_{\CP}\rangle = C_{6,6}(P)\rtimes\langle\widehat W_{\CP}\rangle \,.
\label{eq:N-generators-v2}
\end{equation}

{\small
\providecommand{\bysame}{\leavevmode\hbox to3em{\hrulefill}\thinspace}

}
\end{document}